\documentclass[11pt,letterpaper]{article}
\usepackage[margin=1in]{geometry}
\usepackage[T1]{fontenc}
\usepackage{lmodern}
\usepackage{amsmath,amssymb,amsthm,mathtools}
\usepackage{graphicx,booktabs,tikz}
\usepackage{algorithm,algorithmic}
\usepackage[font=small,labelfont=bf]{caption}
\usepackage[expansion=false]{microtype}
\definecolor{linkblue}{RGB}{20,57,119}
\usepackage[colorlinks=true,allcolors=linkblue,hyperfootnotes=false,
  bookmarksnumbered=true,bookmarksopen=true,bookmarksopenlevel=1,
  bookmarksdepth=3]{hyperref}
\usepackage{bookmark}
\hypersetup{
  pdftitle={Optimal FPT Approximations for Capacitated Sum of Radii},
  pdfauthor={Hao Feng, Zhize Li, Chenglin Fan, Junyu Huang, Qilong Feng},
  pdfsubject={Approximation thresholds for metric clustering with hard and soft capacities},
  pdfkeywords={capacitated clustering, minimum sum of radii, parameterized approximation, hardness of approximation}
}

\newcommand{\SHORTIF}[2]{\STATE \algorithmicif\ #1\ \algorithmicthen\ #2}
\makeatletter
\newcommand{\linemark}[1]{\begingroup
  \edef\@currentlabel{\arabic{ALC@line}}\label{line:#1}\endgroup}
\makeatother
\newcommand{\algcontext}[1]{%
  \noindent\textbf{Global:}\enspace #1\par}
\newcommand{\algio}[2]{%
  \noindent\textbf{Input:}\enspace #1\par
  \noindent\textbf{Output:}\enspace #2\par}

\theoremstyle{plain}
\newtheorem{theorem}{Theorem}[section]
\newtheorem{lemma}[theorem]{Lemma}
\newtheorem{proposition}[theorem]{Proposition}
\newtheorem{corollary}[theorem]{Corollary}

\newcommand{\OPT}{\mathrm{OPT}}
\newcommand{\eps}{\varepsilon}

\newcommand{\cost}{\mathrm{cost}}
\newcommand{\lk}{\log(2k)}

\title{Optimal FPT Approximations for Capacitated Sum of Radii}
\author{%
  Hao Feng\thanks{School of Computer Science and Engineering, Central South University,
    Changsha, Hunan, China.}\qquad
  Zhize Li\thanks{School of Computing and Information Systems,
    Singapore Management University, Singapore.}\qquad
  Chenglin Fan\thanks{Department of Computer Science and Engineering,
    Seoul National University, Seoul, South Korea.}\qquad
  Junyu Huang\footnotemark[1]\qquad
  Qilong Feng\footnotemark[1]}
\date{}

\begin{document}
\maketitle
\begingroup
\makeatletter
\renewcommand{\@makefntext}[1]{\noindent#1}
\makeatother
\renewcommand{\thefootnote}{}
\footnotetext{Correspondence to Hao Feng (\texttt{fenghao1013@csu.edu.cn})
and Qilong Feng (\texttt{csufeng@mail.csu.edu.cn}).}
\footnotetext{\raggedright\emph{This is a preliminary version. Further revisions are planned.}}
\endgroup

\begin{abstract}
In the capacitated minimum sum of radii (MSR) problem, we assign
clients to at most $k$ facilities subject to capacity constraints.
The objective is to minimize the sum of the facility radii, where
each radius is the distance to the farthest assigned client.
Assuming \mbox{$\mathrm{FPT}\ne\mathrm{W[1]}$}, we determine the
optimal approximation ratios for deterministic fixed-parameter
tractable (FPT) algorithms with parameter $k$. Our results cover
all eight combinations of the co-located and supplier models,
uniform and non-uniform capacities, and hard and soft capacity
constraints.

A single packing construction yields our main lower bounds.
In the co-located model, where clients and candidate sites coincide,
the lower bound jumps from $2$ for uniform capacities to $3$ for
non-uniform capacities, even when all capacities belong to
$\{U-1,U\}$. In the supplier model, the lower bound is $3$ for
both uniform and non-uniform capacities. For each bound $b$ and
every fixed $0<\eps<1$, achieving a $(b-\eps)$-approximation
is NP-hard and $\mathrm{W[1]}$-hard parameterized~by~$k$.

We match these bounds with deterministic algorithms. Our main
algorithmic result is a \mbox{$3$-approximation} for arbitrary capacities
in both models. The algorithm relies on load-preserving exchanges
and runs in $2^{O(k^2)}n^{O(1)}$ time. For non-uniform hard
capacities, this improves upon the previous approximation ratio
of \mbox{$3+2\sqrt{2}+\eps\approx 5.83+\eps$} and the ratio of
\mbox{$5+\eps$} obtained in concurrent work. By routing spare
capacity between facilities, we obtain a $2$-approximation for
uniform co-located MSR in $2^{O(k^4\log(2k))}n^{O(1)}$ time.
\end{abstract}

\section{Introduction}\label{sec:intro}

In the \emph{capacitated minimum sum of radii} (MSR) problem, we are
given a set $C$ of clients and a set $F$ of candidate facility sites
in a metric space. We may open at most $k$ facilities and must assign
every client to one of them. A facility at $w\in F$ can serve at most
$U_w$ clients, and its radius is the distance to its farthest assigned
client. Our objective is to minimize the sum of these radii.

The distinction between minimizing the sum and the maximum of the
radii becomes particularly important when clusters differ in scale.
Consider a service network covering a city and its rural surroundings,
where a single remote community may determine the maximum service
radius even though much smaller radii suffice within the city.
For instance, two solutions with radii $(10,10,10)$ and $(10,2,1)$
have the same $k$-center cost of $10$, yet their total radii are
$30$ and $13$, respectively.

Three modeling choices give rise to eight variants of capacitated MSR.
In the \emph{co-located model}, clients and candidate sites
coincide~($C=F$), whereas in the \emph{supplier model}, $C$ and $F$ are
specified separately and may be disjoint. Capacities are
\emph{uniform} if all $U_w$ are equal and \emph{non-uniform} otherwise.
We use the term \emph{arbitrary capacities} to encompass both cases.
Under~\emph{hard~capacities},~at~most~one~facility may be opened at
each site, while \emph{soft capacities} allow multiple copies at the
same site, each with its own capacity and radius and each counting
toward the budget of $k$.

All eight variants admit a straightforward exact algorithm running in
$n^{O(k)}$ time, where \mbox{$n=|C|+|F|$}. Since optimal radii are
client--site distances, we can enumerate the locations and radii of
at most $k$ facilities and check the feasibility of each choice by a
maximum-flow computation. We seek to determine the best approximation
ratios achievable in deterministic fixed-parameter tractable (FPT)
time $f(k)n^{O(1)}$, where the exponent of $n$ is independent of $k$.

For co-located MSR without capacity constraints, Grandoni, Gupta,
and Yadav~\cite{grandoni2026} gave a deterministic
FPT~\mbox{$(1+\eps)$-approximation} for every fixed $\eps>0$.
However, Filtser and Gadekar~\cite{fg} showed that even with uniform
hard capacities, an FPT approximation ratio \mbox{below $1+1/e$}
would contradict Gap-ETH. In the supplier
model, Dai and Li~\cite{daili2026capacitated} establish a lower bound
of~$3$ for deterministic FPT algorithms under
\mbox{$\mathrm{FPT}\ne\mathrm{W[1]}$}. Despite these different lower bounds,
both models admit randomized FPT~\mbox{$(3+\eps)$-approximations} for
uniform hard \mbox{capacities}~\mbox{\cite{jaiswal,fg,daili2026capacitated}}.
It is therefore natural to ask how much co-location can help.

The geometry suggests a possible answer. Consider a client~$x$ in
an optimal cluster of radius~$r$. By the triangle inequality, every
other client in the cluster lies within distance~$2r$ of $x$.
Under \mbox{co-location} and uniform capacities, we could therefore open
a facility at~$x$ and serve the entire cluster. In either model, any
site within distance~$r$ of $x$ can serve the cluster at radius~$3r$,
provided it has sufficient capacity. The difficulty is that we do not know
the optimal clusters, and two sites that look promising in isolation
may compete for the same clients.
Suppose two facilities each have capacity $U$ and can reach exactly
$U$ clients at radius~$r$. If their neighborhoods share even one
client, together they can serve at most \mbox{$2U-1$} distinct clients.
Enlarging one radius may bring an additional client within reach,
but moving that client from another facility can create a shortfall
elsewhere, potentially requiring a sequence of reassignments across
several clusters.

Capacity constraints can also restrict where facilities may open.
Suppose $kU$ clients must be served by at most $k$ facilities, each of
capacity at most $U$. Every feasible solution must then open exactly
$k$ facilities and assign $U$ clients to each. A site of capacity
$U-1$ is therefore unusable at \emph{any} radius. Under co-location,
the client at that site still needs service. Thus, even when $C=F$,
only a small fraction of the sites may be usable in a feasible
solution. This observation motivates one of our main questions.

\begin{quote}
\raggedright
\emph{Can a one-unit difference in capacities also change the optimal
FPT approximation ratio for co-located MSR?}
\end{quote}

\subsection{Our Results}\label{sec:contributions}

Under $\mathrm{FPT}\ne\mathrm{W[1]}$, a one-unit difference suffices
to raise the optimal deterministic FPT approximation ratio from $2$
to $3$. This change occurs only in the co-located model.
In the supplier model, the optimal ratio is $3$ for both uniform
and non-uniform capacities. Two deterministic FPT algorithms match
the lower bounds in Table~\ref{tab:results} for all eight variants,
covering both hard and soft capacities.

\begin{table}[htbp]
\centering
\caption{Optimal deterministic FPT approximation ratios for both hard and soft capacities.
The lower bounds assume $\mathrm{FPT}\ne\mathrm{W[1]}$.}
\label{tab:results}
\renewcommand{\arraystretch}{1.13}
\begin{tabular*}{\linewidth}{@{\extracolsep{\fill}}llccc@{}}
\toprule
Model & Capacity & Lower bound & Upper bound & Running time \\
\midrule
Co-located & Uniform     & $2$ & $\mathbf{2}$ & $2^{O(k^4\lk)}n^{O(1)}$\\
Co-located & Non-uniform & $3$ & $\mathbf{3}$ & $2^{O(k^2)}n^{O(1)}$\\
Supplier   & Uniform     & $3$ & $\mathbf{3}$ & $2^{O(k^2)}n^{O(1)}$\\
Supplier   & Non-uniform & $3$ & $\mathbf{3}$ & $2^{O(k^2)}n^{O(1)}$\\
\bottomrule
\end{tabular*}
\end{table}

\begin{theorem}\label{thm:classification}
Let $b=2$ for uniform co-located MSR and $b=3$ for non-uniform
co-located MSR and all variants of supplier MSR. Under both hard and
soft capacities, each variant admits a deterministic FPT
$b$-approximation. For every fixed $0<\eps<1$, achieving a
$(b-\eps)$-approximation is NP-hard and $\mathrm{W[1]}$-hard
parameterized by~$k$.
\end{theorem}

The lower bound of $3$ persists even as the ratio of maximum
to minimum capacity tends to~$1$.

\begin{corollary}\label{cor:separation}
For every fixed $\zeta>0$, the lower bound of $3$ for co-located MSR
holds for both hard and soft capacities even when all capacities lie in
$\{U-1,U\}$, where $U$ is an integer that may depend on the instance
and satisfies $U\ge 2$ and $U/(U-1)\le 1+\zeta$.
\end{corollary}

Our main algorithmic result is a deterministic $3$-approximation
for arbitrary capacities in both the co-located and supplier models
(Theorem~\ref{thm:families}). The algorithm runs in
$2^{O(k^2)}n^{O(1)}$ time and achieves the optimal ratio
in six of the eight variants.

For non-uniform hard capacities, this improves upon the deterministic
guarantees of $3+2\sqrt{2}+\eps$ obtained by Filtser and
Gadekar~\cite{fg} and $5+\eps$ obtained in concurrent work by
Dai and Li~\cite{daili2026capacitated}. For soft capacities, we
improve on Dai and Li's randomized \mbox{$(3.795+\eps)$-approximation}.

Our second algorithm achieves the optimal ratio of $2$ for uniform
co-located MSR with either hard or soft capacities
(Theorem~\ref{thm:routing}). It is deterministic and runs in
$2^{O(k^4\lk)}n^{O(1)}$ time. For hard capacities, this improves
upon the previous randomized $(3+\eps)$-approximation~\cite{jaiswal,fg}.

A faster deterministic algorithm for the same two variants achieves
a ratio of $2.294$ in $2^{O(k^2)}n^{O(1)}$~time
(Theorem~\ref{thm:uniform-main} in Appendix~\ref{sec:fast-uniform}).

We obtain two additional results for hard capacities. In metrics
of bounded doubling dimension, we give a deterministic FPT
approximation scheme for co-located MSR (Appendix~\ref{sec:special}).
For instances near saturation, we show how to reduce the set of
candidate sites in both models (Appendix~\ref{sec:screen}).

We next outline the packing construction and the two algorithms
behind Theorem~\ref{thm:classification}.

\subsection{Our Techniques}\label{sec:techniques}

All three arguments center on competition among facilities for
the same clients. In our lower-bound construction, losing even
one client can force a facility to increase its radius. Our
\mbox{$3$-approximation} resolves such conflicts by exchanging clients
while preserving the load of each facility. For uniform co-located
MSR, we obtain a factor of $2$ by coordinating the choice of
facility sites with the movement of spare capacity.

\subsubsection{Tight Lower Bounds}\label{sec:idea-hardness}

Our main lower bounds use a single reduction based on \textsc{Set Packing}.
Given a family of equal-size sets and a target bound $b\in\{2,3\}$,
we arrange that facilities opening at radii below $b$ correspond
to pairwise disjoint sets. The key is \emph{saturation}. With $KU$
clients, at most $K$ facilities and capacities at most $U$, every
facility we open must serve exactly $U$ clients. If two sites each
reach just $U$ clients at a given radius, even one shared client
prevents us from using both at that radius. This principle also
underlies the supplier lower bound of Dai and Li~\cite{daili2026capacitated}.

In the co-located construction, each set gives rise to a point
and each element to several copies. A set point lies at distance
one from every copy of its elements. We choose $U$ so that these
copies, together with the set point itself, fill one facility.

Co-location creates two difficulties. First, the set points are
also clients. At radius two, facilities for intersecting sets could
try to compensate for the overlap by serving other set points.
We make enough copies of each element that, even counting all
clients on the set side, the two facilities together reach fewer
than $2U$ clients at radii below $b$. This also prevents two copies
of a facility from both opening at radii below $b$ under soft
capacities.

Second, each element copy is a candidate site. For the lower bound
of $2$, uniform capacities suffice because no element copy reaches
$U$ clients at radius one. At radius two it can reach every other
element copy. To obtain the lower bound of $3$, we place nonincident
set--element pairs at distance three and reduce the capacity on the
element side from $U$ to $U-1$. Saturation excludes every site on
that side, while each copy remains a client. In the supplier model,
we can exclude these sites directly, so the lower bound of $3$
holds even with uniform capacities.

Allowing radius $b$ at each of the $K$ facilities gives a total
budget of $bK$. Each set in a packing lets us open one facility at
radius one, saving $b-1$. Conversely, only facilities of radius
below $b$ contribute any saving, and their sets form a packing.
Thus, if $\nu$ is the maximum packing size, our instances satisfy
\[
                  \OPT=bK-(b-1)\nu,\qquad b\in\{2,3\}.
\]
When $\nu$ is close to $K$, the optimal average radius is close to one.
When $\nu$ is a small fraction of $K$, the average is close to $b$.
Section~\ref{sec:barrier} makes this gap precise.

\subsubsection{A 3-Approximation for Arbitrary Capacities}\label{sec:idea-three}

We first consider hard capacities and fix an optimal solution
for the analysis. Neither algorithm needs to recover its
clusters. Let $m_i$ and $r_i$ be the size and rounded radius of
cluster $i$. Consider a site of capacity at least $m_i$ with at least
$m_i$ clients within distance $r_i$. What if none of them belongs
to cluster $i$? We can still use this site if we can reassign all
of cluster $i$ and fill the $m_i$ slots at the new facility with
other clients.

Building on the dense-ball searches and client exchanges of Filtser
and Gadekar~\cite{fg}, we separate the cluster that initiates an
exchange from the facility it supplies. Some facilities, called
\emph{anchors}, can already serve their own clusters and reach
additional clients within a known radius. When an anchor takes a
new client, it passes one of its own to another facility. A chain
of such moves can start with a client of cluster $j$ and end with
a client for facility $i$, even when $i\ne j$. Each intermediate
anchor keeps its load. We call the last anchor, which gives a client
to $i$, a \emph{donor}.

\paragraph{Coordinating the exchanges.}
We partition the clients into groups $X_u$, one per anchor, so
that $u$ can reach every client in $X_u$. Each displaced client in
$X_u$ first goes to $u$. Let $c_{ju}$ count such arrivals
from cluster $j$, and let $f_{iu}$ count chains starting at $u$ that
supply facility $i$. Matching the row sums of $c$ and $f$ restores
each facility's load. Matching the column sums balances arrivals
and departures at each starting anchor. Consider the two matrices
\[
  c=\begin{pmatrix}1&3\\3&3\end{pmatrix}
  \qquad\text{and}\qquad
  f=\begin{pmatrix}0&4\\4&2\end{pmatrix}.
\]
Both have row sums $(4,6)$ and column sums $(4,6)$. The first
anchor receives one client from the first cluster ($c_{11}=1$),
yet all four chains starting there can supply the second facility.
All four chains supplying the first facility now start at the
second anchor ($f_{12}=4$).

This freedom matters when we search for sites. A trial ball for $i$
might miss a group $X_u$ containing just one client of $i$. Requiring
the ball to meet every such group could rule out a useful site.
In the bipartite graph of counts, we use a maximum spanning forest
to redistribute small entries along paths of much larger entries
while preserving both sets of sums. This lets us search using
coarse quotas on the number of clients to reach in each group.
We encode all quota rows jointly using $O(k^2)$~bits.

The counts alone do not tell us how to realize the chains with
distinct clients. For this we use a directed graph on the anchors.
An arc records how many clients one anchor can pass to another.
We partition each $X_u$ into \emph{cells} according to which anchors
and already chosen sites can serve each client. When two
anchors can both serve a client, we compare paths in the two
directions to decide which anchor should receive the client first.
If a cell in
$X_u$ contains $h$ clients of anchor $v$, this choice guarantees
a path from $u$ to $v$ with at least $h$ clients available for
transfer at every step.

\paragraph{Bounding the total radius.}
For each part $i$ still needing a site, we build a separate batch
of trial balls of radius $r_i$. Within a batch the trials use
distinct sites and disjoint client sets. A trial may let us serve
a cluster directly or add an anchor. If no such update occurs,
we can select one ball per part with little overlap and draw
replacement clients for the donors from other trials.

Give each part $i$ a budget of $3r_i$. A donor $t$ supplying $i$
can draw a replacement, or \emph{refill}, from a trial ball that
meets the radius-$r_t$ ball around its site. The trial ball has
diameter at most $2r_i$, so the refill costs at most $r_t+2r_i$
in radius. If $r_t>r_i$, this is within the donor's budget of
$3r_t$.

What if two selected balls claim the same client? Replacing each
lost client separately could force several donors to exceed their
budgets. We show that for each $i$ we can find a single donor
to cover \emph{all} its losses. We choose a cell accounting for
many of the losses and use an anchor that owns a large fraction
of the clients there.

Thus at most one donor $t$ with $r_t\le r_i$ needs a refill for
$i$. In this case the selected ball meets the optimal cluster of
$t$, so $i$ can reach that entire cluster within $r_i+2r_t$.
This suffices for both the replacements from $t$ and the clients
retained in the ball. The saving at $i$ covers the entire possible
increase at $t$, since
\[
 \underbrace{r_i+2r_t}_{\text{radius bound at }i}
 +\underbrace{2(r_i-r_t)}_{\text{extra radius at }t}
 =3r_i .
\]
If several parts use the same donor, only its largest increase counts.

The algorithm enumerates sites and radius bounds. The chains
certify that one choice admits a feasible assignment, which the
algorithm finds by maximum flow without reconstructing the chains.

\subsubsection{A 2-Approximation for Uniform Co-located MSR}\label{sec:idea-two}

When $r_t=r_i=r$, a refill may require radius $3r$ at the donor.
Suppose the donor's ball and the trial ball, both of radius $r$,
share a client $x$. Opening at $x$ puts every client of either
ball within distance $2r$. Co-location makes $x$ a candidate site,
and uniformity gives it the full capacity $U$. But two exchanges
at the same facility may call for different intersection points.
How can we accommodate both with a single opening?

\paragraph{Moving spare capacity.}
The $3$-approximation preserves each facility's load. We now allow
loads to change. Suppose a tentative assignment gives $U+1$ clients
to $u$ and $U-1$ to $t$. When $t$ takes a client from $u$, a free
place, or \emph{vacancy}, moves from $t$ to $u$. A vacancy can travel
through several facilities, with a different client moving back
along each step.

We first compute how much spare capacity each part can supply or
needs to receive. We represent client counts by edge weights in a graph.
Since the counts are only estimates, we need a way to correct them.
A maximum spanning forest lets us compute the balance of each
subtree. Each nontree edge closes a cycle along which we can adjust
the counts without changing any net load. Two trials can report the
same balance to a parent while freeing a slot at different
facilities. We record the vacancy transfer needed to realize the
reported balance.

\paragraph{One site for several transfers.}
The count graph determines where vacancies are needed. We choose
their routes in a separate graph. Vacancies travel through facilities
called \emph{pivots}. Some pivots have fixed sites. At a movable
pivot, we must choose a single site for all its transfers.

A request to accept a client can cost up to twice the radius of
the requesting part. A movable pivot can serve one eligible request
at no extra cost by opening at the corresponding intersection.
For example, suppose two eligible requests have radii $5$ and $1$.
Choosing the intersection for the larger request leaves at most $2$
to pay for the smaller one. The other choice could cost up to $10$
extra. We therefore defer the site choice until we know which
requests the pivot must serve.

In the routing graph, the two directions around a cycle can require
different sites at a pivot. Choosing the cheaper direction on each
cycle independently could lead to conflicting choices at a shared
pivot. We therefore keep both directions available until we know
how a vacancy can enter the cycle.
We group the available starting points for vacancies into
a single block. When a cycle avoids this block, we contract it and
retain two choices of sites, one for each direction. When a cycle
passes through the starting block, either direction reaches all
the new blocks. We show that the average cost of the two directions
fits the available budget, so we can choose the cheaper one.
A matching argument ensures that all transfers can use distinct
clients.

\paragraph{Eliminating the rounding loss.}
To obtain factors of exactly $3$ and $2$, we must recover the
entire cost of rounding the radii up. Both algorithms reserve one
facility at its optimal site and use the saving there to pay for
rounding \emph{all} the radii. Let $R$ be the largest optimal
radius. For each algorithm let $S=\sum_i r_i$ be the sum of the
radii rounded on its grid.

For arbitrary capacities, we create a gap $\rho$ below $R$ in the
rounded radii. Averaging over scales lets us choose $\rho$ so that
the total rounding error is at most $2\rho/3$. The reserved facility needs refills only for parts of
rounded radius at most $R-\rho$. Its radius is therefore at most $R+2(R-\rho)$,
saving $2\rho$ against its budget of $3R$. For uniform co-located
MSR, a grid of step $R/(6k)$ limits the total rounding error
to $R/6$. The reserved facility saves at least $R/3$ even after
accounting for transfers through it. The resulting bounds are
\[
\begin{aligned}
 3S-2\rho &\le 3(\OPT+2\rho/3)-2\rho = 3\OPT,\\
 2S-R/3 &\le 2(\OPT+R/6)-R/3 = 2\OPT.
\end{aligned}
\]
The cloning reduction in Section~\ref{sec:methods} extends both
guarantees to soft capacities.

\subsection{Related Work}\label{sec:related}

In co-located MSR without capacity constraints, the goal is to cover
all input points with at most $k$ balls centered at input points.
Charikar and Panigrahy~\cite{charikar2004sumdiam} gave a primal-dual
$3.504$-approximation, and Friggstad and Jamshidian~\cite{friggstad2022msr}
improved the ratio to $3.389$. Buchem, Ettmayr, Rosado, and
Wiese~\cite{buchem2024msr} obtained a $(3+\eps)$-approximation
even with outliers. For MSR without outliers, Grandoni, Gupta,
and Yadav made two breakthroughs. They first gave a deterministic
FPT \mbox{$(1+\eps)$-approximation} with parameter~$k$~\cite{grandoni2026}.
Their subsequent randomized PTAS~\cite{grandoni2026ptas} achieves
the same ratio of $1+\eps$ in polynomial time for every fixed~$\eps>0$.

With capacities, a collection of balls may cover every client
and still admit no feasible assignment. Inamdar and
Varadarajan~\cite{inamdar} gave the first FPT approximation for
co-located MSR with uniform hard capacities, achieving a ratio
of $28$. \mbox{Bandyapadhyay}, Lochet, and Saurabh~\cite{bandyapadhyay} improved
the ratio to $4+\eps$ and gave the first constant-factor FPT
approximation for non-uniform hard capacities, with ratio $15+\eps$.
Jaiswal, Kumar, and \mbox{Yadav}~\cite{jaiswal} improved these ratios
to $3+\eps$ and $4+\sqrt{13}+\eps$, respectively, using randomized
FPT algorithms.

With non-uniform capacities, a client's site may lack the capacity
to serve its entire cluster.
Filtser and Gadekar~\cite{fg} combined dense-ball searches with
exchanges that preserve cluster sizes to obtain a deterministic FPT
$(3+2\sqrt{2}+\eps)$-approximation for any monotone symmetric norm
of the radii. For the sum of radii, our $3$-approximation builds
on this idea by allowing an exchange initiated by one cluster to
supply a different facility.
For uniform capacities, Filtser and Gadekar gave a randomized FPT
$(3+\eps)$-approximation. They also proved that achieving a ratio below $1+1/e$
is NP-hard and ruled out such a ratio in FPT time under Gap-ETH.
Our packing construction raises the lower bound for uniform
co-located MSR to $2$ and establishes $\mathrm{W[1]}$-hardness
parameterized by~$k$ for both hard and soft capacities.

In important concurrent work, Dai and Li~\cite{daili2026capacitated}
study MSR in the supplier model. For uniform hard capacities, they
establish a lower bound of $3$ for deterministic polynomial-time
and deterministic FPT algorithms under $\mathrm{P}\ne\mathrm{NP}$ and $\mathrm{FPT}\ne\mathrm{W[1]}$,
respectively. They give a randomized FPT $(3+\eps)$-approximation
for this setting. For arbitrary hard capacities, they use a single
threshold to coordinate exchanges and obtain a deterministic FPT
$(5+\eps)$-approximation that also handles outliers. For soft
capacities without outliers, they give a randomized FPT
$(3.795+\eps)$-approximation. Their supplier reduction and our
co-located reduction both exploit saturation. In our construction,
every set point is also a client and every element point is a
candidate site.

\section{Preliminaries}\label{sec:methods}

Let $C$ and $F$ be the sets of clients and candidate sites in a finite
metric space $(P,d)$. In the co-located model $C=F=P$. In the supplier
model $C$ and $F$ are specified separately and may be disjoint.
Each site $w\in F$ has integer capacity $U_w\ge0$, equal to $U$
in the uniform case. Given an integer $k\ge1$, we may
open a set $A$ of at most $k$ facilities. Write $w_a\in F$ for
the site of facility $a\in A$.
Under hard capacities the sites are distinct, so we identify each
facility with its site. Under soft capacities several facilities
may share a site. A feasible assignment $\sigma:C\to A$ satisfies
$|\sigma^{-1}(a)|\le U_{w_a}$ for each $a\in A$. We minimize
\begin{equation}\label{eq:objective}
 \cost(A,\sigma)=\sum_{a\in A}\max_{x:\,\sigma(x)=a} d(w_a,x),
\end{equation}
with $\max\varnothing=0$. We may discard empty facilities.
Clients at open sites may be served elsewhere.

Write $[m]=\{1,\ldots,m\}$ and $B(y,r)=\{x\in P:d(x,y)\le r\}$.
We restrict balls to $C$ or $F$ when referring to clients or sites,
respectively. We use $n=|C|+|F|$ unless we explicitly set $n=|P|$
in the co-located model. Appendix~\ref{app:common} describes how to
detect infeasibility and handle zero cost, including empty demand.
Fix an optimal solution of cost $\OPT>0$ with $m\le k$ nonempty parts.
Part $i\in[m]$ has site $o_i$, client set $C_i$, load $m_i=|C_i|$
and radius $r_i^*$. We say that $i$ \emph{owns} the clients in
$C_i$. Let $R=\max_i r_i^*$.

In the pseudocode, \textsc{Guess} deterministically explores one
branch per choice or test outcome. The algorithm keeps the cheapest
feasible solution found across all branches. We analyze a
\emph{comparison branch} whose guesses agree with the fixed optimum.

We try each $m\le k$ and each positive client--site distance $R$.
For each pair $(m,R)$ we enumerate rounded radius profiles
$(r_1,\ldots,r_m)$ with maximum $R$. On the comparison branch
$r_i^*\le r_i\le R$ for all $i$. Each algorithm uses its own grid
to bound $S-\OPT$, where $S=\sum_i r_i$.

Given the open facilities $A$ and radius bounds $b=(b_a)_{a\in A}$,
$\textsc{Assign}(A,b)$ checks feasibility by maximum flow. Each client
$x$ can send its unit of flow to any facility $a$ with $d(x,w_a)\le b_a$.
Facility $a$ can send at most $U_{w_a}$ units to the sink.
An integral flow of value $|C|$ gives an assignment of cost at most
$\sum_a b_a$. If no such flow exists, \textsc{Assign} returns $\bot$.
To prove an $\alpha$-approximation, it therefore suffices to exhibit
one branch on which \textsc{Assign} succeeds and
$\sum_a b_a\le\alpha\OPT$.

We develop our algorithms for hard capacities. Cloning only the sites
to allow repeated openings would break co-location. Since at most
$h=\min\{k,|C|\}$ openings can be nonempty, we replace each point
by $h$ copies with the same roles and give each copy of site $w$
capacity $hU_w$. We project the assignment back by giving each
client copy weight $1/h$. We keep a separate flow node for each
opening, even at a shared site. By flow integrality, we can assign
each client to a facility that received a positive fraction of its
demand, without increasing any radius. Appendix~\ref{sec:soft-capacities}
proves the following lemma and shows how to separate copies by a
positive distance without loss in the approximation factor.

\begin{lemma}\label{lem:cloning}
For rational distances and fixed rational $\alpha\ge1$,
a deterministic $f(k)n^{O(1)}$-time $\alpha$-approximation
for hard capacities gives one for soft capacities with
the same dependence on~$k$, preserving co-location and uniformity.
For exact real distances the result holds for algorithms
using only affine operations and comparisons on distances.
\end{lemma}

\section{Tight Lower Bounds}\label{sec:barrier}

A single packing construction gives both lower bounds in
Theorem~\ref{thm:classification}. Fix $b\in\{2,3\}$ and a target
packing size $q$. We set the facility budget to $K=q+1$. A packing
of size $q$ lets us fill $q$ facilities at radius one, saving $b-1$
per facility relative to radius $b$. The extra facility serves the
remaining clients at radius $b$.

As in the supplier construction of Dai and Li~\cite{daili2026capacitated},
we use \emph{saturation}. With $KU$ clients and capacities at most $U>0$,
every feasible solution opens exactly $K$ facilities, each serving $U$
clients. Call an opening \emph{short} if its radius is below $b$.
The challenge under co-location is to ensure that the short openings
in any solution correspond to pairwise disjoint sets.

\begin{lemma}\label{lem:packing}
Let $\nu$ be the maximum number of pairwise disjoint sets
among $m\ge q\ge 1$ sets of size $L\ge 1$ on
$g\le(q+1)L-1$ elements. For $b\in\{2,3\}$ we can construct
in polynomial time a co-located instance with $KU$ clients
and budget $K=q+1$ such that, under both hard and soft capacities,
\[
                   \OPT=bK-(b-1)\nu .
\]
All capacities are $U$ for $b=2$ and belong to $\{U-1,U\}$
for $b=3$. The construction can meet any fixed lower bound on $U$.
\end{lemma}

\begin{proof}
Place one point per set and an auxiliary point on the left.
On the right, place $R\ge m+2$ copies of each element. With this many
copies, two short openings for intersecting sets cannot make up for the
overlap by serving extra clients on the left. Set $U=RL+1$. The number of
padding points we add on the right to reach saturation is
\[
 KU-Rg-m-1=R\big((q+1)L-g\big)+q-m\ge R+q-m>0.
\]
Distinct points on the same side are at distance two. Each set point
is at distance one from every copy of its elements. All other cross
distances are $b$. Two unit steps end on the same side, so the
triangle inequality holds.

For $b=2$, give every site capacity $U$. A right site reaches
at most $m+1<U$ clients at radius one. For $b=3$, give
left sites capacity $U$ and right sites capacity $U-1$.
Saturation then excludes all right sites. In either case
the auxiliary point reaches at most $m+1$ clients at short
radius. Hence every short opening is at a set point.

The union of two intersecting sets has at most $2L-1$ elements.
Even counting every left point, two short openings at their sites
can jointly reach at most
\[
             m+1+R(2L-1)=2U-(R+1-m)<2U
\]
clients. This also rules out two short openings at the same site
under soft capacities. Thus at most $\nu$ openings are short.
Each costs at least one since $U>1$, so $\OPT\ge bK-(b-1)\nu$.

Conversely, let each of the $\nu$ set points in a maximum packing
serve itself and its $RL$ element copies at radius one. Since
$\nu L\le g<(q+1)L$, we have $\nu\le q$. There are
$m+1-\nu\ge K-\nu$ unused left sites. Each can reach every client
within radius $b$, so we can split the remaining $(K-\nu)U$ clients
evenly among $K-\nu$ of these sites.
\end{proof}

\paragraph{Hardness from packing gaps.}
For every fixed $c>1$, distinguishing $\omega(G)\ge q$ from
$\omega(G)<q/c$ is NP-hard~\cite{cap-zuckerman} and
$\mathrm{W[1]}$-hard in $q$~\cite{cap-lin}. Here $\omega(G)$
denotes the clique number of $G$. Fix $0<\eps<1$ and take
$c=\lceil6/\eps\rceil$. By Appendix~\ref{app:gap}, we may assume
$12/\eps<q\le |V(G)|$.

Create $q$ groups, each containing one set per vertex.
For each pair of sets in different groups representing the same
vertex or two nonadjacent vertices, introduce a fresh element shared
only by that pair. Pad the sets to equal size using private elements.
Now add one new element to all sets in each group, using a different
element for each group. Repeat this last step until $g\le(q+1)L-1$.
Each round increases $g$ by $q$ and $L$ by one, so polynomially
many rounds suffice.

A packing chooses at most one vertex per group, and the
chosen vertices form a clique. Conversely, the vertices of
any clique of size at most $q$ can be placed in distinct
groups. Thus $\nu=\min\{q,\omega(G)\}$.

In the YES case, $\nu=q$, so Lemma~\ref{lem:packing} gives
$\OPT_{\mathrm{YES}}=q+b$. In the NO case, $\nu<q/c$, and
the same formula gives
\[
  \OPT_{\mathrm{NO}}>b(q+1)-(b-1)q/c
       >b(q+1-q/c)>(b-\eps)\OPT_{\mathrm{YES}} .
\]
The last inequality holds for both values of $b$ by our choice of
$c$ and $q$. A $(b-\eps)$-approximation would therefore distinguish
the two cases. The reduction is polynomial and sets $K=q+1$,
preserving both hardness results.

\paragraph{From two to three.}
Uniform capacities suffice for $b=2$. The obstacle for $b=3$ is that
a right site can reach its entire side at radius two. Reducing the capacity
of every right site to $U-1$ keeps all right points as clients and prevents
any of them from serving a full load. Thus a one-unit difference in
capacities suffices to raise the co-located lower bound from $2$ to $3$. For any fixed
$\zeta>0$, taking $RL\ge 1/\zeta$ gives $U/(U-1)\le 1+\zeta$,
proving Corollary~\ref{cor:separation}.

In the supplier model we can restrict the candidate sites directly.
Keep all points of the $b=3$ instance as clients. For each left point
$x$, create one copy $x'$ of capacity $U$. Use only these copies as
candidate sites. For distinct points with originals $x,y$, set their distance to
$\max\{1,d(x,y)\}$. This preserves the triangle inequality since all
positive original distances are at least one. Only the distance from
$x'$ to its own client $x$ increases, from zero to one. Every opening
serves $U\ge2$ clients, so its radius was already at least one.
Moving each opening from $x$ to $x'$ or back therefore preserves
both its load and its radius.

This proves the uniform supplier lower bound of three
even for disjoint client and facility sets.
For non-uniform capacities, add one site of capacity $U-1$
at distance three from every point. Saturation prevents it
from opening. This completes the lower bounds in
Theorem~\ref{thm:classification}.

Appendix~\ref{app:spch} gives a stronger time lower bound under the
Strongish Planted Clique Hypothesis. Appendix~\ref{app:ratio}
shows that NP-hardness persists in all eight variants
even when the maximum radius is within a factor $1+\eta$ of the
mean in every optimum, for any fixed $\eta>0$.

\section{A 3-Approximation for Arbitrary Capacities}
\label{sec:metric-overview}

Let $r_i$ be the rounded radius of an optimal cluster $C_i$.
A site of capacity at least $m_i$ may be useful for part $i$ even
if no client of $C_i$ lies within distance $3r_i$ of it. We can
send all $m_i$ clients of $C_i$ elsewhere and serve $m_i$ other
clients at the new site. The challenge is to coordinate these
exchanges across many parts. At saturation, even one extra client
would violate a facility's capacity.

\begin{theorem}\label{thm:families}
For both co-located and supplier MSR with arbitrary hard
or soft capacities, a deterministic $3$-approximation runs
in $2^{O(k^2)}n^{O(1)}$ time.
\end{theorem}

For hard capacities, fix an optimum with $m$ nonempty parts as in
Section~\ref{sec:methods}. View part $i$ as a label with $m_i$ slots.
We first describe exchanges that fill every slot. We then show how
coarse counts guide the choice of sites and how to keep the sum of
their radius budgets within $3\OPT$.

Only the proof uses the exchanges. The algorithm tests each choice
of sites and budgets by a single maximum-flow computation, without
guessing the loads $m_i$ or recovering the optimal clusters.

\subsection{Load-Preserving Exchanges}\label{sec:three-exchange}

Some parts, called \emph{anchors}, can receive clients from other
parts. Each anchor $u$ has a \emph{support} $B_u\supseteq C_u$
that its chosen site can serve within $3r_u$. Suppose the supports
together cover all clients, and partition the clients into groups
$X_u\subseteq B_u$, one per anchor. Membership in $X_u$ tells us
where we can send a client. Its owner in the optimum may be any part.

Consider the final pass of the search. A nonanchor $i$ is
\emph{direct} if we have already reserved a site that can serve
$C_i$ within $3r_i$. The remaining nonanchors are the \emph{sources}.
Give each source $i$ a new site $y_i$ of capacity at least $m_i$.
Suppose the anchors and direct facilities still serve their
original clients. Send every client in
$C_j\cap X_u$ from a source $j$ to anchor $u$. We must now relieve
the anchors of precisely the load they have gained and fill the
empty slots at the sources.

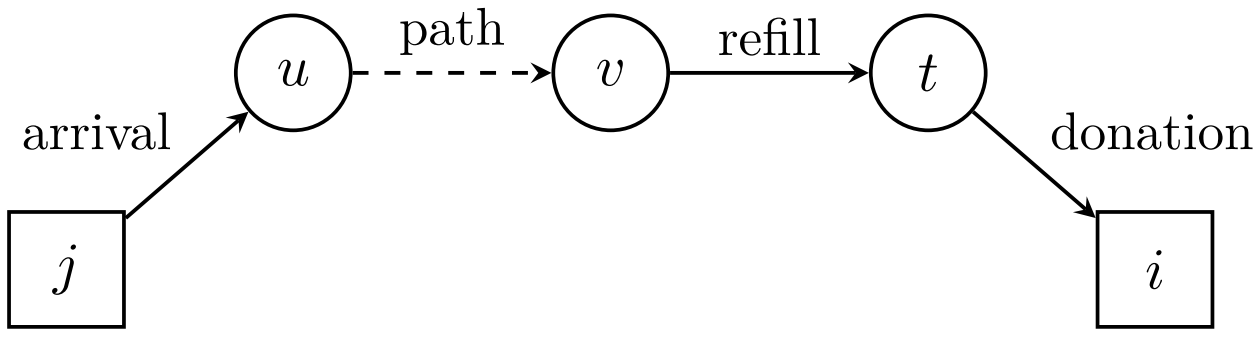
\begin{figure}[!htbp]
\centering
\begin{minipage}[c]{.518\linewidth}\centering
\begin{tikzpicture}[x=1mm,y=1mm,>=stealth,
   vertex/.style={draw, line width=.7pt, minimum size=7.6mm, inner sep=1pt},
   link/.style={->,line width=.72pt},
   tag/.style={above=1.6pt, font=\small,inner sep=1.4pt}]
 \node[vertex] (j) at (0,0) {$j$};
 \node[vertex,circle] (u) at (15,13) {$u$};
 \node[vertex,circle] (v) at (36,13) {$v$};
 \node[vertex,circle] (t) at (57,13) {$t$};
 \node[vertex] (i) at (72,0) {$i$};
 \draw[link] (j) -- node[midway,above left=1.1pt,inner sep=1.5pt,font=\small] {arrival} (u);
 \draw[link,dashed] (u) -- node[tag] {path} (v);
 \draw[link] (v) -- node[tag] {refill} (t);
 \draw[link] (t) -- node[midway,above right=1.1pt,inner sep=1.5pt,font=\small] {donation} (i);
\end{tikzpicture}
\end{minipage}\hfill
\begin{minipage}[c]{.47\linewidth}\centering
\renewcommand{\arraystretch}{1.16}
$\displaystyle c=\begin{pmatrix}\mathbf{1}&B\\B&B\end{pmatrix}
\quad\longrightarrow\quad
f=\begin{pmatrix}0&B+1\\\boldsymbol{B+1}&B-1\end{pmatrix}$
\end{minipage}
\caption{Each step moves a different client, and each anchor gains and loses one.
The dashed path may have length zero. Rows index sources $j,i$ and columns index
starting anchors ($u$ first). The row and column sums agree for every integer
$B\ge1$. Section~\ref{sec:idea-three} uses $B=3$.}
\label{fig:relay}
\end{figure}

Figure~\ref{fig:relay} shows how one arrival at $u$ can fill a slot at
a source $i$. Starting at $u$, each anchor on a path sends a client of
its own to the next anchor, which can serve that client in its
support. The last anchor $v$ sends a client to an anchor $t$, the
\emph{donor}, to replace a client that $t$ sends to $i$. We call the
client sent from $v$ to $t$ a \emph{refill}. This is the only step
that might require an anchor to serve a client outside its support.
If $u=v$, the arrival itself balances the departure of the refill.

Crucially, $j$ and $i$ can be different. Write $c_{ju}=|C_j\cap X_u|$
for arrivals from $j$ at $u$, and $f_{iu}$ for the number of exchanges
that start at $u$ and supply $i$. The conditions for balancing loads are
\[
  \sum_u f_{iu}=m_i \quad\text{for every source }i,\qquad
  \sum_i f_{iu}=\sum_j c_{ju}\quad\text{for every anchor }u.
\]
The first equality fills each source. The second balances each
starting anchor. In Figure~\ref{fig:relay}, the single arrival
from $j$ at $u$ can supply $i$, so $c_{ju}=1$ but $f_{ju}=0$.
This freedom to redistribute small entries lets us use coarse counts.

\subsection{Anchors and Quotas}\label{sec:anchor-groups-main}\label{sec:three-quota}\label{sec:three-round}

The groups $X_u$ determine where displaced clients enter the
exchange, and the counts $f_{iu}$ determine how many exchanges
start at $u$ and supply $i$. Before choosing the groups and
controlling these counts, we set aside enough radius budget to
cover the cost of rounding.

\paragraph{A gap below the largest radius.}
After the preprocessing of Appendix~\ref{app:common} assume $k\ge2$
and $\OPT>0$. Guess $m$ and $R=\max_i r_i^*$. The budgets $3r_i$
sum to $3S$, which can exceed $3\OPT$. We seek
a scale $\rho>0$ such that every rounded radius below $R$ is at
most $R-\rho$ and $S-\OPT\le 2\rho/3$. The gap will let us save
$2\rho$ at a single anchor, enough to offset the entire excess.

To choose the gap, let $\Delta_i=R-r_i^*$ and
$\rho_j=2^{-j}R$. Then
\[
 \sum_{j=0}^{4k-1}\ \sum_{i:\Delta_i\le\rho_j}
             \frac{\Delta_i}{\rho_j}\le 2k .
\]
For each positive $\Delta_i$ the included terms double and the
last is at most one. Averaging over the $4k$ scales gives a
choice $\rho=\rho_j$ with
$\sum_{i:\Delta_i\le\rho}\Delta_i\le\rho/2$.
Call the labels with $\Delta_i\le\rho$ \emph{top} labels and
round their radii to $R$. Round all other radii up to multiples
of $\rho/(6k)$. Since $R-\rho$ is a grid point, every nontop
radius is at most $R-\rho$. In particular,
\[
    S=\sum_i r_i\le \OPT+\rho/2+k\cdot\rho/(6k)
      =\OPT+2\rho/3.
\]
We enumerate the scales and rounded profiles using $O(k^2)$ bits,
as each label has at most $1+6k2^{4k}$ choices. Among the top
labels choose one of minimum load, denoted by $g$. Guess $g$
and its site $o_g$ in at most $kn$ choices. The original radius
$r_g^*$ may be smaller than $R$.

\paragraph{Building the cover.}
Start with $g$ as an exact anchor with $p_g=o_g$ and support $B_g=B(o_g,R)$.
Every other anchor $t$ has a witness $p_t\in B(o_t,r_t)$. Its support
$B_t=B(p_t,2r_t)$ contains $C_t$, and every site in
$F\cap B(p_t,r_t)$ covers $B_t$ within $3r_t$. The witness may lie
outside $F$ or outside $C_t$. Throughout, we restrict supports and
groups to clients.

We work in passes. A nonanchor without a reserved site is
\emph{pending}. Those still pending on the final pass are the
sources. Initially every label except $g$ is pending.
Whenever a client is uncovered,
take the first such client $x$ and guess its owner $j$. Since
$C_t\subseteq B_t$ for each anchor $t$, $j$ is a nonanchor.
Release any site reserved for $j$ and make $j$ an anchor with
$p_j=x$. Further anchors may arise from trials in the next
subsection. Each new anchor enters the cover by the same rule
for grouping clients.

\paragraph{Which anchor should take an arrival?}
Suppose we can refill a donor with a client of $v$. To use this
refill for an arrival at $u$ we need a path from $u$ to $v$.
Give arc $a\to b$ between anchors weight $|C_a\cap B_b|$, the
number of clients of $a$ that $b$ can accept within its support.
Let $\lambda(a,b)$ be the largest minimum arc weight on a directed
path from $a$ to $b$, with $\lambda(a,a)=\infty$.

Start with $X_g=B_g$. When $j$ becomes an anchor, give it the
newly covered clients. For each old group $X_u$, move its overlap
$X_u\cap B_j$ to $j$ if $\lambda(j,u)>\lambda(u,j)$ in the enlarged
graph. The algorithm needs just one comparison bit per pair of
anchors. After its creation, each group can only shrink.

Partition the covered clients into cells by membership in the
supports. Clients of a cell $A$ entered the same group and have
always moved together. For every anchor $v$ the rule guarantees

\begin{equation}\label{eq:anchorpath}
    A\subseteq X_u \quad\Longrightarrow\quad
    \lambda(u,v)\ge |C_v\cap A|.
\end{equation}
Thus if $v$ owns $h$ clients in $A$, each arc of some path from
$u$ to $v$ offers at least $h$ clients for transfer.

To prove~\eqref{eq:anchorpath}, use induction on insertions.
The claim holds for $g$ alone. Old paths persist as cells split,
and newly covered clients have no old anchor as owner. Consider a
cell $A$ in the overlap of $X_u$ with the new support $B_j$.
If $u$ keeps $A$, then $\lambda(u,j)\ge\lambda(j,u)\ge |C_j\cap A|$
by the arc $j\to u$. If $j$ takes $A$, fix an old anchor $v$.
The old path from $u$ to $v$ followed by $v\to j$ shows that
$\lambda(u,j)\ge |C_v\cap A|$. The comparison gives a path of
at least this strength from $j$ back to $u$. Continuing to $v$
and deleting cycles proves the claim.

In each pass, refine the cells by membership in the service balls
$B(y_i,3r_i)$ at the reserved sites $y_i$ of the direct labels.
The bound persists under refinement. Each label contributes at
most one set, so there are at most $L=2^k$ nonempty cells.
Exchanging clients within a cell preserves membership in all
supports and direct service balls.

\paragraph{Which counts matter?}
The directed graph tells us how to pass load between anchors.
To decide how many exchanges should start at each anchor for
each pending part, we use a bipartite graph with pending parts
on one side and anchors on the other. Its edges are the positive
entries of $c_{iu}=|C_i\cap X_u|$.

A trial site for $i$ will need to reach a quota $q_{iu}\le c_{iu}$
of clients in each group $X_u$. A small positive count can force
the site to reach a particular group even when we can supply $i$
entirely by exchanges from other groups. We drop this requirement
if we can absorb the count along a path of much larger entries.
Use count levels with ratio
\[
  T=2^{\max\{\lceil\log_2(4k^2)\rceil,\lceil(\log_2 n)/k\rceil\}} .
\]

Give each edge $(i,u)$ level
$b_{iu}=1+\lfloor\log_T c_{iu}\rfloor\le k+1$.
Let $\beta_{iu}$ be the largest minimum level on an undirected
path between $i$ and $u$. The direct edge is one such path. Set
\[
 q_{iu}=
 \begin{cases}
 T^{b_{iu}-1} & c_{iu}>0\ \text{and}\ b_{iu}\ge\beta_{iu}-1,\\
 0 & \text{otherwise}.
 \end{cases}
\]
The algorithm guesses these quotas. It only needs the existence of
the following matrix to certify feasibility.

\begin{lemma}\label{lem:three-quota}
There is a nonnegative integer matrix $f$ with the margins of $c$
and $f_{iu}\le 2Tq_{iu}$ for every entry.
\end{lemma}
\begin{proof}
Take a maximum spanning forest with weights $b$. Its paths attain
$\beta$, since replacing a lightest path edge by a heavier crossing
edge would improve the forest. Each positive entry with zero quota
is a nontree edge. Subtract its full count and add and subtract
that count alternately along the forest path, starting and ending
with addition. Both margins stay fixed. Each affected tree entry
originally has more than $T$ times the removed count, by the gap
of two levels. Over at most $k^2$ removals it changes by at most
$k^2/T\le1/4$ of its original value. On every retained edge we thus have $f_{iu}\le 2c_{iu}<2Tq_{iu}$.
\end{proof}

For example, take $B=T^2$ in Figure~\ref{fig:relay}. The three entries
equal to $B$ form a path of level three. We omit the level-one
entry, redistribute one unit along the path, and keep both margins.
The matrix specifies how many exchanges to start at each anchor.
We still need sites where the sources can receive the clients
that complete these exchanges.

\subsection{Independent Trial Batches and Site Selection}\label{sec:three-search}

We now explain how to find sites that allow the exchanges of
Figure~\ref{fig:relay}. A trial for $i$ serves two purposes. If it
reveals a site or a witness, we update one label and start a new
pass. If we can conduct many trials without an update, the trials
themselves provide a site for $i$ and a supply of refills.

We first explain the tests in Algorithm~\ref{alg:three} on the
comparison branch, where we can refer to the optimal clusters.
We then specify which outcomes the search enumerates.

\paragraph{A batch for one pending part.}
Use $P=TM^2$ trials per batch, with $M=(8kL)^6$.
Start each batch with all unreserved sites and all clients.
At an available site $y$ let $D_y$ consist of the remaining
clients in $B(y,r_i)$. Choose a trial $(y,D_y)$ by maximizing
\[
  \min\{U_y,|D_y|\}\qquad\text{subject to}\qquad
  |D_y\cap X_u|\ge q_{iu}\quad\text{for every anchor }u .
\]
Break ties by site order. Remove $y$ and $D_y$ for the rest of
this batch. A branch with no admissible site ends. Sets in one
batch are disjoint, while batches for different labels can use
the same sites and clients.

Say that $j$ \emph{qualifies} in a trial $(y,D)$ if $C_j$ contains
at least a $1/(2k)$ fraction of some nonempty trial cell $D\cap A$.
Apply the first applicable rule on the comparison branch.
\begin{enumerate}
\item If $y=o_j$, fix $j$ at $y$ as an \emph{exact anchor}. Keep
its witness and support if it is already an anchor. Otherwise set
$p_j=y$ and $B_j=B(y,2r_j)$.
\item If a nonanchor $j$ qualifies, promote it to an anchor. The
hitting list on the corresponding $D\cap A$ at density $1/(2k)$
contains a witness in $B(o_j,r_j)$ by Appendix~\ref{app:common}.
\item If $D$ meets $C_i$, reserve $y$ for $i$ and make $i$ direct.
\end{enumerate}
Each update releases the old reservation of the affected label,
discards the trials and starts a new pass. An exact anchor keeps
its site permanently. Since the first rule takes priority, only
exact anchors reserve optimal sites. In particular $o_i$ remains
available until a trial meets $C_i$ or triggers a restart.
Until then, all clients in $C_i$ are also available, so $o_i$
certifies a trial score of at least $m_i$ because $q_{iu}\le c_{iu}$.
This proves $U_y\ge m_i$ in the third rule. A common client of $D$
and $C_i$ puts all of $C_i$ within $3r_i$ of $y$.

Each label can become direct, become an anchor and become exact at
most once each. Hence at most $3k$ trials trigger restarts. Adding
an anchor to cover an uncovered client continues the current pass.

\begin{algorithm}[!t]
\caption{A $3$-Approximation for Arbitrary Capacities}
\label{alg:three}
\algio{A feasible hard-capacity instance $(C,F,d,(U_w)_{w\in F},k)$ after preprocessing (Appendix~\ref{app:common}).}
{A feasible solution $(A,\sigma)$ of cost at most $3\OPT$.}
\begin{algorithmic}[1]
\FOR{each rounded radius profile $(m,R,\rho,(r_i)_{i=1}^m)$}
  \STATE \textsc{Guess} $g\in[m]$ with $r_g=R$ and its site $o_g\in F$
  \STATE \textsc{Guess} a quota code and a restart count $s\in\{0,\ldots,3k\}$
  \STATE Fix $g$ as an exact anchor with $p_g=o_g$ and $X_g=B_g=B(o_g,R)$
  \STATE Mark all other parts as pending
  \FOR{$t=0,\ldots,s$}
    \WHILE{some client lies outside all anchor supports}
      \STATE Let $x$ be the first such client
      \STATE \textsc{Guess} the owner $j$ of $x$ among the nonanchors
      \STATE Release any site reserved for $j$
      \STATE Make $j$ an anchor with $p_j=x$ and $B_j=B(x,2r_j)$
      \STATE \textsc{Guess} path comparisons and update groups $X_u$\linemark{comparisons}
    \ENDWHILE
    \STATE Partition the clients into cells
    \IF{$t<s$}
      \STATE \textsc{Guess} a pending part $i$ and a trial index $h$
      \STATE Update $\mathcal S$ in place via $\hyperref[alg:batch]{\textsc{BuildBatches}}(\mathcal S,(i,h))$\linemark{batches}
    \ENDIF
  \ENDFOR
  \STATE Let $I$ be the set of parts still pending
  \STATE $(\mathcal B_i)_{i\in I}\gets\hyperref[alg:batch]{\textsc{BuildBatches}}(\mathcal S,\bot)$\linemark{full-batches}
  \STATE $(A,b)\gets\hyperref[alg:sites]{\textsc{ChooseSites}}(\mathcal S,(\mathcal B_i)_{i\in I})$\linemark{choose}
  \STATE Compute $\sigma\gets\textsc{Assign}(A,b)$ by maximum flow
  \SHORTIF{$\sigma=\bot$}{discard this branch}
\ENDFOR
\STATE \textbf{return} a minimum-cost feasible pair $(A,\sigma)$ over all branches
\end{algorithmic}
\end{algorithm}

\paragraph{The last pass.}
Suppose all batches finish without an update. In every nonempty
trial cell the nonanchors together own at most half the clients,
by the second rule. Thus some anchor qualifies in that cell.
For each source $i$, call an anchor $t$ \emph{frequent} if it
qualifies in at least $P/(2k)$ trials of batch $i$. Write $H_i$
for this set. Even together, the anchors outside $H_i$ qualify
in fewer than half the trials.

Choose a site $w_t\in F\cap B(p_t,r_t)$ for each anchor $t$,
keeping exact sites fixed. For every $i$ with $t\in H_i$, require
$B(w_t,r_t)$ to meet at least $P/(2k)$ trial sets of batch $i$.
The true site $o_t$ passes because each trial in which $t$ qualifies meets
$C_t$. The capacity lists of Appendix~\ref{app:common} let us choose
the other sites successively, avoiding reservations and previous
choices. One branch preserves every optimal site still needed and
obtains $U_{w_t}\ge m_t$ for all $t$. Every trial set met by
$B(w_t,r_t)$ lies within $r_t+2r_i$ of $w_t$, since its diameter
is at most $2r_i$.

For each source $i$ we select one trial $(y_i,D_i)$, called its
\emph{core}, whose site is free and whose qualifying anchors are
all frequent. The core identifies potential donors for $i$.
To refill a donor $t$, we use the trial sets of batch $i$ that
meet $B(w_t,r_t)$. The core itself need not meet this ball.

For $t\in H_i$ and $q_{iu}>0$, the trial sets meeting $B(w_t,r_t)$
together contain at least $Pq_{iu}/(2k)$ distinct clients in $X_u$.
By Lemma~\ref{lem:three-quota}, at most $2Tq_{iu}$ exchanges start
at $u$ and supply $i$. This surplus lets us realize the exchanges
even when different batches compete for clients.

\paragraph{What the algorithm guesses.}
Algorithm~\ref{alg:three} guesses the restart count $s$ and a code
for all quota rows. Its state $\mathcal S$ records the rounded
radii, label types, witnesses, reservations, groups, cells and
decoded quotas. Line~\ref{line:comparisons} guesses path comparisons
without computing arc weights. For a restart at $(i,h)$,
\textsc{BuildBatches} needs only the first $h$ trials of batch $i$
(line~\ref{line:batches}). The search guesses the update and any
required label, cell and witness.

Line~\ref{line:full-batches} builds the final batches. At
line~\ref{line:choose}, \textsc{ChooseSites} guesses the sets $H_i$,
the choices from the capacity lists, one core per source and the
radius budgets. Algorithms~\ref{alg:batch} and~\ref{alg:sites} in
Appendix~\ref{sec:three-code} give both procedures. Only solutions
that pass the flow test compete for the minimum.

\subsection{Approximation Guarantee and Running Time}\label{sec:three-cost}\label{sec:three-proof}

The difficulty in realizing all exchanges is that two cores can
claim the same client. We need enough replacements, and we need to
control how many donors can incur extra cost for the same source.
The following lemma gives both guarantees.

\begin{lemma}\label{lem:three-loads}
On the final comparison pass, the anchor sites chosen above admit
a choice of cores with distinct available sites and the following
assignment.
Each label keeps its load $m_i$. Direct labels retain their service
bounds and anchors serve within their supports except for refills.

\nopagebreak
A refill for anchor $t$ associated with source $i$ lies within
$r_t+2r_i$ of $w_t$. Each source $i$ serves within $3r_i$ of $y_i$.
Among the anchors receiving refills for $i$, at most one donor $t$
has $r_t\le r_i$. In that case $i$ serves within $r_i+2r_t$ of $y_i$.
No top source requires a refill at $g$.
\end{lemma}

We give the main argument here. Appendix~\ref{sec:three-batches}
proves that suitable cores exist, and Appendix~\ref{sec:concentrate}
proves that the transfers can all use distinct clients.

Mark $m_i$ clients of $D_i$ for source $i$. For each cell $A$
meeting $D_i$, designate an anchor $t$ that owns at least a
$1/(2k)$ fraction of the clients in $D_i\cap A$. Cancel the marks
of $i$ in $A$ if $r_t\le r_i$. If several marks remain on a client,
keep one from a source of minimum radius.

Suppose $i$ loses $h>0$ marks. Replacing each lost mark in its own
cell could force several donors to exceed their budgets. Instead,
we choose a cell accounting for at least $h/(2L)$ losses.
Its designated anchor $t$ determines how we fill all $h$ slots. Only $t$
can then incur extra cost for $i$, and a saving at $i$ covers any
such cost.

If $r_t>r_i$, the losses in this cell are to cores of radius at
most $r_i$. Each such core shares a client with $D_i$, so it lies
within $3r_i$ of $y_i$. The small overlap guaranteed by
Lemma~\ref{lem:three-cores} leaves enough replacements in the
same cell outside $D_i$. If $r_t\le r_i$, draw all $h$ clients
directly from $C_t$. A common client of $D_i$ and $C_t$ puts
$C_t$ within $r_i+2r_t$ of $y_i$. This bounds the entire radius
at $i$, since its surviving marks lie within $r_i$.

For a top source all marks are canceled. The cells designated
to $g$ together contain at most $2km_g/M<m_i/2$ marks by the
overlap bound and the choice of $g$. We may therefore exclude them
when choosing the cell of large loss. This ensures that no top
source asks for a refill at $g$.

For each surviving mark or replacement we borrow a client of its
designated anchor in the same cell. Together with direct donations,
the borrowed clients fill $m_i$ slots. Pair the donors of these slots
with starting anchors according to $f_{iu}$. For a donor $t$ paired with $u$,
many potential refills in $X_u$ belong to a single anchor $v$
in one cell (Appendix~\ref{sec:three-batches}). By~\eqref{eq:anchorpath},
a path from $u$ to $v$ can carry the required transfers, as in
Figure~\ref{fig:relay}. After restoring the
loads, we use the cell permutation of Lemma~\ref{lem:cell} to
exchange the borrowed clients for the intended ones.

\paragraph{Paying for the refills.}

Start with a budget of $3r_i$ for each label $i$. Direct labels
stay within budget. Each anchor $t$ can serve its support within
$3r_t$, so only refills can raise its cost.

Consider the refills associated with a source $i$ in
Lemma~\ref{lem:three-loads}. Whenever $r_t>r_i$, the refill at
$t$ costs at most $r_t+2r_i\le3r_t$. There is at most one other
donor $t$ for this source. If it exists, $i$ itself uses radius
at most $r_i+2r_t$. Its saving covers the entire possible increase
at $t$, since
\[
 \underbrace{(r_i+2r_t)}_{\text{radius at }i}
 +\underbrace{(r_t+2r_i-3r_t)}_{\text{extra radius at }t}
 =3r_i .
\]
If several sources use the same donor, only the largest increase
at that donor counts. Thus each source pays at most once.

It remains to recover the rounding error. The reserved anchor $g$
serves its support within $R$, even when an exchange passes through
$g$. No top source requires a refill there. By the gap in
Section~\ref{sec:three-round}, every source $i$ that does refill
$g$ has $r_i\le R-\rho$. Thus we can give $g$ the budget
\[
 b_g=\max\bigl(\{R\}\cup
 \{R+2r_i:i\text{ is a source with }r_i<R\}\bigr)\le 3R-2\rho.
\]
The total budget is therefore at most
\[
 3S-2\rho\le3(\OPT+2\rho/3)-2\rho=3\OPT .
\]

These budgets can be enumerated directly. For each source, try
$3r_i$ and $r_i+2r_t$ for every anchor $t$. For each anchor, try
its initial budget ($R$ at $g$ and $3r_t$ elsewhere) and
$r_t+2r_i$ for each source $i$. This includes the maximum required
by any collection of refills.

\paragraph{Encoding all passes.}
Since batches are independent, a restart needs only the quota row
of the batch that triggers it. The final pass needs one row per
source. Thus the search reads at most $3k+k=4k$ rows. Recording
each level separately would still cost $O(k^2\log(2k))$ bits.

To save the logarithmic factor, we arrange the requests in rows
with one column per anchor. We split the entries into rectangles
so that all anchors of a rectangle are present when its first row
is requested. We decode each rectangle from the last row to the
first. Every part pending in a later pass was already pending in
the current pass, and the groups $X_u$ can only shrink over time.
The maximum bottleneck level among the decoded paths between the
two endpoints, taken to be zero if no path exists, therefore gives
a lower bound on the current bottleneck level.

A retained entry can fall at most one level below this bound.
Each increase above the bound raises the weight of a spanning
forest, limiting the total cost of encoding the increases.
Lemma~\ref{lem:joint-rows} in Appendix~\ref{sec:three-code} gives
an $O(k^2)$-bit encoding for the entire sequence.

\paragraph{Remaining choices.}
There are $3k+1$ choices for $s$. Each pair of anchors needs
one comparison bit on insertion.
The sets $H_i$ take $O(k^2)$ bits in total. Each restart specifies
an update and its labels, and may require a trial index, a cell
and a hit from a list of size $O(k\log(2nk))$. The final pass
specifies one core index per source. Together the trial indices
give
\[
  P^{O(k)}=(2^{O(k)}n^{O(1/k)})^{O(k)}=2^{O(k^2)}n^{O(1)}
\]
choices. By Lemma~\ref{lem:joint-rows} and
Appendix~\ref{app:common}, including the quota rows, radius grid,
site lists, hits and budgets preserves this bound. Each branch
computes $O(kP)$ trials with polynomial work per trial and
polynomial bit complexity for rational inputs.

\begin{proof}[Proof of Theorem~\ref{thm:families}]
Take the rounded profile and initial anchor of
Section~\ref{sec:three-round} and choose $s$ equal to the number
of trial restarts on the comparison branch. Lemma~\ref{lem:joint-rows}
supplies a single code for the required quotas. Thus
Algorithm~\ref{alg:three} can reproduce the groups and updates
at every restart and reach the final pass $t=s$. The sites and
assignment of Lemma~\ref{lem:three-loads} then fit a budget vector
enumerated by Algorithm~\ref{alg:sites} of sum at most $3\OPT$.
Consequently \textsc{Assign} succeeds on this branch. Taking the
cheapest feasible solution gives the claimed ratio within the
running time above.

The argument permits witnesses outside $F$ and applies to both
site models. Lemma~\ref{lem:cloning} extends the guarantee and
running time to soft capacities.
\end{proof}

\section{A 2-Approximation for Uniform Co-located MSR}
\label{sec:uniform-overview}

The exchanges in Section~\ref{sec:metric-overview} preserve the load
of each facility. For uniform co-located MSR we allow these loads
to change. Every client is a candidate site of capacity $U$, so
we can choose each facility's site to support all its transfers.

\begin{theorem}\label{thm:routing}
For co-located MSR with uniform hard or soft capacities,
a deterministic $2$-approximation runs in
$2^{O(k^4\lk)}n^{O(1)}$ time.
\end{theorem}

Consider hard capacities. A trial ball $B(y_i,r)$ that meets
$B(o_t,r)$ can extend as far as $3r$ from $o_t$. Opening at a
common client covers both balls at radius $2r$. The difficulty
arises when several trial balls meet $B(o_t,r)$ at different
points and we have only one opening for $t$.

Suppose facilities $u$ and $t$ have tentative loads $U+1$ and $U-1$.
When $t$ takes a client from $u$, one unit of spare capacity,
or a \emph{vacancy}, moves from $t$ to $u$. A third facility
could instead take a client from $u$ and give one to $t$.
Both routes balance the loads but may require different sites.

In Algorithm~\ref{alg:uniform-search}, \textsc{Scan} identifies donors
and \textsc{Postorder} determines where vacancies are needed. Only
then does \textsc{Orient} choose routes and sites together.

\subsection{Pivots and Candidate Sites}\label{sec:uniform-sites}

To defer the choice of a facility's site, we track which clients
it can serve from every candidate site. We analyze the comparison
branch of Section~\ref{sec:methods}. A final flow test verifies
each candidate solution.

Here $P=C=F$ and $n=|P|$. After the preprocessing in
Appendix~\ref{app:common}, solve instances with $k<4$ or $n\le 400k^5$
exactly by enumeration. For all other instances, round the radii
up to multiples of $R/(6k)$, obtaining
\[
 S=\sum_i r_i\le\OPT+R/6.
\]
A budget of $2r_i$ per part therefore suffices if we save $R/3$ overall.
We will do so by guessing one part $\ell$ and keeping its center $o_\ell$.
Set $Q=\lfloor U/(32k)\rfloor$ and call a part \emph{large} if
$m_t>Q/k$. All small parts together have at most $Q$ clients.
If any small part has $r_i\ge R/3$, choose one as $\ell$.
Otherwise choose a large part $g$ of rounded radius $R$ as $\ell$.

\paragraph{Sites that can move.}
A \emph{pivot} is a part $t$ with a known witness $w\in B(o_t,r_t)$.
Opening at $w$ with radius $2r_t$ covers $C_t$. Make $\ell$ a pivot
and use the hitting lists of Appendix~\ref{app:common} to find witnesses
for all large parts. For a set $W_t$ of witnesses and extra radius
$a$, the common coverage is
\[
 K_t(a)=\bigcap_{w\in W_t}B(w,2r_t+a).
\]

Adding a witness can shrink $K_t(a)$, but $K_t(0)$ always contains $C_t$.
If we \emph{reveal} the true site $o_t$, we use
$K_t(a)=B(o_t,r_t+a)$ instead. We reserve each revealed large site
and, since it is a client, \emph{pin} it to its guessed original part.

An unpinned client outside all $K_t(0)$ must belong to a nonpivot.
We guess its part and \emph{promote} that part to a pivot with the
uncovered client as witness. A promotion or revelation starts a fresh
stage at line~\ref{line:stage}, even during \textsc{Postorder}. We keep
the pivots, pins and witnesses, release temporary sites and choose
fresh witnesses for the large pivots. Each part can be promoted once
and revealed once, giving at most $2k+1$ stages.
Appendix~\ref{mix-sec:reservations} gives the reservation rules.

\paragraph{Attachments and backups.}
For a nonpivot $i$, guess the set $N_i$ of \emph{eligible} pivots $t$,
defined by $o_i\in K_t(r_i)$. Eligibility implies $C_i\subseteq K_t(2r_i)$.
We can thus \emph{attach} several eligible parts to $t$ by paying only
the largest of the increases $2r_i$. Each attachment frees an opening.
First attach each nonpivot eligible at a small pivot to one such
pivot. All small parts together have load at most $Q$.
A large pivot may already be full, so we also need to pay for a
\emph{backup} of radius $r_t$ at a separate facility.

At each large pivot $t$ other than $g$ (if present), attach all
remaining eligible parts if their budgets cover both the largest
increase and the backup radius $r_t$. For example, two parts with
$2r_i\ge2r_j\ge r_t$ suffice. Thus at most one remaining eligible
$i$ can have $r_i>r_t$. Call $t$ a \emph{short} neighbor of such
an $i$. Appendix~\ref{mix-sec:attach} uses savings at revealed short
neighbors to leave each remaining nonpivot with at most one
revealed short neighbor. We call the remaining nonpivots
\emph{active}.

\paragraph{Grouping the clients.}
An active part $i$ may have its own \emph{primary} facility or
share an opening with another part. Its primary can take clients
outside $C_i$. To estimate how many, we group clients by their
first covering pivot. If clients of $t$ join $h$'s group, the
order guarantees a path back to $t$.

Let $D_t$ be disjoint client sets and let $L_t\supseteq D_t$ be service
sets. Give the arc $u\to v$ weight $|D_u\cap L_v|$.
At level $b$ keep only arcs of weight at least $b$.

\begin{lemma}\label{mix-lem:stable}
There is an order such that, on assigning each covered point to
its first covering pivot, the group $G_h$ assigned to $h$ satisfies
\[
 |D_t\cap G_h|=b>0\quad\Longrightarrow\quad
 h,t\text{ lie in the same strong component at level }b .
\]
\end{lemma}
\begin{proof}
Let $r(u,v)$ be the highest level at which $u$ reaches $v$,
with value zero if no positive level suffices.
Put $u$ before $v$ whenever $r(u,v)>r(v,u)$. If these preferences
formed a cycle, choose an edge $u\to v$ minimizing $r(u,v)$ on it.
The remaining edges give a path from $v$ back to $u$ at that
level, a contradiction. Take any linear extension. If $t\ne h$,
the $b$ clients give $r(t,h)\ge b$. Since $h$ precedes $t$,
also $r(h,t)\ge b$.
\end{proof}

For the \emph{trial groups}, take the unpinned clients of each large
pivot as $D_t$ and $K_t(0)$ as $L_t$. Guess the order and group only
unpinned clients outside the small pivots' coverage. These include
every unpinned client of an active part $i$, since coverage by a
small pivot would make $i$ eligible there. For each such $i$, split
each group by $B(o_t,r_t)$ if $i$ has a revealed short neighbor $t$.
Let $c_{iA}$ count the unpinned clients of $i$ in a resulting cell $A$.
Guess a lower endpoint $q_{iA}$ with $q_{iA}\le c_{iA}\le9q_{iA}/8$.

\paragraph{Finding donors.}
In \textsc{Scan}, a trial for $i$ covers its pins with $B(y,r_i)$, where
$\{t:y\in K_t(r_i)\}=N_i$. In each \emph{positive} cell $A$ ($q_{iA}>0$), it
offers $\lceil7q_{iA}/8\rceil$ clients. \textsc{Scan} packs trials
with disjoint offers. If too many clients of a tested set belong
to a nonpivot, a hitting list supplies a witness and we start
a new stage. Otherwise some pivot $t$ owns a large share of the
offers in $A$. A trial meeting $C_t$ has $y\in K_t(r_i)$, so $t$
is eligible.

For each active $i$ with unpinned clients, the scan either reserves
pools for its primary, possibly merging it with a pivot, or designates
one owner per positive cell as its \emph{donor}. We call $i$
\emph{removed} in the first case and a \emph{source} in the second.
All short designations for $i$ use the same revealed pivot.
For each nonshort donor $t\ne g$, save a trial and a witness $x_{it}$
in the intersection of its ball with $B(o_t,r_t)$
(Lemma~\ref{mix-lem:peeling}). Active parts with only pins are placed after the other primaries.

Each new source ends a scan. After adding its witnesses, recheck
coverage and guess whether any $N_i$ shrinks or a strong component
splits at a level in Appendix~\ref{mix-sec:coarse}. Either event
clears trial data and releases private sites while retaining
witnesses. Recompute attachments at line~\ref{line:attach} if
eligibility changes, or regroup at line~\ref{line:groups} for a
split alone. If neither occurs, retain groups and donors and scan
again. A full scan with no new source fixes the pools.

\begin{algorithm}[!htbp]
\caption{A $2$-Approximation for Uniform Co-located MSR}
\label{alg:uniform-search}
\algio{A feasible preprocessed instance $(P,d,k)$ with hard capacity $U$, $k\ge4$ and $|P|>400k^5$.}
{A feasible solution $(A,\sigma)$ of cost at most $2\OPT$.}
\noindent\textbf{Restart:}\enspace On any promotion or revelation, resume at line~\ref{line:stage}.\par
\begin{algorithmic}[1]
\FOR{each rounded radius profile $(m,R,(r_i)_{i=1}^m)$}
  \STATE \textsc{Guess} the set $L$ of large parts, a part $\ell$ and its site $o_\ell$
  \STATE Initialize $\mathcal S$ with pivots $L\cup\{\ell\}$ and fix $\ell$ at $o_\ell$
  \STATE Start a new stage and release temporary sites\linemark{stage}
  \STATE Pin revealed large sites and add fresh witnesses
  \SHORTIF{some $x$ is uncovered}{\textsc{Guess} and promote its owner}\linemark{uncovered}
  \STATE \textsc{Guess} eligible sets $N_i$ and compute \hyperref[mix-sec:attach]{attachments}\linemark{attach}
  \STATE \textsc{Guess} which active parts have only pins
  \STATE \textsc{Guess} a pivot order and form \hyperref[mix-sec:coarse]{trial groups}\linemark{groups}
  \STATE Form cells and \textsc{Guess} the cell quotas $q=(q_{iA})$
  \REPEAT
    \STATE Clear only the temporary pools and mergers
    \STATE $\mathcal S\gets\hyperref[mix-sec:peel]{\textsc{Scan}}(\mathcal S,q)$\linemark{scan}
    \STATE Apply line~\ref{line:uncovered} after each new witness
    \SHORTIF{some $N_i$ shrinks}{resume at line~\ref{line:attach}}
    \SHORTIF{a relevant component splits}{resume at line~\ref{line:groups}}
  \UNTIL{a full scan designates no new source}\linemark{scanend}
  \STATE \textsc{Guess} the order for load groups and refine the counts\linemark{load}
  \STATE Build the \hyperref[mix-sec:mixdp]{count graph} $G$ from the refined counts
  \STATE Compute a maximum spanning forest $F$ of $G$
  \STATE Root each tree of $F$ at a pivot
  \STATE $\Pi\gets\hyperref[alg:postorder]{\textsc{Postorder}}(G,F)$\linemark{postorder}
  \STATE $\mathcal D\gets\hyperref[alg:orient]{\textsc{Orient}}(G,\Pi)$\linemark{orient}
  \STATE Extend $\mathcal D$ to active parts with only pins
  \STATE Add \hyperref[mix-sec:transfer]{backups} for large pivots with attachments or mergers\linemark{backup}
  \STATE Merge coincident sites at their largest radii to get $(A,b)$
  \STATE Compute $\sigma\gets\textsc{Assign}(A,b)$ by maximum flow
  \SHORTIF{$\sigma=\bot$}{discard this branch}
\ENDFOR
\STATE \textbf{return} a minimum-cost feasible pair $(A,\sigma)$ over all branches
\end{algorithmic}
\end{algorithm}

\subsection{Computing Vacancy Transfers}\label{sec:uniform-counts}

\textsc{Scan} identifies donors without fixing the clients of a
source. \textsc{Postorder} now decides how many clients its primary
takes from each donor's cells.

\paragraph{The ideal calculation.}
Each unpinned client of an active part has a \emph{trial group}
for primary selection and a \emph{load group} for the initial pivot
counts. To form load groups $Y_v$ on all unpinned clients, apply
Lemma~\ref{mix-lem:stable} to all pivots with $D_t$ the unpinned clients
of $t$ and its attachments and $L_t=K_t(a_t)$, where $a_t$ is the
largest attachment increase at $t$ (zero if none).

Form a graph $G$ on pivots and sources, with $|Y_v|$ units at $v$.
An ordinary edge $v\to t$ moves units from $Y_v$ to their destination
$t\ne v$. Clients of pivots and attachments go to their pivot.
A removed part's clients go to their trial group pivots, which
deduct the corresponding upper counts.

For a source $i$, credit each cell's count to its donor.
If $t$ receives $c_{it}$ units and the trial takes $d_{ti}$ clients
from these cells, the net change is $c_{it}-d_{ti}$. One edge
$t\to i$ records the deduction. In the ideal trial $i$ takes its
own clients, so the counts cancel. Each pivot meets its temporary
limit, which reserves space for pins and allows $Q$ extra clients
at large pivots with attachments (Appendix~\ref{mix-sec:attach}).

\paragraph{A forest of counts.}
Even a small error can overload a pivot. Refine cell counts and
guess ordinary edge counts to within a factor $1+\gamma$, where
$\gamma=2^{-\lceil20\log_2 k\rceil}$. Trials must respect the refined
cell intervals. Use lower endpoints as edge weights $w_e$, summing
over the relevant cells for a source edge. Take a maximum spanning
forest $F$ ignoring directions and root each tree at a pivot.

To see why the forest suffices, consider the ideal counts.
Each nontree edge $f$ closes a cycle whose tree edges have weight
at least $w_f$. Circulating the excess of the ideal count on $f$
over $w_f$ around this cycle, backwards on $f$, sets its count
to $w_f$ without changing any net load.

The algorithm starts with counts $w_e$.
A pivot's balance is its remaining
capacity under the temporary limit after deductions for removed
parts. At source $i$, create one \emph{port} $ti$ per donor with
balance $d_{ti}-w_{ti}$. A tree port exchanges balance with its pivot.
For each segment $t,i,u$ on the cycle of $f$, link ports $ti,ui$
with capacity $\lfloor\gamma w_f\rfloor$ in either direction.
An ordinary tree edge $e$ can carry $(2k^2+1)\lfloor\gamma w_e\rfloor$
units either way, enough for its own correction and one per cycle
(Appendix~\ref{mix-sec:rootmix}).

\paragraph{One report per subtree.}
In \textsc{Postorder} (Algorithm~\ref{alg:postorder}), each subtree
reports the spare capacity it can send to its parent. A negative
report asks for the shortfall. A pivot sums its balance and its
children's reports, subject to the parent edge limit. A root needs
a nonnegative sum. At source $i$, add each child pivot's report
to its port balance. In the network of ports at $i$, write $p$ for
the parent port. For a set $X$ of ports let
\[
 \Phi(X)=\text{balance in }X+\text{capacity of edges leaving }X.
\]

\begin{lemma}\label{mix-lem:port-cuts}
A trial can report $z$ if and only if
\begin{equation}\label{mix-eq:rootbound}
 \Phi(X)\ge z\,\mathbf 1_{\{p\in X\}}\qquad\text{for every }X .
\end{equation}
Two minimum cuts suffice to reject an infeasible trial or find
its largest report.
\end{lemma}
\begin{proof}
After subtracting $z$ at $p$, the inequalities are precisely
the cut conditions for sending surpluses to meet all deficits.
Integral max-flow min-cut proves the equivalence.

Using the original balances, connect a supersource to positive
ports and negative ports to a sink, with capacities equal to
the absolute balances. Keep the undirected edges. A cut with
ports $X$ on the sink side costs $\Phi(X)$ plus the total deficit.
Contract $p$ with the supersource to reject if some $X$ avoiding
$p$ has $\Phi(X)<0$. Otherwise contract $p$ with the sink to
minimize $\Phi(X)$ over $X$ containing $p$, giving the largest report.
\end{proof}

Larger child reports can only help. A hosted source uses its upper cell counts. At any other source $i$, choose a feasible trial
maximizing the report. If its clients meet $C_i$, reserve pools.
Otherwise consider unprocessed sources $j$ without pools. If the
trial takes more than half of $j$'s clients in any cell of $j$,
exclude the trial clients locally and retry. Disjoint rejections
give at most $2k^2$ retries per source. If no retry is needed,
fix the trial and let $i$ \emph{host} each such $j$ it meets by
providing pools at $i$'s site (Appendix~\ref{mix-sec:primary}).

Two trials may report the same surplus while freeing a slot at
different pivots (Figure~\ref{fig:forest-path}a). Each unit sent from port $ui$ to $ti$
on the link for $f$ creates a demand $(u,t,w_f)$ for a vacancy at
$t$ from $u$ or another start. We record these demands and the
primary choices in $\Pi$.

\subsection{Choosing Sites and Routing Vacancies}\label{sec:uniform-routes}

The cycles in the count graph determine where vacancies are needed.
\textsc{Orient} (Algorithm~\ref{alg:orient}) uses a second family
of cycles to route all demands in $\Pi$ with one site per pivot.

\paragraph{Starting a path.}
A \emph{flexible} source can supply a vacancy by taking an extra
client from its pool. A source $i$ with fixed trial clients $D_i$
is \emph{paid}. Opening at its trial site $y_i$ costs $r_i$, leaving
$r_i$ for routing. If a paid source $i$ has a short donor $t_i$,
mark $i$ and write $s_i=r_{t_i}<r_i$. The cell split
guarantees a contact
\[
 x_i\in D_i\cap B(o_{t_i},s_i).
\]
Open $o_{t_i}$ at $s_i$ and $x_i$ at $2r_i$. From $x_i$ we reach
the trial ball via $y_i$ and all of $C_{t_i}$ via $o_{t_i}$.
Thus $t_i$ can start a path even when full, by passing clients
to $x_i$. The pair saves $s_i$. Adding $2s_i$ at $x_i$ also
covers $K_{t_i}(2r_i)$, hence $C_i$. This \emph{conversion} lets
$i$ itself start a path.

\paragraph{Following a path.}
A vacancy and a client move in opposite directions. On a step
$t\to i\to u$, pivot $t$ takes a client from a cell of $i$
designated to $u$, freeing a place at $u$. We call
$t\to i$ an \emph{entrance} and $i\to u$ an \emph{exit}.
An entrance requires service at $t$ and is permitted when
$r_t\ge r_i$. Direct service costs at most $2r_i$ extra.
Alternatively, a movable $t$ can serve one request \emph{privately}.
At the saved intersection, radius $2r_t$ covers both $C_t$ and
the saved trial ball. Appendix~\ref{mix-sec:rootmix} details the
corresponding service rules for mergers and prescribed locations.

For threshold $h$ form a directed graph $\mathcal D_h$. An ordinary
edge of weight at least $h$ can carry a vacancy either way by
increasing or decreasing its count. Use source edges of weight at
least $h$ as exits $i\to u$ and include all chosen entrances
regardless of weight. Add arcs from a new vertex $\Omega$ to the
flexible sources, converted sources and marked pivots $t_i$.
Starting at $\Omega$ leaves the original vacancy unused.

For every source segment $t,i,u$ on the cycle closed by a nontree
edge $f$, we seek the following guarantee in $\mathcal D_{w_f}$.
\begin{equation}\label{mix-eq:rootcriterion}
 t\text{ and }u\text{ reach one another},\qquad\text{or}\qquad
 \Omega\text{ reaches both }t\text{ and }u .
\end{equation}

Either alternative supplies a vacancy in either direction.
Let $I$ be the paid sources, $\mathcal M$ the marks, $J$ the
converted marks and $A$ the total entrance charge. The allowances
above give us the following budget.
\begin{equation}\label{mix-eq:routingbudget}
 A+2\sum_{i\in J}s_i\le\sum_{i\in I}\lambda_i,\qquad
 \lambda_i=\begin{cases}s_i&i\in\mathcal M,\\r_i&i\notin\mathcal M.\end{cases}
\end{equation}

\begin{lemma}\label{mix-lem:routingbudget}
The sites chosen by \textnormal{\textsc{Orient}} satisfy the budget~\eqref{mix-eq:routingbudget}
and support the routes in~\eqref{mix-eq:rootcriterion} at every
required threshold.
\end{lemma}

\paragraph{Paying for both directions.}
To choose the entrances, we contract cycles in a graph of blocks.
Begin with the flexible sources and marked pivots in a single block
$\Omega$ and all other vertices in singleton blocks. A virtual link
joins $\Omega$ to each mark $i$. Traversing it from $\Omega$
converts $i$. Insert edges of $G$ by nonincreasing weight, skipping
loops and duplicate source labels between the same blocks. Whenever a link
closes a cycle, contract the cycle. Outside $\Omega$ keep two
choices of sites, one for each direction around the cycle. On a
cycle through $\Omega$, either traversal from $\Omega$ reaches
all new blocks. Omit the return link and keep the cheaper choice.

\begin{figure}[!htbp]
\centering
\begin{tikzpicture}[x=.928cm,y=1cm,>=stealth,
    every node/.style={font=\small,inner sep=1pt},
    head/.style={font=\small\bfseries,anchor=west,inner sep=0pt},
    pivot/.style={circle,draw=black,fill=white,thick,minimum size=5.7mm},
    src/.style={rectangle,draw=black,fill=white,thick,minimum size=5.4mm},
    guide/.style={draw=black,thin},
    edge/.style={draw=black,semithick}]
\node[head] at (0,2.66) {(a) Where is the vacancy?};
\node[head] at (5.88,2.66) {(b) Two directions, one budget};
\node[head] at (13.33,2.66) {(c) Moving one client};
\draw[guide] (5.63,-.02)--(5.63,2.79);
\draw[guide] (13.08,-.02)--(13.08,2.79);
\node[pivot,fill=black!20] (ti) at (.32,1.46) {$t_i$};
\node[src] (i) at (1.26,1.46) {$i$};
\node[pivot] (u) at (2.21,1.46) {$u$};
\node[src] (j) at (3.16,1.46) {$j$};
\node[pivot,fill=black!20] (th) at (4.11,1.46) {$t_h$};
\node[src] (h) at (5.06,1.46) {$h$};
\node[pivot] (v) at (3.16,.30) {$v$};
\foreach \a/\b in {ti/i,i/u,u/j,j/th,th/h,i/v}
   \draw[edge] (\a)--(\b);
\draw[thick,dashed,->] (v)--(h)
   node[midway,below right,inner sep=1pt] {$f$};
\node[above=2pt] at (u.north) {$\nu_u=-1$};
\node[above=2pt] at (th.north) {$\nu_{t_h}=+1$};
\foreach \r/\y in {a/1.51,b/.46}{
    \node[src] (i\r) at (6.92,\y) {$i$};
    \node[pivot] (u\r) at (7.85,\y) {$u$};
    \node[src] (j\r) at (8.78,\y) {$j$};
}
\node (omega) at (6.00,1.51) {$\Omega$};
\draw[->,thick,densely dotted] (omega)--(ia);
\node[pivot,fill=black!20] (tb) at (9.70,.46) {$t_h$};
\foreach \a/\b in {ia/ua,ua/ja}
    \draw[->,semithick] (\a)--(\b);
\foreach \a/\b in {tb/jb,jb/ub}
    \draw[->,line width=1.35pt] (\a)--(\b);
\draw[->,semithick] (ub)--(ib);
\node[above=1pt] at (ia.north) {convert};
\node[above=1pt] at (tb.north) {start};
\foreach \x/\hdr/\a/\b in {10.85/Cost/{2s_i=10}/{2r_j=2},12.30/Budget/6/6}{
    \node at (\x,2.12) {\hdr};
    \node at (\x,1.51) {$\a$};
    \node at (\x,.46) {$\b$};}
\draw[guide] (10.12,1.02)--(12.88,1.02);
\node at (15.78,2.12) {Before};
\node at (17.08,2.12) {After};
\draw[guide] (13.33,1.87)--(17.51,1.87);
\foreach \y/\labeltext/\a/\b in {1.51/{$\nu_u$}/{-1}/0,.97/{$\nu_{t_h}$}/{+1}/0,.43/{Client $x$}/u/{t_h}}{
    \node[anchor=west] at (13.32,\y) {\labeltext};
    \node at (15.78,\y) {$\a$};
    \node at (17.08,\y) {$\b$};}
\end{tikzpicture}
\caption{One vacancy moves from $t_h$ to $u$.
(a) \textsc{Postorder} uses the cycle closed by $f$.
Circles are pivots, squares are sources, and $\nu_t=U-\operatorname{load}(t)$.
(b) Grouping the shaded pivots in $\Omega$ gives \textsc{Orient} a different cycle,
with $s_i=5$ and $r_j=1$. The dotted arrow converts $i$.
The thick arrows trace the vacancy from $t_h$ through $j$ to $u$.
(c) Client $x$ moves from $u$ to $t_h$.}
\label{fig:forest-path}
\end{figure}

\paragraph{One vacancy, two cycles.}
In Figure~\ref{fig:forest-path}a, the nontree edge $f=vh$ permits
a transfer of one unit between the ports of $j$. Two trials at $j$
both report one to $u$. The first frees a slot at $u$ itself.
The second frees one at $t_h$, leaving $U+1$ clients at $u$ and
$U-1$ at $t_h$. Choosing the second trial gives the demand
$(t_h,u,w_f)$.

In panel~(b), we group $t_i,t_h$ in $\Omega$ and add the virtual
link to $i$, obtaining the cycle $\Omega,i,u,j,\Omega$. In one direction
we pay $2s_i=10$ to convert $i$, and $u$ serves $j$ privately.
In reverse, $t_h$ pays $2r_j=2$ for $j$, and $u$ serves $i$
privately. The average cost $(10+2)/2=6$ equals the allowance
$s_i+r_j=5+1$. The cheaper direction gives the path
$t_h\to j\to u$. A single client $x$ can move from $u$ to $t_h$,
restoring both loads to $U$ as in panel~(c).
Appendix~\ref{mix-sec:example} gives the counts and cut values.

\paragraph{Why the average suffices.}
A pivot may receive requests on several cycles. If its current
largest request has radius $y$, adding a request of radius $x$
costs at most $2\min\{x,y\}$ at a movable pivot. For $x>y$, we
switch to serving the new request privately and pay for the old one.

Each child block meets the cycle along just two links and thus
receives at most two new requests across both traversals. This is
why we keep two radii in reserve. On a cycle outside $\Omega$,
pairing the traversals with the children's internal choices bounds
the average charge of the new block by the sum of its paid source
radii minus the two largest (Lemma~\ref{mix-lem:pairedrank}).

On a cycle through $\Omega$, each direct request from $\Omega$
and each conversion costs twice its allowance in just one traversal.
The reserves therefore cover these costs on average.
Appendix~\ref{mix-sec:paths} proves
Lemma~\ref{mix-lem:routingbudget}, including why the chosen
directions preserve reachability at all earlier thresholds.

\subsection{Approximation Guarantee and Running Time}\label{sec:uniform-analysis}

\paragraph{From counts to an assignment.}
Two paths may ask for the same client. Set aside the pins and call
the clients of each pivot and its attachments \emph{ordinary}.
Let $E$ be the clients already taken by primaries. Ordinary slots
of pivot $t$ share the allowed set $L_t$. Extra slots have their own
restrictions. A private transfer, for instance, needs a client of
the exit cell inside the saved trial ball.

For Hall's theorem, take all ordinary slots of a set of pivots and
any subset of the extra slots. Their number must be at most
$|V\setminus E|$, where $V$ is the union of their allowed sets.
The $b$ ordinary clients in $V$ belonging to outside pivots provide
slack for two errors. Charging active clients by their cell destinations
instead of membership in $V$ costs at most $b/4$ in the unfavorable
direction. Changing ordinary edge counts across the cut costs at
most another $b/4$. Here Lemma~\ref{mix-lem:stable} is crucial.
When a group and an original owner lie on opposite sides, a path
back across the cut witnesses enough overlap to control the error.
Appendix~\ref{mix-sec:transfer} proves both bounds, accounting for
$E$. The remaining slack is at least $b-b/4-b/4=b/2$, so Hall's
theorem gives distinct clients for all remaining slots.

\paragraph{Restoring capacity.}
Choose a matching that moves as few clients as possible from
their original pivots. Undoing cycles of moves shows that no
pivot gains more clients than the sum of the positive load
changes. Hence an overloaded marked pivot retains enough original
clients to pass its excess to $x_i$. At each large pivot $t$ with
an attachment or merger, the temporary load is at most $U+3Q$.
Restore the limit $U$ one pivot at a time, trying a backup of
radius $r_t$ and capacity $3Q$ at each site outside the large
openings. The same argument bounds the number of clients gained
after each step. A backup at $o_t$ can therefore take enough
original clients, so some choice passes the flow test. Reserving
$3kQ$ places at each small site allows coincident backups.

\begin{proof}[Proof of Theorem~\ref{thm:routing}]
On the comparison branch for hard capacities,
Lemma~\ref{mix-lem:peeling} supplies the candidate sites and
intersections. Lemma~\ref{mix-lem:rootmix}(a) shows that one
postorder suffices to choose the trials and compute the demands.
Lemma~\ref{mix-lem:routingbudget} gives routes satisfying
\eqref{mix-eq:rootcriterion} within budget~\eqref{mix-eq:routingbudget}.
By Lemma~\ref{mix-lem:rootmix}(b), all transfers can be realized
simultaneously and all capacities restored. Each backup uses an
opening freed by an attachment or merger. After merging coincident
sites at their largest radii, at most $k$ openings remain and
\textsc{Assign} succeeds.

All increases and backups have been charged to the doubled radii.
If $\ell$ is small, keeping $o_\ell$ saves $r_\ell\ge R/3$.
Otherwise the fixed pivot $g$ has no attachments or mergers.
Every request there comes from a part of radius below $R/3$.
The largest increase suffices, so the radius at $g$ is at most
$R+2R/3$. Either way the cheapest feasible solution satisfies
\[
 \cost(A,\sigma)\le 2S-R/3\le 2(\OPT+R/6)-R/3=2\OPT.
\]

There are $O(k^2)$ groupings over $O(k)$ stages.
Each grouping uses $O(k^2)$ guesses, each with
$k^{O(1)}\log(2n)$ choices. The retries in \textsc{Postorder}
also use at most $O(k^4)$ guesses in total. With
$T=2^{\lceil(\log_2 n)/k\rceil}$, the exceptional choices on
failed sparsity tests contribute $2^{O(k^3)}T^{O(k)}$.
Since $T^k\le 2^kn$ and the work per branch is polynomial, the
running time is $2^{O(k^4\lk)}n^{O(1)}$
(Appendix~\ref{mix-sec:search}). Lemma~\ref{lem:cloning}
extends both guarantees to soft capacities.
\end{proof}

\paragraph{Fixing the pivots earlier.}
The freedom to move a pivot has a computational cost. Each new
witness can shrink its common coverage and force us to recompute
groups. If we fix each pivot on selection, one bit per part and
pivot records eligibility throughout the search. By coordinating
backup choices in groups of at most four pivots,
Appendix~\ref{sec:fast-uniform} obtains a deterministic
$2.294$-approximation in $2^{O(k^2)}n^{O(1)}$ time.

\section{Concluding Remarks}\label{sec:conclusion}

Assuming $\mathrm{FPT}\ne\mathrm{W[1]}$, co-location improves the
optimal deterministic FPT approximation ratio for capacitated MSR
from $3$ to $2$ precisely when capacities are uniform. A difference
of just one unit in capacity suffices to eliminate this advantage.
Both thresholds hold under hard and soft capacities.

Our $3$-approximation for arbitrary capacities relies on load-preserving
exchanges to resolve competition for clients. For uniform co-located MSR,
we achieve a factor of $2$ by jointly choosing facility sites and routing
spare capacity. The faster algorithm in Appendix~\ref{sec:fast-uniform}
achieves a ratio of $2.294$ within the running time of our
$3$-approximation. This raises the following question, even for hard
capacities.

\begin{quote}
\emph{Can we achieve a deterministic $2$-approximation for uniform
co-located MSR in $2^{O(k^2)}n^{O(1)}$ time?}
\end{quote}

\clearpage
\appendix

\section{Additional Preliminaries}\label{sec:setup}

We first give two candidate lists and a lemma for reassigning clients
simultaneously. We then prove the reduction from soft to
hard capacities in Lemma~\ref{lem:cloning}.

\subsection{Common Algorithmic Tools}\label{app:common}

We handle empty demand and $k=1$ directly. For hard capacities, truncate
$k$ at $|F|$ and each capacity at $|C|$. Feasibility is equivalent to
the $k$ largest capacities summing to at least $|C|$. For soft capacities,
the condition is $kU_w\ge|C|$ for some $w\in F$. In either case,
$\OPT=0$ exactly when $|C|\le k$ and $C\subseteq\{w\in F:U_w>0\}$.

For the rest of this subsection, fix a hard-capacity optimum as in
Section~\ref{sec:methods}. Write $O=\{o_i:i\in[m]\}$ and call the
sites in $O\setminus\{o_i\}$ \emph{foreign} to $i$.

For $\OPT>0$, try each $m\le k$ and each positive client--site distance
$R$. For an integer $M\ge1$, enumerate the profiles in
$\{jR/M:0\le j\le M\}^m$ with maximum $R$. Rounding each $r_i^*$ up gives
\begin{equation}\label{eq:grid}
 r_i^*\le r_i\le R,\qquad S=\sum_i r_i\le\OPT+kR/M,\qquad R\le\OPT.
\end{equation}

For tests on unknown clusters or loads, \textsc{Guess} tries all outcomes.
The comparison branch follows the fixed optimum. We break ties
deterministically. A branch ends on \textbf{fail} or when it exceeds
a restart, update or retry limit. All branches share
$\mathit{best}$, initially $\bot$ with $\cost(\bot)=\infty$.

For at most $k$ distinct sites, \textsc{Assign} uses unit arcs from the
source to each client $x$ and from $x$ to each facility $a$ with
$d(x,w_a)\le b_a$. The arc from $a$ to the sink has capacity $U_{w_a}$.

\paragraph{Candidate lists.}
We seek a site of sufficient capacity or a client in a dense ball.
The \emph{capacity list} keeps the $k$ available sites of largest capacity
in a region, or all if fewer. If it omits an available $o_i$ there, all
$k$ have capacity at least $U_{o_i}$ and at least one lies outside $O$
since $|O|\le k$.

Fix a nonempty $V\subseteq C$, a density $\gamma\in(0,1]$ and at most
$nk$ balls of arbitrary radii. A \emph{hitting list} in $V$ meets every
trace $V\cap B$ of size at least $\gamma|V|$. For the balls $B(w,r_i)$,
$w\in F$ and $i\in[m]$, this gives a witness in $B(o_i,r_i)$ whenever
$|C_i\cap V|\ge\gamma|V|$.

For an integer $b\ge1$, having $b$ distinct hits per trace lets us avoid
up to $b-1$ forbidden points. Keep the threshold $\gamma|V|$ for $b=1$
and raise it to $\max\{2b,\gamma|V|\}$ for $b>1$. Each qualifying
trace starts with deficit $b$. At each step, select a new point in as
many deficient traces as possible and reduce their deficits by one.
If $q$ traces remain deficient, their total deficit is $D\le qb$ and
each contains at least $\gamma|V|/2$ unchosen points. By averaging,
the next step reduces $D$ by at least $q\gamma/2\ge\gamma D/(2b)$.
Since $D\le bnk$ initially, $O(b\gamma^{-1}\log(2bnk))$ points suffice.

To avoid displacing clients needed by other exchanges, we perform all substitutions at once.

\begin{lemma}\label{lem:cell}
For each designated site $i$, let $L_i$ be its current client set and
$E_i$ a target set it can serve. Each remaining client occupies an
ordinary slot with a fixed set of eligible clients that includes its
occupant. Partition clients into cells so that clients in the same cell
are eligible for exactly the same ordinary slots.
Suppose the sets in each family $(L_i)_i$ and $(E_i)_i$ are pairwise
disjoint and $|L_i\cap A|=|E_i\cap A|$ for every $i$ and cell $A$.
We can assign $E_i$ to site $i$ for all $i$ at once while preserving
all loads and ordinary service budgets. Clients outside
$\bigcup_i(L_i\cup E_i)$ stay in place.
\end{lemma}
\begin{proof}
In each cell $A$, map $L_i\cap A$ bijectively onto $E_i\cap A$ for all $i$.
These maps form a partial bijection even if the two families overlap.
Write $L=\bigcup_i L_i$ and $E=\bigcup_i E_i$. Complete the permutation
of $A$ by mapping $A\cap(E\setminus L)$ bijectively onto $A\cap(L\setminus E)$
and fixing $A\setminus(L\cup E)$ pointwise. Replace each client by its image.
Every ordinary slot retains a client from the same cell.
\end{proof}

\paragraph{Running time.}
We count arithmetic operations and distance queries. For rational inputs
the polynomial factor also accounts for the binary input length.
Appendix~\ref{sec:routing} gives bit bounds for its count grids.
Maximizing $x^a e^{-x}$ gives $(\log(2n))^a\le (O(a+1))^a n$ for $a\ge1$,
so the logarithmic factors in our searches preserve FPT time.

\subsection{Reduction from Soft to Hard Capacities}\label{sec:soft-capacities}

\begin{samepage}
Hard and soft capacities can give different optima. Consider a star
with five unit edges, a client and a site at each vertex, $k=2$ and
$U=3$. Each opening must serve three clients. Two openings at the
center cost two in total. Hard capacities require at least one opening
at a leaf, whose unit ball contains only two clients. The optimum is
three. The center serves itself and two leaves, and a third leaf serves
the rest.

To simulate repeated openings while preserving co-location, we copy both sites and clients.\par
\end{samepage}

\begin{proof}[Proof of Lemma~\ref{lem:cloning}]
For a soft-capacity instance $I$ with nonempty demand, let
$h=\min\{k,|C|\}$. In the hard-capacity instance $I_\delta$, each
point has $h$ clones with the same roles. Each client clone has unit
demand and each site clone at $w$ has capacity $hU_w$. Keep $k$ and all
distances between distinct original points. Set the distance between
distinct clones of one point to $\delta>0$, smaller than any positive
input distance. This gives a metric and preserves uniformity.

Represent each of the at most $h$ nonempty openings of a soft optimum
by a distinct site clone. Send all $h$ clones of each client to its
assigned opening. Loads scale by $h$. Only zero radii can increase,
each by at most $\delta$.

Conversely, project each selected site clone to a separate opening at
its original site. If it serves $a$ clones of a client, assign it a
fraction $a/h$ of that client. Fractions sum to one per client and
respect the original capacities. Keep a separate flow node for each
opening, even at a shared site. Integral flow on the positive
client--opening pairs assigns whole clients without increasing any
radius. Projecting the hard-capacity algorithm's output thus gives
\[
 \cost_{\rm soft}\le\alpha\OPT_{\rm hard}(I_\delta)
      \le\alpha\OPT_{\rm soft}(I)+\alpha h\delta .
\]
For rational inputs, scale distances to integer multiples of the
denominator of $\alpha$ and take $\delta=1/(Mh)$ for an integer
$M>\alpha$. The scale has polynomial bit length. In these units
$\cost_{\rm soft}$ and $\alpha\OPT_{\rm soft}(I)$ are integers and
$\alpha h\delta<1$, so $\cost_{\rm soft}\le\alpha\OPT_{\rm soft}(I)$.

For exact reals, compare $a+b\delta$ lexicographically as $(a,b)$.
All three algorithms use only affine operations and comparisons on
distances. Every comparison in the finite run agrees for sufficiently
small $\delta>0$. The projected solution is then fixed, so letting
$\delta$ tend to zero gives the same bound.

In both cases, the reduction leaves $k$ unchanged and produces an instance
of size $hn\le n^2$, preserving the dependence on~$k$.
\end{proof}

\section{Further Details and Extensions of the Lower Bounds}\label{sec:lower-full}

We complete the proof of the lower bounds in Theorem~\ref{thm:classification}
and give two extensions, one on running time and one on the radii of
optimal solutions. Write $b$ for the bound in Table~\ref{tab:lower},
$q$ for the target packing size, $K=q+1$ for the facility budget and
$N$ for the number of metric points.

\begin{table}[!htbp]
\centering
\caption{Lower bounds from Section~\ref{sec:barrier}. For each entry $b$ and every fixed
$0<\eps<1$, achieving a $(b-\eps)$-approximation is NP-hard and
$\mathrm{W[1]}$-hard parameterized by the facility budget.}
\label{tab:lower}
\small
\renewcommand{\arraystretch}{1.25}
\begin{tabular*}{\linewidth}{@{\extracolsep{\fill}}llccl@{}}
\toprule
Model & Capacity & Hard & Soft & Construction \\
\midrule
Co-located & Uniform     & $\mathbf{2}$ & $\mathbf{2}$ & Lemma~\ref{lem:packing} with $b=2$ \\
Co-located & Non-uniform & $\mathbf{3}$ & $\mathbf{3}$ & Lemma~\ref{lem:packing} with $b=3$ \\
Supplier   & Uniform     & $\mathbf{3}$ & $\mathbf{3}$ & Use copies of the left points for $b=3$ as sites \\
Supplier   & Non-uniform & $\mathbf{3}$ & $\mathbf{3}$ & Add a site of capacity $U-1$ to the instance above \\
\bottomrule
\end{tabular*}
\end{table}

\subsection{Proof Details for Section~\ref{sec:barrier}}\label{app:gap}

Fix $0<\eps<1$ and set $c=\lceil6/\eps\rceil$.
Zuckerman~\cite[Section~6]{cap-zuckerman} gives a clique gap exceeding
any fixed $c$ on sufficiently large inputs. Lin~\cite{cap-lin} gives
the corresponding parameterized hardness.

Let $v=|V(G)|$. We may assume $12/\eps<q\le v$. If $q>v$ the graph
cannot be a YES instance, and for $q\le12/\eps$ we can decide the
promise by enumeration. In either case, fix an integer
$q_0>\max\{c,12/\eps\}$ and use a graph on $q_0$ vertices with target
$q_0$, complete for YES and edgeless for NO.

For both $b=2$ and $b=3$, the resulting gap satisfies
\[
 b(q+1-q/c)\ \ge\ b+(b-\eps/2)q\ >\ (b-\eps)(q+b).
\]
Indeed, $b/c\le\eps/2$ and $\eps q/2>6\ge b(b-1)$. Thus a
$(b-\eps)$-approximation costs less than $b(K-q/c)$ in the YES case,
whereas every feasible solution costs more in the NO case.

The $m=qv$ sets use at most $\binom m2$ conflict elements and $m^2$
private elements. If their total is $g_0$, at most $g_0+1$ rounds of
adding group elements suffice, since each round increases $(q+1)L-g$
by one. Thus $L=O(m^2)$. For fixed $\zeta>0$, take
$R=\max\{m+2,\lceil1/\zeta\rceil\}$. Then $U/(U-1)\le1+\zeta$ and
$N\le K(RL+1)+m+2=O_\zeta(v^7)$, including the extra supplier sites.

\subsection{A Stronger Running-Time Lower Bound}\label{app:spch}

The threshold in Appendix~\ref{app:gap} lets us recover a large clique
from an approximate solution.

\begin{corollary}\label{cor:time}
Assume the Strongish Planted Clique Hypothesis (SPCH). For each
entry $b$ of Table~\ref{tab:lower} and every fixed $0<\eps<1$,
no bounded-error algorithm achieves a $(b-\eps)$-approximation
in time $f(K)N^{o(K)}$ for any computable $f$. The bound holds at saturation, even
when the ratio of the largest to the smallest capacity is at most
$1+\zeta$ for any fixed $\zeta>0$.
\end{corollary}

\begin{proof}
We use the perfect-completeness case of Manurangsi, Rubinstein, and Schramm~\cite[Theorem~8]{cap-mrs}.
Under SPCH, given a $v$-vertex graph containing a $q$-clique, no
bounded-error $f(q)v^{o(q)}$-time algorithm can find $q$ vertices
inducing at least $\binom q2/C$ edges for any fixed $C\ge1$.

Suppose a $(b-\eps)$-approximation for MSR runs in the stated time.
For $q>12/\eps$, run it on the instance from Section~\ref{sec:barrier}
and project any supplier solution back to the left sites. The $t$
short openings identify a $t$-clique. On success, with
$c=\lceil6/\eps\rceil$ we have
\[
 b(K-t)\le\cost\le(b-\eps)(q+b)<b(K-q/c).
\]
Thus $t>q/c>1$. Extend the clique arbitrarily to $q$ vertices.
Since $t-1\ge t/2$, the resulting subgraph has at least
$\binom t2\ge t^2/4\ge\binom q2/(2c^2)$ edges. On invalid output
return any $q$ vertices. For bounded $q$ use enumeration.
Since $K=q+1$ and $N=v^{O(1)}$, the running time is
$f'(q)v^{o(q)}$, contradicting the cited bound with $C=2c^2$.
\end{proof}

\subsection{Hardness with Nearly Equal Maximum and Mean Radii}\label{app:ratio}

In Section~\ref{sec:barrier}, the extra facility has radius $b$ even in
the YES case. Does the gap persist when the largest radius is
arbitrarily close to the mean?

\begin{theorem}\label{thm:profile-lower}
Fix $\eta>0$ and $0<\eps<1$. For each of the eight variants in
Table~\ref{tab:lower} with lower bound $b$, achieving a
$(b-\eps)$-approximation remains NP-hard even when every optimal
solution satisfies $r_{\max}\le(1+\eta)\bar r$, where $\bar r$ is
its mean radius.
\end{theorem}

\begin{proof}
We use a hub to serve the remaining clients at radius one in the YES case.
With $KU-1$ clients, only one opening can serve fewer than $U$ clients,
even under soft capacities.

Fix $0<\tau<\min\{\eps/3,\eta/(1+\eta)\}$ and choose
$0<\delta<(\tau-1+e^{-\tau})/3$. We use Feige's Max $k$-Cover
reduction~\cite{cap-feige} as stated by Kapralov, Post, and
Vondr{\'a}k~\cite[Section~2]{cap-kpv} with $c_0=1$ and error $\delta$.
For $m$ sets of size $L\ge1$, it is NP-hard to distinguish the YES
case, in which $q$ sets partition the universe, from the NO case,
in which any $h=\lceil\tau q\rceil$ sets cover at most a fraction
\[
  1-(1-1/q)^h+\delta<\tau-2\delta
\]
of the elements. The inequality holds for large $q$ since
$(1-1/q)^h\to e^{-\tau}$. We may assume $m\ge q$ and a universe of
size $qL$, both necessary for YES. We decide bounded $q$ by enumeration.
For decided instances take a sufficiently large fixed $q$ and use all
singletons of a $q$-element universe for YES or $q$ copies of one
singleton for NO.

Set $R=m+2$, $U=RL+1$ and $J=q(U-1)$. Place $m$ set points and
$U+q-2-m$ padding points on the left, and the hub and $R$ copies
of each element on the right. All $KU-1$ points are clients, including
$J$ element copies. Join each set point to the copies of its elements
and the hub to all left points.

Under co-location, adjacent points are at distance one. Other distinct
pairs are at distance two on the same side and $b$ across sides.
In the supplier model, use only separate copies of the set points
and the hub as sites. Each site is at distance one from its corresponding
client and that client's neighbors, and three from all other clients.
Distinct clients are at distance two, as are distinct sites. Both
constructions give metrics since two unit steps cannot join points at
distance three.

Each set site has capacity $U$. All other sites have capacity $U$ in
the uniform case and $U-1$ otherwise. Opening at any $q$ distinct set
sites and the hub suffices at radius $b$. Every feasible solution has
$K$ openings, one serving $U-1$ clients and the rest serving $U$ each.

In the YES case, open the $q$ set sites of the partition and the hub.
Each set site serves its own client and its $RL$ element copies. The
hub serves its client and the remaining $U-2$ left points. Every load
is at least two, so $\OPT=K$ and all optimal radii equal one.

In the NO case, at most one short opening (radius below $b$) can be
outside the set sites. With non-uniform capacities, two such openings
would both have load below $U$. Under uniform co-location, an element
copy reaches at most
$m+1$ clients at radius one and a padding point reaches only two,
both fewer than $U-1$. In either uniform model the hub reaches just
$U+q-1<2(U-1)$ clients at radius below $b$, too few for two short openings.

If more than $h$ openings were short, choose $h$ at set sites.
Among the element copies, each reaches only those belonging to its set.
Even with repetitions, these sets cover fewer than $(\tau-2\delta)J$
copies. Counting all $U+q-1$ other clients as well gives
\[
  h(U-1)\le(\tau-2\delta)J+U+q-1,\qquad
  \tau\le h/q\le\tau-2\delta+1/q+1/(U-1)<\tau
\]
for sufficiently large $q$, a contradiction. Thus at least $K-h$
radii equal $b$. Since $h/K\to\tau$, for large $q$ we have
$\OPT\ge b(K-h)>(b-\eps)K$ and $r_{\max}/\bar r\le K/(K-h)<1+\eta$.
\end{proof}

\section{Supplementary Proofs for the 3-Approximation}\label{sec:bundles}

We give the implementation details of the search in
Section~\ref{sec:metric-overview} and complete the proof of
Lemma~\ref{lem:three-loads}. We first record the state shared by
successive passes. We then build the refill pools, choose the cores
and show how to make all exchanges simultaneously. The last subsection
gives the two subroutines of Algorithm~\ref{alg:three} and the
encoding used by the search.

\subsection{Maintaining Anchor Groups and Reservations}\label{sec:anchor-groups}

Each label has one of four possible states. The table describes
the reservations and the service guarantees on the comparison
branch before exchanges.

\begin{center}
\begin{tabular*}{\linewidth}{@{}l@{\extracolsep{\fill}}ll@{}}
\toprule
Label status & Reserved site & Role in the search\\
\midrule
Exact anchor $t$ & $o_t$ & Retains its site once fixed\\
Nonexact anchor $t$ & None & Chooses a site in $F\cap B(p_t,r_t)$ on the final pass\\
Direct $i$ & $y_i$ & Can serve all $m_i$ clients of $C_i$ within $3r_i$\\
Pending $i$ & None & Becomes a source if still pending on the final pass\\
\bottomrule
\end{tabular*}
\end{center}

Initially $g$ is exact with $p_g=o_g$ and $B_g=B(o_g,R)$.
All other labels are pending. For a direct label $i$ the reserved
site $y_i$ satisfies $U_{y_i}\ge m_i$. A promotion or a new exact
site releases any previous reservation of its label. When a trial
fixes the true site of an existing anchor, we keep its witness,
support and group unchanged. When a trial at $y$ makes a nonanchor
$j$ exact, set $p_j=y$.

For any newly inserted anchor $j\ne g$, whether inserted during
coverage or at a restart, set $B_j=B(p_j,2r_j)$. Use the old
groups to compute the newly covered clients
$B_j\setminus\bigcup_u X_u$. Initialize $X_j$ with these clients.
For each old anchor $u$, read one bit specifying whether
$\lambda(j,u)>\lambda(u,j)$ after insertion. If it is set, remove
$X_u\cap B_j$ from $X_u$ and add these clients to $X_j$.
All these updates concern disjoint sets and require no knowledge of
the optimal owners. Rebuild the cells after coverage on each pass
to account for any changes to direct service balls. By
Section~\ref{sec:anchor-groups-main}, the comparison branch maintains
\eqref{eq:anchorpath} under these updates.

\subsection{Independent Trial Batches and Refill Pools}\label{sec:three-batches}

Fix the final pass on the comparison branch in
Section~\ref{sec:three-search} and the chosen anchor sites $w_t$.
For each source $i$ and each $t\in H_i$, at least $P/(2k)$ of the
$P$ disjoint trial sets in batch $i$ meet $B(w_t,r_t)$. Each such
set lies in $B(w_t,r_t+2r_i)$. We seek clients in these sets whose
transfer to $t$ can be balanced along an anchor path.

\paragraph{A pool for each refill.}
Consider an exchange starting at $u$ that ends at source $i$
with donor $t\in H_i$. For $q_{iu}>0$ let $Y$ be the union of
$D\cap X_u$ over the trials of batch $i$ met by $B(w_t,r_t)$.
Disjointness gives $|Y|\ge Pq_{iu}/(2k)$. Since $X_u$
is a union of cells, $Y$ is a disjoint union of whole trial cells
$D\cap A$. No nonanchor qualifies on this pass, so anchors own at
least half the clients in each trial cell. Group these clients by
their owner $v$ and cell $A$. The largest of at most $kL$ groups
gives a refill pool $Y_{itu}=Y\cap C_v\cap A$ satisfying
\begin{equation}\label{eq:refillpool}
      \lambda(u,v)\ge |Y_{itu}|\ge Pq_{iu}/(4k^2L).
\end{equation}
The first inequality follows from~\eqref{eq:anchorpath} since
$A\subseteq X_u$. A client from this pool can refill $t$.
To restore the load at $v$, send one client along each arc of a
simple path of this strength from $u$ to $v$, as in Figure~\ref{fig:relay}.
The pools, paths and owners enter only the feasibility proof.

\paragraph{Choosing one core per source.}
Call a trial eligible if all its qualifying anchors belong to
$H_i$ and its site differs from every chosen anchor site. Fewer
than $kP/(2k)$ trials can be lost to rare anchors and at most
$k$ to sites, leaving at least $P/3$. For a core $(y_i,D_i)$
and cell $A$, let
$V_{iA}=(B(y_i,3r_i)\cap A)\setminus D_i$.
These are the clients in $A$ available as replacements outside
the core. We need cores that leave most of each pool intact.

\begin{lemma}\label{lem:three-cores}
We can select one eligible core $(y_i,D_i)$ per source, with
distinct sites, such that for each $i$,
\begin{equation}\label{eq:cutthin}
 |D_i\cap Y|\le |Y|/M\qquad
 \text{for }Y=C_t\cap A,\ Y_{jtu},
 \text{ and also for }Y=D_j\cap A,\ V_{jA}\text{ when }j\ne i .
\end{equation}
\end{lemma}
\begin{proof}
With the anchor sites and refill pools fixed, choose one eligible
trial uniformly and independently in each batch. For any fixed $Y$,
fewer than $M$ trials in batch $i$ can violate~\eqref{eq:cutthin}
by disjointness. Since at least $P/3$ trials are eligible, the
failure probability for $Y$ is at most $3M/P$. There are at most
$kL$ pools $C_t\cap A$ and $k^3$ refill pools.

For $i\ne j$, condition on the core of $j$. This fixes $D_j\cap A$
and $V_{jA}$ for every cell $A$ without changing the distribution
in batch $i$. Thus the same bound applies to at most $2L$ further sets.
At most one trial in batch $i$ uses $y_j$, giving a collision
probability of at most $3/P$. By a union bound over sources and
ordered pairs, the probability of any failure is at most
\[
 \frac{3M}{P}\bigl(k(kL+k^3)+k^2(2L+1)\bigr)<1 .
\]
Thus a simultaneous choice exists.
\end{proof}

Only the existence proof uses random choices. Algorithm~\ref{alg:sites}
enumerates one index per batch, including indices that realize the lemma.

\subsection{Completing the Load-Preserving Exchange}\label{sec:concentrate}

Fix eligible cores with distinct sites satisfying~\eqref{eq:cutthin}.
Each $y_i$ has capacity at least $m_i$ because every trial in
batch $i$ on the final comparison pass had score at least $m_i$.
At each source $i$, the key step is the substitution
\[
 \underbrace{L_i\cup Z_i}_{\text{provisional assignment}}
 \quad\longrightarrow\quad
 \underbrace{E_i\cup Z_i}_{\text{final assignment}} .
\]
Any direct donations $Z_i$ come from a single anchor and stay at $i$.
The remaining slots are intended for $E_i$, the clients whose marks
survive and any replacements. To balance the loads, we first fill
these slots with clients $L_i$ borrowed from anchors, matching
$E_i$ cell by cell. Only the final assignment must meet the radius
budget at $i$.

\begin{proof}[Proof of Lemma~\ref{lem:three-loads}]

For each nonempty $D_i\cap A$, designate an anchor $t=t(i,A)$
owning at least a $1/(2k)$ fraction of its clients. Then $t\in H_i$ and
\begin{equation}\label{eq:cutcore}
 |D_i\cap A|\le 2k|C_t\cap A|/M,\qquad
 A\subseteq B_t,\qquad C_t\subseteq B(y_i,r_i+2r_t).
\end{equation}
The first bound follows from~\eqref{eq:cutthin}. A client in
$D_i\cap C_t\cap A$ witnesses both inclusions by cell membership
and $\operatorname{diam}(C_t)\le2r_t$.

\paragraph{Filling the missing slots.}
Mark $m_i$ clients of $D_i$ for each $i$. Cancel the marks of $i$
in cells with $r_{t(i,A)}\le r_i$. If several marks remain on a client,
keep one of minimum radius, breaking ties consistently. Let $E_i$
initially consist of the clients still marked by $i$ and set $h=m_i-|E_i|$.

If $h>0$, choose a cell $A$ accounting for the most losses of $i$,
excluding cells designated to $g$ when $r_i=R$. For such a top source
all $m_i$ marks were canceled. Since $m_g\le m_i$, the excluded cells
together contained at most $2km_g/M<m_i/2$ marks by~\eqref{eq:cutcore}.
Thus in all cases $A$ accounts for at least $h/(2L)$ losses.
Its designated anchor $t=t(i,A)$ determines how we fill all $h$ slots.

\begin{itemize}
\item If $r_t\le r_i$, request $h$ clients from the entire cluster
$C_t$ as direct donations $Z_i$. By~\eqref{eq:cutcore},
$h\le2L|D_i\cap A|\le4kL|C_t|/M$.
\item If $r_t>r_i$, request $h$ replacements from $V_{iA}$ to add to
$E_i$. Each loss in $A$ was to a winner $j$ with $r_j\le r_i$.
A shared client puts $D_j$ within $r_i+2r_j\le3r_i$ of $y_i$.
For $e_j=|D_i\cap D_j\cap A|$, applying~\eqref{eq:cutthin}
in both directions gives
\[
 Me_j\le |D_j\cap A|=e_j+|D_j\cap V_{iA}|
       \le e_j+|V_{iA}|/M .
\]
Summing over the winners in $A$ gives
$h\le2L\sum_j e_j\le2kL|V_{iA}|/(M(M-1))$.
\end{itemize}

Set $Z_i=\varnothing$ when no direct donation is needed.
We now know the desired size of $E_i$ in every cell, even before
choosing the replacements. For each contributing cell $A$ request
$|E_i\cap A|$ temporary clients from $C_{t(i,A)}\cap A$ to form $L_i$.
All these anchors have $r_{t(i,A)}>r_i$, and
\[
 |L_i\cap A|=|E_i\cap A|\le(1+2L)|D_i\cap A|
 \le 2k(1+2L)|C_{t(i,A)}\cap A|/M .
\]

\paragraph{Balancing the exchange.}
Record the donor $t$ of each of the $m_i$ clients requested for $L_i\cup Z_i$.
Take $f$ from Lemma~\ref{lem:three-quota}. Since row $i$ sums to
$m_i$, we can pair these records arbitrarily with $f_{iu}$ copies
of each starting anchor $u$. For each triple $(i,t,u)$ that occurs,
fix one simple path from $u$ to the owner $v$ of $Y_{itu}$ as
in~\eqref{eq:refillpool}. Each record with this triple requires
one refill from $Y_{itu}$ and one transfer per arc of the path.
There are at most $f_{iu}\le 2Tq_{iu}$ such records, so they use
at most a fraction $8k^2L/M^2$ of each pool by~\eqref{eq:refillpool}.

\paragraph{Choosing distinct clients.}
We choose all requested clients outside $\bigcup_i D_i$.
At least half of each pool remains by~\eqref{eq:cutthin}, summing
over cells for $C_t$ and arc pools $C_a\cap B_b$ and using
$V_{iA}\cap D_i=\varnothing$.

Group requests for temporary clients by source and cell (at most
$kL$ groups), and requests for direct donations and replacements
by source (at most $k$ groups each). Each triple $(i,t,u)$ gives
one refill group and at most $k-1$ arc groups along its simple path.
With at most $k^3$ triples, this gives at most $kL+2k+k^4\le5k^4L$
groups, each using at most a fraction $8k^2L/M$ of its pool.

Process groups in order of nondecreasing original pool size.
Up to and including a group with pool size $z$, the total demand
is at most $5k^4L\cdot(8k^2L/M)z<z/4$. Since at least $z/2$ clients
lie outside the cores, we can always choose unused clients, even
when pools overlap.

\paragraph{Restoring loads.}
Give $L_i\cup Z_i$ to each source $i$ provisionally and send its
original clients in $C_i\cap X_u$ to $u$. By the column sums of $f$,
the number of arrivals at $u$ equals the number of paths starting
there, including paths of length zero. Move one reserved client
along each arc of each path and send the refill from its endpoint
$v$ to $t$. A path of length zero uses the arrival at $u=v$ to balance the
refill directly. Every intermediate anchor sends as many clients as
it receives, and each donated client is replaced once.

Set aside all refills and direct donations $Z_i$ together with
the slots they occupy. These clients are disjoint from every $L_i$
and $E_i$. Each source $i$ now holds $L_i$ in its remaining slots
and needs $E_i$, with $|L_i\cap A|=|E_i\cap A|$ in every cell $A$.
Every ordinary slot uses an anchor support or a direct service ball.
Membership in these sets is constant within each cell, so
Lemma~\ref{lem:cell} replaces $L_i$ by $E_i$ at all sources
simultaneously without changing any load.

Each source now serves $E_i\cup Z_i$. If $Z_i=\varnothing$, its marks
and replacements lie within $3r_i$. Otherwise $E_i$ consists only
of surviving marks and~\eqref{eq:cutcore} puts $E_i\cup Z_i$ within
$r_i+2r_t$ of $y_i$ for the single donor $t$ of $Z_i$. Every refill
from $Y_{itu}$ lies within $r_t+2r_i$ of $w_t$. Only the donor of
$Z_i$ can have $r_t\le r_i$, and a top source never chooses $g$
as that donor.
\end{proof}

\subsection{Deterministic Enumeration and Running Time}\label{sec:three-code}

To reproduce the comparison branch, Algorithm~\ref{alg:three}
must guess quota rows across several passes. We show how to
encode all these rows together in $O(k^2)$ bits.

Let $I$, $J$ and $Z$ be the sets of pending parts, anchors and
reserved sites, respectively. The state $\mathcal S$ records the
rounded radii, part types, witnesses, reservations, client groups,
cells and decoded quotas. We enumerate all guesses deterministically,
break ties by site order and discard any branch inconsistent with the
guessed quota code.

Algorithm~\ref{alg:batch} has two uses. In each of the first $s$ passes,
line~\ref{line:batches} of Algorithm~\ref{alg:three} calls it with
$\tau=(i_0,h)$. It builds only the first $h$ trials of batch $i_0$,
updates $\mathcal S$ in place and discards the trials. On the final
pass, line~\ref{line:full-batches} calls it with $\tau=\bot$.
It then returns a full batch of $P$ trials for each remaining pending
part.

At the start of each batch, $V$ contains all unreserved sites
and $W$ contains all clients. Each trial removes its site from $V$
and its clients from $W$. The trial sets within a batch are
therefore disjoint. Different batches may use the same clients.
Since no batch depends on another, we can skip all other batches
when a trial triggers an update.

Each update changes the status of one part. Fixing the site of
an existing anchor preserves its witness and support. If the trial
creates a new anchor, we guess the path comparisons and update
the groups as in line~\ref{line:comparisons} of Algorithm~\ref{alg:three}.

Covering clients uses no quota row. Algorithm~\ref{alg:batch}
reads just one row for each restart and one per source on the
final pass. The total number of rows is therefore
\[
  \underbrace{s}_{\text{restarts}}+
  \underbrace{|I|}_{\text{final pass}}\le 3k+k=4k.
\]
We count repeated requests separately.
Even if $c_{iu}$ stays fixed, removing a pending label can destroy
the path that allowed $q_{iu}=0$.

Encoding entries separately would take $O(k^2\log(2k))$ bits.
To save the logarithmic factor, we decode rows in reverse order.
Once $u$ becomes an anchor, $X_u$ can only shrink. A later count
$c_{iu}=|C_i\cap X_u|$ thus bounds the earlier count from below.
This lets us reuse paths from later passes to bound earlier levels.

\begin{algorithm}[H]
\caption{\textsc{BuildBatches}$(\mathcal S,\tau)$ --- Independent Trial Batches}
\label{alg:batch}
\small
\algcontext{The instance and deterministic tie-breaking order of Algorithm~\ref{alg:three}.}
\algio{State $\mathcal S$ after coverage and either $\tau=(i_0,h)$ with $i_0\in I$ and $1\le h\le P$, or $\tau=\bot$ for the final pass.}
      {An in-place update of $\mathcal S$ if $\tau\ne\bot$, or the full batches $(\mathcal B_i)_{i\in I}$ otherwise.}
\begin{algorithmic}[1]
\IF{$\tau=\bot$}
  \STATE Set $\ell_i\gets P$ for every $i\in I$
\ELSE
  \STATE Set $\ell_{i_0}\gets h$ and $\ell_i\gets 0$ for every $i\in I\setminus\{i_0\}$
\ENDIF
\FOR{each $i\in I$ with $\ell_i>0$, in the order of the quota rows}
  \STATE Read the next quota row $(q_{iu})_{u\in J}$ for $i$
  \STATE Initialize $\mathcal B_i\gets()$, $V\gets F\setminus Z$ and $W\gets C$
  \FOR{$a=1,\ldots,\ell_i$}
    \STATE For each $y\in V$, let $D_y=W\cap B(y,r_i)$
    \STATE $E\gets\{y\in V:|D_y\cap X_u|\ge q_{iu}\text{ for all }u\in J\}$
    \SHORTIF{$E=\varnothing$}{discard this branch}
    \STATE Choose $y\in\arg\max_{z\in E}\min\{U_z,|D_z|\}$
    \STATE Append $(y,D_y)$ to $\mathcal B_i$
    \STATE $V\gets V\setminus\{y\}$ and $W\gets W\setminus D_y$
  \ENDFOR
\ENDFOR
\SHORTIF{$\tau=\bot$}{\textbf{return} $(\mathcal B_i)_{i\in I}$}
\STATE Let $(y,D)$ be the $h$-th trial of $\mathcal B_{i_0}$
\STATE \textsc{Guess} one of the following three updates
\IF{the update fixes a site}
  \STATE \textsc{Guess} a part $j$ that is not yet exact
  \SHORTIF{$j\notin J$}{set $p_j\gets y$}
  \STATE Make $j$ an exact anchor at $y$
\ELSIF{the update promotes a part}
  \STATE \textsc{Guess} $j\in[m]\setminus J$ and a cell $A$ with $D\cap A\ne\varnothing$
  \STATE \textsc{Guess} $p_j$ from the hitting list on $D\cap A$ at density $1/(2k)$ (Appendix~\ref{app:common})
  \STATE Make $j$ an anchor with witness $p_j$
\ELSE
  \STATE Set $j\gets i_0$ and make $j$ direct at $y$
\ENDIF
\STATE Release any previous reservation of $j$
\SHORTIF{$j$ is exact or direct}{reserve $y$ for $j$}
\IF{$j$ has just become an anchor}
  \STATE Set $B_j\gets B(p_j,2r_j)$
  \STATE \textsc{Guess} path comparisons and update groups $X_u$ as in Appendix~\ref{sec:anchor-groups}
\ENDIF
\STATE Discard the trials and \textbf{return} with $\mathcal S$ updated in place
\end{algorithmic}
\end{algorithm}

Algorithm~\ref{alg:sites}, called in line~\ref{line:choose} of
Algorithm~\ref{alg:three}, guesses the frequent anchors $H_i$ for each
source $i$ (Section~\ref{sec:three-search}). A candidate site $w$ for
anchor $t$ must satisfy
\[
  \bigl|\{(y,D)\in\mathcal B_i : B(w,r_t)\cap D\ne\varnothing\}\bigr|
       \;\ge\; P/(2k)
       \qquad\text{for each } i\in I \text{ with } t\in H_i.
\]
This test uses only the trial sets and the guessed $H_i$.
We retain the reserved sites, choose the other anchor sites and select
one core per source, keeping all sites distinct. The capacity list
in Appendix~\ref{app:common} contains the $k$ available sites of highest
capacity, or all of them if fewer remain.

Algorithm~\ref{alg:sites} tries all budgets from Section~\ref{sec:three-cost}.
For the right sites and budgets, the flow in Appendix~\ref{app:common}
finds a feasible assignment without knowing the optimal loads or
exchange paths.

\begin{algorithm}[H]
\caption{\textsc{ChooseSites}$(\mathcal S,\mathcal B)$ --- Site Selection and Radius Budgets}
\label{alg:sites}
\small
\algcontext{The instance and deterministic tie-breaking order of Algorithm~\ref{alg:three}.}
\algio{The final state $\mathcal S$ and the full trial batches $\mathcal B=(\mathcal B_i)_{i\in I}$.}
      {A set $A$ of distinct sites, one per label, and the corresponding radius budgets $b$.}
\begin{algorithmic}[1]
\STATE Initialize $A\gets Z$, retaining all reserved sites
\STATE \textsc{Guess} the set $H_i\subseteq J$ of frequent anchors for each $i\in I$
\FOR{each anchor $t\in J$}
  \STATE $E_t\gets F\cap B(p_t,r_t)$
  \FOR{each $i\in I$ with $t\in H_i$}
    \STATE Retain only sites $w\in E_t$ for which $B(w,r_t)$ meets at least $P/(2k)$ trial sets of $\mathcal B_i$
  \ENDFOR
  \IF{$t$ is exact}
    \STATE Let $w_t$ be its reserved site
    \SHORTIF{$w_t\notin E_t$}{discard this branch}
  \ELSE
    \SHORTIF{$E_t\setminus A=\varnothing$}{discard this branch}
    \STATE \textsc{Guess} $w_t$ from the capacity list of $E_t\setminus A$ (Appendix~\ref{app:common})
    \STATE $A\gets A\cup\{w_t\}$
  \ENDIF
\ENDFOR
\FOR{each source $i\in I$}
  \STATE \textsc{Guess} a core trial $(y_i,D_i)\in\mathcal B_i$
  \SHORTIF{$y_i\in A$}{discard this branch}
  \STATE $A\gets A\cup\{y_i\}$
\ENDFOR
\STATE For each direct part $j$, set $b_j\gets 3r_j$
\FOR{each source $i\in I$}
  \STATE \textsc{Guess} $b_i\in\{3r_i\}\cup\{r_i+2r_t:t\in J\}$
\ENDFOR
\STATE Set $\bar b_g\gets R$ and $\bar b_t\gets 3r_t$ for every $t\in J\setminus\{g\}$
\FOR{each anchor $t\in J$}
  \STATE \textsc{Guess} $b_t\in\{\bar b_t\}\cup\{r_t+2r_i:i\in I\}$
\ENDFOR
\STATE \textbf{return} $(A,b)$
\end{algorithmic}
\end{algorithm}

It remains to encode the quota rows that Algorithm~\ref{alg:batch}
reads across successive passes.

\begin{lemma}\label{lem:joint-rows}
The sequence of anchor insertions and row occurrences on the
comparison branch, together with all the requested quota rows,
admits an encoding of $O(k^2)$ bits. The search can decode the
rows before the first pass.
\end{lemma}
\begin{proof}
List the at most $k$ insertions and $4k$ row occurrences in
chronological order, recording their types and labels in
$O(k\log(2k))$ bits. A triggering row precedes any insertion
it causes. Each row needs one entry for every earlier insertion.

Pad the list with blanks to the smallest power of two $N\ge5k$
and bisect it recursively. At each split form a rectangle with
the rows in the right half and the anchor columns inserted in the
left half.

Each required entry belongs to exactly one rectangle,
at the split that first separates its two events. Every anchor in
a rectangle is present throughout its rows.

Fix a split with halves of length $p$. Decode its rectangle from
the last row to the first, and within each row in order of anchor
insertion. Start with an empty undirected bipartite graph on the
rows and columns of this rectangle. Insert each positive quota
as an edge of its decoded level.

Just before reading $(i,u)$, let
$\ell$ be the largest bottleneck level of a path between its endpoints
in this graph, or zero if they are disconnected. For a positive quota,
\[
                       \ell\le\beta_{iu}\le b_{iu}+1 .
\]
For the first inequality, map each row occurrence back to its label.
Every label pending later was pending in the current pass, and
each old group $X_u$ can only shrink. Hence every edge already
read had at least its recorded level in the full count graph of
the current pass. A decoded path maps to a walk in that graph,
even if a label occurs several times. Removing cycles cannot lower
its bottleneck. The second inequality follows from the quota rule
in Section~\ref{sec:three-quota}.

Thus a retained entry can fall at most one level below $\ell$.
Use one of three flags to record a zero quota, level $\ell-1$, or
level $\ell+d$ with $d\ge0$. Only the last flag needs an increment.

We charge each positive increment $d$ to an increase in the weight
of a spanning forest. Start with the empty forest and update it
only when $d>0$. Every edge joining two components has $\ell=0$
and positive level, so $d>0$ and we add the edge to the forest.
Thus the forest spans each component of the decoded graph.
If $d>0$ and the endpoints are already connected, replace a lightest
edge on their forest path by the new edge. The removed edge has
level at most $\ell$, so the gain is at least $d$ in either case.
With at most $2p$ vertices and levels at most $k+1$, the total gain
is at most $2p(k+1)$.

There are at most $p^2$ flags. Counting nonnegative increments
with this sum bound gives at most
\[
  3^{p^2}\binom{p^2+2p(k+1)}{p^2}
       =2^{O(p^2\log(2+k/p))}
\]
codes per rectangle. At depth $a$ there are $2^a$ rectangles
with $p=N/2^{a+1}$. Summing the bit lengths gives
$O(k^2\sum_{a\ge0}(a+1)/2^a)=O(k^2)$.
The decoder uses only the event list and the rectangle codes.
It rejects invalid levels and recovers each positive quota as
$T^{b_{iu}-1}$.
\end{proof}

\paragraph{Two restarts in one rectangle.}
Consider a block split as
$(g,u,v_0,v\mid i_1,j,i_2,\text{blank})$.
Here $g,u,v$ are anchor insertions, $v_0$ is an earlier row
that triggers the insertion of $v$, and $i_1,i_2$ are two
occurrences of label $i$. The rectangle has columns $g,u,v$
and rows $i_1,j,i_2$.

Suppose the pending labels $i,j$ have counts $(B,B,1)$ and
$(B,B,B)$, respectively, with $B=T^2$ as in
Section~\ref{sec:three-quota}. First the batch for $i$ makes
anchor $u$ exact, keeping its support. Then the batch for $j$
makes $j$ direct. In the final pass only $i$ remains pending.
Initially the path $i$--$g$--$j$--$v$ has bottleneck level three,
so the quota at $iv$ is zero. Once $j$ leaves, the count at $iv$
is still one but its quota becomes one.

The decoder reads the rows in reverse order. Each triple below
uses column order $g,u,v$. A retained level of zero indicates
an omitted entry.
\[
\begin{array}{c@{\qquad}ccc}
\text{row}&\text{retained levels}&\text{bottlenecks }\ell&
   \text{increments }d\\
\hline
 i_2 &(3,3,1)&(0,0,0)&(3,3,1)\\
 j   &(3,3,3)&(0,3,1)&(3,0,2)\\
 i_1 &(3,3,0)&(0,3,3)&(3,0,\text{--})
\end{array}
\]
At $jv$ the path $j$--$g$--$i_2$--$v$ gives $\ell=1$. An increment
of two recovers level three and replaces the level-one forest edge.
At $i_1u$ the decoder already has $\ell=3$, so $d=0$. The increments
sum to $7+5+3=15$, the weight of the five final forest edges.

\section{Supplementary Proofs for the 2-Approximation}\label{sec:routing}

We give the details of the comparison branch of
Algorithm~\ref{alg:uniform-search} under hard capacities.
Sections~\ref{mix-sec:rounding}--\ref{mix-sec:peel} justify
the choices of witnesses, candidate sites and donors.
Sections~\ref{mix-sec:mixdp}--\ref{mix-sec:transfer} prove that
the single postorder suffices and that distinct clients can
realize all transfers. Section~\ref{mix-sec:example} works out
the counts in Figure~\ref{fig:forest-path}. We then prove
Lemma~\ref{mix-lem:routingbudget}, give the two subroutines and
bound the search size in Section~\ref{mix-sec:search}.

\subsection{Paying for Rounding with One Site}\label{mix-sec:rounding}

Rounding can push the total budget above $2\OPT$. We recover
the excess by keeping one facility at its optimal site.

Here $P=C=F$ and $n=|P|$. After the preprocessing in
Appendix~\ref{app:common}, solve instances with $k<4$ or $n\le400k^5$
exactly by enumerating sites and realized radii. Otherwise
feasibility gives $U\ge n/k$. Round the radii up on the common
grid of step $R/(6k)$, where
$R=\max_i r_i^*>0$. With $S=\sum_i r_i$ and
$Q=\lfloor U/(32k)\rfloor$,
\[
             2S\le 2\OPT+R/3,\qquad
             Q/k\ge n/(64k^3)>6k^2 .
\]
Guess which parts are \emph{large}, meaning $m_t>Q/k$.
All small parts together have at most $Q$ clients.

With a budget of $2r_i$ per part, it suffices to save $R/3$.
If a small part has $r_i\ge R/3$, keep one such part at $o_i$ at
cost $r_i$. Otherwise fix a large part $g$ with $r_g=R$ at $o_g$
at cost $R$. Only small parts require increases at $g$, and the
largest increase suffices. It is at most $2R/3$, saving at least
$R/3$. Guess the fixed label and site.

\subsection{Pivots and Possible Locations}\label{mix-sec:reservations}

Algorithm~\ref{alg:uniform-search} branches on all outcomes of
tests on unknown data. We analyze the \emph{comparison branch}
consistent with a fixed optimal assignment.

\paragraph{Sites and pins.}
A label is \emph{revealed} once we know its true site. This alone
does not fix the opening there.
Reserve the set $Z_0$ of revealed large sites, including $o_g$
if present. Each such site is itself a client. Guess its original
label and keep it with that label as a \emph{pin}.
Write $F_i=C_i\cap Z_0$, $P^\circ=P\setminus Z_0$ and
$C_i^\circ=C_i\setminus F_i$. All client sets below exclude
pins unless stated otherwise. Sites range over $P$. A trial
center $y$ for $i$ must always have $F_i\subseteq B(y,r_i)$.

\paragraph{Finding pivots.}
A \emph{pivot} is a part $t$ with a known point in $B(o_t,r_t)$.
Opening there at $2r_t$ covers $C_t$. Make every large label
a pivot. A $4k$-hit list on $P^\circ$
at density $Q/(2kn)$ gives distinct initial witnesses
$w_t^0\in B(o_t,r_t)$ avoiding all true sites $O$ and all small
pivot sites. Indeed $|C_t^\circ|>Q/k-k\ge Q/(2k)>8k$, and
fewer than $3k$ points are forbidden at each choice.
The fixed small part, if present, is a revealed pivot.
Given $x\in B(o_i,r_i)\setminus Z_0$ for a small nonpivot $i$,
we can \emph{promote} $i$ to a pivot by fixing it at $x$.
If $x$ is the true site of a large pivot, reveal that pivot
instead. Guess the case and label as needed.
Small pivots may coincide and never occupy a large true site.

\paragraph{Common coverage.}
For each pivot $t$ keep witnesses $W_t\subseteq B(o_t,r_t)$,
including every initial location $w_t^0$ for a large pivot or the
permanent site for a small one. For $a\in\{0\}\cup\{r_i,2r_i:i\in[m]\}$ put
\[
 K_t(a)=\begin{cases}
 B(o_t,r_t+a), & t\text{ revealed},\\
 \bigcap_{w\in W_t}B(w,2r_t+a), & \text{otherwise}.
 \end{cases}
\]
Even after revelation, any witness covers $K_t(a)$ at $2r_t+a$.
At $o_t$ a revealed pivot needs only $r_t+a$. Check that the sets $K_t(0)$ cover
$P^\circ$ initially and after each addition to $W_t$. Each
$K_t(0)$ contains both $C_t$ and $o_t$, so an uncovered client
belongs to a nonpivot and cannot be a large pivot's true site.
Promote its label at that point.

\paragraph{Sharing locations.}
Reserve distinct witnesses and merger sites for large pivots,
avoiding existing small locations. Enumerate the listed candidates.
Only the comparison branch needs to avoid the unknown true sites
$O$. A large pivot with attachments or a merger keeps its true
site free of large openings. Released witnesses still constrain
$K_t$ but occupy no site.

A small part may use a separate \emph{primary} or share a large
site by a merger. Small pivots and separate primaries avoid
$Z_0$ and the reserved large locations. They may otherwise
coincide, even with unknown true sites. Shared locations pay
the largest required radius.

A promotion or revelation immediately starts a new \emph{stage}
at line~\ref{line:stage}. Keep all pivots, pins and witnesses,
release temporary sites and choose fresh $w_t^0$. Each label
can be promoted once and revealed once, so there are at most
$2k+1$ stages. Each $K_t(a)$ can only shrink, even on revelation
since $W_t\subseteq B(o_t,r_t)$.

\subsection{Attachments and Short Neighbors}\label{mix-sec:attach}

A pivot may reach an entire part yet lack the capacity to serve it.
Attaching the part frees an opening that we can use for a backup.

For each nonpivot $i$ guess the \emph{eligible} pivots
$N_i=\{t:o_i\in K_t(r_i)\}$. For $t\in N_i$, the triangle inequality
gives $C_i\subseteq K_t(2r_i)$, including pins. An increase of
$2r_i$ at $t$ can \emph{attach} $i$, freeing one opening, or
serve a later request $t\to i$. Only the largest increase matters.

\paragraph{Paying for a backup.}
Attach each nonpivot eligible at a small pivot to one such pivot.
The total load including small pivots is at most $Q$. A large pivot
may already be full. For each large $t\ne g$ with remaining
eligible labels $S_t\ne\varnothing$, choose $i$ of largest radius
in $S_t$. Its budget pays for the increase. Attach all of $S_t$
if the other labels' doubled radii pay for a backup of radius
$r_t$. Recompute after each step. At termination
\begin{equation}\label{mix-eq:short-neighbors}
              2\sum_{j\in S_t\setminus\{i\}}r_j<r_t .
\end{equation}
Thus $t$ can be \emph{short} ($r_t<r_i$) only for the largest
label $i$. The pivot $g$ is never short.

\paragraph{Reducing the number of revealed short neighbors.}
For each remaining $i$ reserve the set $R_i$ of its revealed
short neighbors. These sets are disjoint by~\eqref{mix-eq:short-neighbors}.
Process unserved labels in nonincreasing order of $r_i$.
When $|R_i|\ge2$, savings at one neighbor can fund a backup at another.

In this case let $h_t$ sum the radii of the other unserved
neighbors of each $t\in R_i$. By~\eqref{mix-eq:short-neighbors},
$d_t=r_t-2h_t>0$. Choose $t$ minimizing $d_t$ and attach $i$ and
all these neighbors to $t$. The increase and backup exceed their
doubled radii by at most $d_t$. At another $v\in R_i$, keep $o_v$
and serve smaller requests directly at cost at most $r_v+2h_v$.
The saving $d_v\ge d_t$ covers the deficit. Disjointness of the
$R_i$ and the restriction of mergers to unrevealed pivots keep
$v$ free of attachments and mergers. Keep the other unused reserved pivots of labels served in
this step at their true sites for direct service, claiming no further savings.

Each remaining nonpivot, now \emph{active}, has at most one
\emph{revealed} short neighbor. Guess which active labels have
$C_i^\circ=\varnothing$. Skip these in trial scans, contact tests
and the count graph. After placing other primaries, scan for a
site covering $F_i$ at $r_i$ outside reserved large locations.
The site $o_i\notin Z_0$ witnesses feasibility.

\paragraph{Ordinary capacity limits.}
Count the clients of a pivot and its attachments as \emph{ordinary}.
Set aside $p_t^0$ places for their pins, leaving $U_t^\circ$
places for unpinned clients under the temporary limit $U'_t$.
\[
 U'_t=\begin{cases}
 Q,&t\text{ small},\\
 U+Q,&t\text{ large with attachments},\\
 U,&t\text{ large without attachments},
 \end{cases}
 \qquad
 p_t^0=|F_t|+\sum_{i\text{ attached to }t}|F_i|,\qquad
 U_t^\circ=U'_t-p_t^0 .
\]
The comparison meets these limits because all small labels together
have load at most $Q$ including pins. Count each merged primary and
its pins separately. Backups remove excess load at large sites.

\subsection{When Can We Keep the Trial Groups?}\label{mix-sec:coarse}

When clients of one pivot join another pivot's group, we need
a path back through overlapping service sets. We retain the
groups while these paths can carry the required corrections. Set
\[
 T=2^{\lceil(\log_2 n)/k\rceil},\qquad H=k^8T,\qquad
 \gamma=2^{-\lceil20\log_2 k\rceil},\qquad
 \eta=\gamma/T,\qquad M=2k^2 .
\]
We pack $H$ trials per label, round counts with relative error
$\gamma$ and cap client selections using $\eta$. The count
graph has at most $M$ edges.

\paragraph{Count intervals.}
Record zero separately. For a positive count record the leading
bit position and up to $p$ further bits. Filling missing bits
with zeros or ones gives endpoints $l,u$ with $u-l\le2^{-p}l$.
There are $O(2^p\log(2n))$ codes. We extend $p=3$ for trial
quotas to $p=\log_2(1/\gamma)$ for final counts.

\paragraph{Sparsity.}
On any specified nonempty $V\subseteq P^\circ$ test
\begin{equation}\label{mix-eq:sparse}
       |C_j^\circ\cap V|<\eta|V|\qquad\text{for every nonpivot }j .
\end{equation}
Include attachments in the test. On failure guess a violating
label and a hit at density $\eta$ in $V$. The promotion rule
of Section~\ref{mix-sec:reservations} ends the stage.
Otherwise some pivot owns at least $|V|/(2k)$ clients of $V$.

\paragraph{One order of pivots.}
We use the order proved in Lemma~\ref{mix-lem:stable}.
In the directed overlap graph of that lemma write
$R_{uv}=|D_u\cap L_v|$ for the weight of $u\to v$.

\paragraph{Trial groups (line~\ref{line:groups}).}
Guess the order in Lemma~\ref{mix-lem:stable} for large pivots
with $D_t=C_t^\circ$ and $L_t=K_t(0)$. Group just the clients in
$X=P^\circ\setminus\bigcup_{s\text{ small pivot}}K_s(0)$,
writing $X_h$ for the group of $h$ and $X_h=\varnothing$ for
small $h$. Every active $C_i^\circ$ lies in $X$, since a client
in $K_s(0)$ would make $i$ eligible at $s$.

Form cells separately for each active $i$. Split each $X_h$
by $B(o_t,r_t)$ if $i$ has a revealed short neighbor $t$, and
leave it intact otherwise. This preserves a point of contact
with $t$ for Section~\ref{mix-sec:primary}. In these at most $2k$
cells $A$ guess $c_{iA}=|C_i^\circ\cap A|$ at precision three,
giving $q_{iA}\le c_{iA}\le9q_{iA}/8$ for lower endpoints $q_{iA}$.
Cell $A$ is positive if $q_{iA}>0$.

\paragraph{Restart rule.}
After line~\ref{line:scan} adds witnesses, check coverage.
If any $N_i$ shrinks, recompute attachments and groups from
line~\ref{line:attach}. Otherwise return to line~\ref{line:groups}
only if a strong component of the large pivots splits at a level
in $1,T,\ldots,T^{\lfloor\log_T n\rfloor}$. Branch on these
events. In either case release private sites and clear trial
data, retaining all witnesses.

A retained $X_h$ may extend beyond $K_h(0)$. For $b=|C_t^\circ\cap X_h|>0$,
Lemma~\ref{mix-lem:stable} and the restart rule keep $h$ and $t$
mutually reachable at level $T^{\lfloor\log_T b\rfloor}\ge b/T$,
as needed for~\eqref{eq:cutgroups}.

\subsection{Finding Trial Sites and Selecting Donors}\label{mix-sec:peel}

With the trial groups fixed, we look for sites from which pivots
can support the transfers computed later.
A trial $(y,D)$ for $i$ offers clients $D\subseteq B(y,r_i)\cap X$
at a site $y$ satisfying $F_i\subseteq B(y,r_i)$. A primary can
fix its clients or stay \emph{flexible}, drawing them later from
a pool. The goal of \textsc{Scan} is to find a donor for each
positive cell of $i$ or to secure pools for $i$.

At the start of each scan, partition $X$ by the trial groups,
their cell splits, the current sets $K_t(a)$ and all saved trial
balls. Test sparsity on every nonempty part, called an \emph{atom}.
This test also applies in the final scan, even if no label
remains to be processed. The Hall argument in
Section~\ref{mix-sec:transfer} uses the resulting partition.

\paragraph{One rule for reserving clients.}
Refine the atoms by membership in each earlier pool and
isolate the currently reserved large locations as singletons.
Test sparsity on each resulting \emph{fine cell} $J$ before
building the next trial. A trial takes at most $\lfloor\eta|J|\rfloor$
clients of each $J$. A flexible primary reserves a pool of
$\lceil7q_{iA}/4\rceil$ clients per positive cell $A$, with cap
$\lfloor4\eta|J|\rfloor$ in each $J$. Both operations are simple
scans since each $J$ lies in a single $A$ for a given label.
Unless specified otherwise, test each candidate site and take
available clients up to the caps. Refining by each new pool limits
how many of its clients later trials and pools can use. They must
also avoid all previously fixed clients.

\paragraph{Packing trials.}
For a label $i$ still under consideration, greedily build $H$
disjoint trials. In each cell $A$ a trial takes
$p_A=\lceil7q_{iA}/8\rceil$ clients as its \emph{offer} in $A$.
Require its center to agree with $o_i$ on membership in every
$K_t(r_i)$, using the guessed set $N_i$.

After packing each trial, test sparsity on each nonempty $D\cap A$.
Together, earlier trials then use at most $\eta H p_A$ clients
of $C_i^\circ$ in $A$. Since $\eta H\le k^{-12}$ and $p_A\le q_{iA}$,
at least $7q_{iA}/8$ true clients remain, hence at least $p_A$ by
integrality. Sparsity on fine cells ensures that the remaining
clients respect the trial caps, so $o_i$ can supply another trial.

In a positive cell $A$, let $U_A$ be the union of the $H$ offers.
By sparsity some pivot $t$ owns at least $Hp_A/(2k)$ clients
in $U_A$. Call any such $t$ an \emph{owner} of $A$. It is large
since $U_A\subseteq X$. A trial meeting $C_t^\circ$ has its
center in $K_t(r_i)$, so $t$ is eligible by the membership test.
The owner's share and $c_{iA}\le9q_{iA}/8$ give
\begin{equation}\label{eq:manyowners}
             c_{iA}\le 4k|C_t^\circ\cap A|/H .
\end{equation}

\paragraph{Choosing a useful hit.}
We need a hit $x\in U_A\cap B(o_t,r_t)$ whose trial $(y,D)$
has the following property in \emph{every} positive cell
$A'\subseteq X_h$, for each large pivot $v$.
\begin{equation}\label{eq:wide}
 |D\cap A'\cap C_v^\circ|\ge p_{A'}/(2k)
 \quad\Longrightarrow\quad
 |B(o_v,r_v)\cap X_h|\ge T p_{A'} .
\end{equation}
If $v$ supplies many clients of the trial, its true ball must
cover at least $T$ times the offer size in $X_h$. This coverage survives
every choice of witness for $v$ and will supply the margin in
Section~\ref{mix-sec:transfer}.

To find such a hit, construct a list on $U_A$ that meets the
owner's ball often but rarely meets an offer from a trial
violating~\eqref{eq:wide}. Take as dense sets all ball traces of
density at least $1/(2k)$.
For each $A'$ and each possible ball $B$ with
$|B\cap X_h|<Tp_{A'}$, flag trials having at least
$p_{A'}/(2k)$ clients in $B\cap A'$. Fewer than $2kT$ trials
are flagged by disjointness. Their offers in $A$ form one
sparse set of density at most $2kT/H\le 1/(128k^3)$.
Include singletons and individual offers in $A$ as sparse sets too.

Take a list of $s=O(k^3\log(2n))$ points, allowing repetition,
hitting each dense set at least $s/(4k)$ times and each sparse
one at most $s/(32k^3)$ times.

\begin{samepage}
For independent uniform draws, let $Z$ count the hits of a given
set. The expected sum
of $2^{s/(4k)-Z}$ over dense sets and $2^{Z-s/(32k^3)}$
over sparse sets is less than one for a sufficiently large
multiple $s$ of $32k^3$. Indeed each expectation is
$e^{-\Omega(s/k^3)}$ by $\mathbb E[2^{\pm Z}]=(1-d+d2^{\pm1})^s$
at density $d$, and there are polynomially many sets.
At each draw choose a point minimizing the conditional expectation.
\par\end{samepage}

The owner's ball is dense. Avoid the at most $2k^2$ sparse
sets for the true balls, at most $3k^2$ forbidden sites
(true sites, reservations and temporary locations), and if
needed one previously used trial. These fewer than $8k^2$ sets
cannot exhaust its hits. Guess a surviving entry. Avoiding
the flagged trials gives~\eqref{eq:wide}.

\textsc{Scan} can save a hit for a donor or combine two trials
to form pools for a flexible primary.

\begin{lemma}\label{mix-lem:peeling}
When the loop ends at line~\ref{line:scanend}, each active label
with unpinned clients either has pools and is called \emph{removed},
or is a \emph{source}. Each positive cell $A$ of a source $i$ has
a designated owner $t=p(i,A)$, its donor. All short designations
of $i$ use the same revealed pivot. For every nonshort designation
$t\ne g$ we have a saved trial satisfying~\eqref{eq:wide} and a
private hit $x_{it}$ in both its ball and $B(o_t,r_t)$.
\end{lemma}
\begin{proof}
Scan labels without designations in order. If every positive
cell of $i$ has a nonshort or revealed owner, designate one
such owner per cell. This makes $i$ a source and ends the scan.
For each distinct nonshort $t\ne g$ reserve a hit from one such
cell, save its trial and add the hit to $W_t$.
Apply the restart rule of Section~\ref{mix-sec:coarse}. If the
groups survive, keep all designations, clear temporary pools
and mergers, and scan again. Although $K_t(a)$ may shrink,
the trial groups, their cells and the saved trial balls stay
fixed, so the quotas and bounds~\eqref{eq:manyowners}
and~\eqref{eq:wide} still hold.

Otherwise some positive cell has only unrevealed short owners.
Guess such a cell and one of its owners $t$. Choose two hits
$x,x'$ in distinct trials for this owner. The trials' disjoint
offers supply the pools for $i$ since
$2p_A\ge\lceil7q_{iA}/4\rceil$ in every cell and the two
trials together respect the pool caps.

Write $s=r_t<r_i$. To serve the pools and pivot at one site use
\[
 Z=B(w_t^0,s)\cap B(x,s)\cap B(x',s)
       \cap\bigcap_{j:\,x_{jt}\ {\rm reserved}} B(x_{jt},s).
\]
Every ball in this intersection contains $o_t$. If
$|Z|\le 10(k+1)^2$, guess $o_t$ in $Z$ and start a new stage.
Otherwise the first $10(k+1)^2+1$ points include an allowed $z$
avoiding all reservations and true sites. Merge $t$ and the
flexible primary at $z$, remove $i$ and continue the scan.

The site $z$ reaches the pools and pins via $x,x'$ at radius
$2r_i+s$. Via $w_t^0$ it covers $K_t(a)$ at $3s+a\le2r_i+s+a$.
Every other private trial there has $r_j\le s$ by
\eqref{mix-eq:short-neighbors}, so its ball lies within
$s+2r_j$ of $z$ via $x_{jt}$. The merger frees an
opening for a backup at $s$, giving joint cost at most $2r_i+2s$.
Uniqueness in~\eqref{mix-eq:short-neighbors} prevents two mergers
at one pivot. Section~\ref{mix-sec:attach} gives the claim on
revealed short designations.
\end{proof}

\subsection{The Graph of Counts}\label{mix-sec:mixdp}

Each unpinned client of an active label belongs to two groups.
Its trial group determines the cell in which a primary can take
it. Its load group determines where its count starts. The graph
$G$ records how these counts move between pivots and how much
each primary takes from its donors.

\paragraph{Load groups $Y_v$ (line~\ref{line:load}).}
Now use all pivots and all of $P^\circ$. Let $O_t$ consist of
the unpinned clients of pivot $t$ and its attachments, and let
$a_t$ be its largest attachment increase, or zero. Guess a fresh
order from Lemma~\ref{mix-lem:stable} with $D_t=O_t$ and
$L_t=K_t(a_t)$. Write $Y_v$ for the group of $v$. These sets
are fixed, so the lemma applies at level $b$ without rounding.

For every active label extend the count prefixes to
precision $\log_2(1/\gamma)$. This gives
\[
 q_{iA}\le l_{iA}\le c_{iA}\le u_{iA}
       \le \min\{(1+\gamma)l_{iA},9q_{iA}/8\}.
\]

\paragraph{One destination per client.}
Each $x\in Y_v$ contributes one unit at $v$. In the comparison
that unit moves to the destination below. Write $\tau(i,A)$ for
the destination of clients in $C_i^\circ\cap A$ for active $i$.
\[
\begin{array}{ll}
 \text{Client}&\text{Destination}\\ \hline
 x\in O_t &t\\
 x\in C_i^\circ\cap A,\ i\text{ a source} &p(i,A)\\
 x\in C_i^\circ\cap A,\ i\text{ removed},\ A\subseteq X_h &h
\end{array}
\]
Let $m_{vt}$ count the clients in $Y_v$ destined for $t$.
For $v\ne t$ and $m_{vt}>0$ put an ordinary edge $v\to t$
of comparison value $m_{vt}$ in the directed graph $G$.
Guess these counts at the same precision, with lower
endpoints $w_{vt}$. Keep opposite edges separate.

\paragraph{Deduct primary counts.}
For removed labels deduct the upper counts at their destinations,
giving signed initial values
\[
 B_h=|Y_h|-\sum_{i\ {\rm removed}}\sum_{A\subseteq X_h}u_{iA}.
\]
For a source $i$ add one edge $t\to i$ per distinct donor $t$.
Let $d_{iA}$ be the trial count in cell $A$. Summing only over
cells designated to $t$, write
\[
      c_{it}=\sum_A c_{iA},\qquad w_{ti}=\sum_A l_{iA},
             \qquad d_{ti}=\sum_A d_{iA}.
\]
The comparison credits $t$ with $c_{it}$ clients of $i$. A trial
deducts $d_{ti}$ clients there. Both totals lie in
$[w_{ti},(1+\gamma)w_{ti}]$ whenever $d_{iA}\in[l_{iA},u_{iA}]$.

For edge counts $f$ let $\partial f$ be outflow minus inflow.
The comparison vector $f^*$ uses $m_{vt}$ on ordinary edges and
$c_{it}$ on source edges. Each source then deducts exactly what
it credited at each donor. Thus the load $B_t-\partial f^*(t)$
equals $|O_t|$ less the rounding excess of removed labels in
$X_t$, and is at most $U_t^\circ$.

\paragraph{The forest.}
Use the lower endpoints $w_e$ as weights and take a maximum
spanning forest $F$ of the underlying undirected graph, keeping
parallel edges distinct. Root each tree at a pivot. There are
at most $M=2k^2$ edges in $G$. Each subtree
reports a single balance to its parent, positive for spare capacity
and negative for demand. Section~\ref{mix-sec:rootmix} gives the
rule and proves that larger child reports or trial counts can
only improve the result.

\subsection{Choosing Disjoint Primary Clients in Postorder}\label{mix-sec:primary}

In postorder we choose trials one source at a time. We maintain
the following invariant for each unprocessed source $i$ without
pools. Its clients $C_i^\circ$ avoid all exclusions for $i$, so
$(o_i,C_i^\circ)$ remains available for comparison.

If a host has supplied pools for $i$, take $d_{iA}=u_{iA}$.
Otherwise try each center $y$ satisfying the pin and site rules.
Exclude fixed clients and clients of trials rejected for $i$.
In each cell $A$,
take as many clients as possible up to $u_{iA}$, subject to the
fine cell caps of Section~\ref{mix-sec:peel}. Each fine cell lies
in a single $A$, so we attain all these maxima simultaneously.

At $y=o_i$, the clients of $C_i^\circ$ avoid all exclusions by
the invariant and satisfy every fine cell cap by sparsity.
Thus the trial at $o_i$ satisfies $d_{iA}\ge c_{iA}$ for every
cell $A$, even if it selects different clients.

Discard trials with $d_{iA}<l_{iA}$ in any cell. Among those
passing the cut test of Section~\ref{mix-sec:rootmix}, choose a
trial $(y_i,D_i)$ maximizing the report.

If $D_i$ meets $C_i^\circ$, test sparsity on each nonempty
$D_i\cap A$. The union $D_i\cup C_i^\circ$ respects the pool
caps and offers at least $(2-\eta)q_{iA}$ clients per positive
cell. A common point reaches the union and the pins at $2r_i$.
Scan $D_i$ for a site covering the pins and supporting these
pools. Make $i$ flexible, keeping its counts and report.
Singleton caps exclude reserved sites.

If $D_i$ misses $C_i^\circ$, retry whenever it takes more than half
of an unprocessed source's clients in a cell. This test applies
to each unprocessed $j$ without pools and each cell $A$ of $j$.
The condition is
$|D_i\cap C_j^\circ\cap A|>c_{jA}/2$.
Guess one such pair $(j,A)$ and exclude $D_i$ for $i$ alone.
The rejected trials for $i$ are disjoint and miss $C_i^\circ$,
so the invariant persists. Two disjoint trials cannot each
take more than half of the same set, giving at most $2k^2$
retries for $i$, one per pair.

\paragraph{Hosting other sources.}
In the remaining case, fix $D_i$ and open $y_i$ at $r_i$.
Guess all unprocessed sources $j$ without pools whose $C_j^\circ$
meets $D_i$. Via a common point, $y_i$ reaches all of $C_j$ at
$r_i+2r_j$. Make each such $j$ flexible at this host, charging
$2r_j$ to $j$.

Reserve pools one label at a time, excluding only fixed clients.
Earlier pools may overlap the new one. Fix a positive cell $A$
of $j$. For each fine cell $J\subseteq A$, let $V_J$ be the unfixed
clients in $J\cap B(y_i,r_i+2r_j)$ and set
$s_J=|V_J\cap C_j^\circ|$. Test sparsity on each nonempty $V_J$.
Since $4\eta<1$, sparsity gives
\[
  4s_J\le\min\{|V_J|,\lfloor4\eta|J|\rfloor\}.
\]
The retry test gives $\sum_{J\subseteq A}s_J\ge c_{jA}/2$,
so the caps allow at least $2c_{jA}$ clients in $A$, enough for
$\lceil7q_{jA}/4\rceil$. Every unprocessed source still without
pools now avoids all fixed sets, restoring the invariant.

\paragraph{Simultaneous choices.}
Make the pools disjoint by giving precedence to fixed sets
and to later pools. Earlier fixed clients were excluded at
creation. By refinement each later label takes at most a
$4\eta$ fraction of each earlier pool. At least
$(1-4k\eta)7q_{iA}/4\ge 3u_{iA}/2$ clients remain and the pools
are disjoint. Removed labels take their upper counts, and flexible
sources take their chosen counts with room for up to $u_{iA}/4$
extra units per cell. All selected primary clients together occupy
at most $4k\eta$ of each atom.

\paragraph{A short contact.}
A source with fixed clients is \emph{paid}. Mark a paid $i$ if it
has a short designation $t_i$, and set $s_i=r_{t_i}$. These
pivots are distinct, revealed and free of attachments and mergers.
A cell designated to $t_i$ meets $C_{t_i}^\circ$, so the cell
split places it inside $B(o_{t_i},s_i)$. Its lower quota gives
\begin{equation}\label{mix-eq:rootcontact}
                x_i\in D_i\cap B(o_{t_i},s_i).
\end{equation}
Choose the first such point and move the primary from $y_i$
to $x_i$. Singleton caps keep it clear of large locations.

\subsection{Computing the Vacancy Transfers}\label{mix-sec:rootmix}

We first compute how much spare capacity must move between
pivots. The choice of routes can wait, provided the sites we
eventually open satisfy the reachability condition below.
We count ordinary loads and primary groups separately, even
when they share a site.

\paragraph{Where a vacancy can start.}
A pivot with spare capacity can accept another client.
A flexible source can do the same by drawing from its pool.
A marked pair $i,t_i$ gives a third option. Write $t=t_i$
and $s=s_i$. Open $o_t$ at $s$ and the point $x_i$ from
\eqref{mix-eq:rootcontact} at $2r_i$. From $x_i$ we reach
$D_i$ and the pins of $i$ via $y_i$, and all of $C_t$ via
$o_t$ since $2s<2r_i$. Each group $j$ hosted by $i$ contributes
$2r_j$ more, as its pool and pins lie within $r_i+2r_j$ of $y_i$.
Thus $t$ can start a path even when full, by passing original
clients to $x_i$.

We may also \emph{convert} $i$ by adding $2s$ to the radius
at $x_i$. This covers $K_t(2r_i)=B(o_t,s+2r_i)$, including
$C_i$, so $i$ itself can start a path. Both choices use the
same sites. Against a joint budget of $2r_i+2s$, the pair
saves $s$ before conversion and exceeds the budget by $s$ after
conversion. The flexible and converted sources form the set
$\mathcal R$ of \emph{routing roots}. They can start paths
regardless of their position in the spanning forest.

\paragraph{Which paths can a vacancy follow?}
Keep all incidences of $G$, including those of smaller sources at
reserved short pivots. For $i\notin\mathcal R$, an entrance $t\to i$
requests service at $t$ and requires $ti\in E(G)$ and $r_t\ge r_i$.
Then $t$ is a donor of $i$, so $t\in N_i$ and $C_i\subseteq K_t(2r_i)$.
A movable pivot can serve one request privately at a reserved
witness and the rest directly by increasing its radius.
At a merger $z$ the retained hit permits private service, and
Section~\ref{mix-sec:peel} allows ordinary increases even if
$z\notin B(o_t,r_t)$. Prescribed sites, including $g$, use
direct service as in Sections~\ref{mix-sec:reservations}
and~\ref{mix-sec:attach}.

For $h>0$, let $G_h$ be the undirected graph of edges of weight
at least $h$. Form a directed graph $\mathcal D_h$ on
$V(G)\cup\{\Omega\}$. Use ordinary edges of $G_h$ in both directions
and source edges of $G_h$ as exits $i\to u$. Add all permitted
entrances regardless of weight. The new vertex $\Omega$ has arcs
to all routing roots and all marked pivots $t_i$. A path starting
at $t_i$ uses the extra room just described. Any request there
uses direct service at $o_{t_i}$.

For each nontree edge $f$, follow the tree path $P_f$ from the
tail of $f$ to its head and return along $f$ backwards. We impose
condition~\eqref{mix-eq:rootcriterion} of Section~\ref{sec:uniform-routes}
in $\mathcal D_{w_f}$ for each source segment $t,i,u$ of this cycle.

Thus a vacancy needed at $t$ can come from $u$ or from $\Omega$,
and likewise with $t,u$ exchanged. Since $F$ has maximum weight,
the whole cycle $P_f\cup\{f\}$ lies in $G_{w_f}$. It suffices
to prove~\eqref{mix-eq:rootcriterion} at each edge weight $h$
for the two neighbors of each source on every simple cycle of $G_h$.

We may treat entrances to routing roots as free. A path using
one can start at $\Omega$ and keep the suffix from its last such
entrance. Thus a later conversion lets us drop all requests to
the converted source without losing a required transfer.

We prove the count bounds here. Section~\ref{mix-sec:transfer}
shows how to match the resulting service slots to distinct clients.

\begin{lemma}\label{mix-lem:rootmix}
Fix a completed comparison branch.

\emph{(a) Counts.} One deterministic postorder on $F$ chooses primary
counts and transfers independently of the later choice of routes.
Given~\eqref{mix-eq:rootcriterion}, routes bring every ordinary load
within its limit, except for fewer than $Q$ extra units in total at
marked pivots. Each ordinary count differs from $w_e$ by at most
$4M^3\gamma w_e$ and each source exit $e$ is used at most
$4M^3\gamma w_e$ times.

\emph{(b) Clients.} For any such choices obeying the location rules,
these routes admit a simultaneous integral assignment with the prescribed
service and backups. The search takes $2^{O(k^4\lk)}n^{O(1)}$ time.
\end{lemma}

\begin{proof}[Proof of Lemma~\ref{mix-lem:rootmix}(a)]
Start all edge counts at their lower endpoints $w$. Give each
incidence $ti$ a separate vertex at source $i$, called a \emph{port}.
The initial balances at pivot $t$ and port $ti$ are
\[
      \beta_t^{(0)}=U_t^\circ-B_t+\partial w(t),
      \qquad \rho_{ti}=d_{ti}-w_{ti}.
\]
The first is the capacity left after charging $B_t-\partial w(t)$.
The second credits each extra trial slot exactly once. A tree port
can exchange balance freely with its pivot. A nontree port stays
separate until we route the transfers.

\paragraph{Where balances can move.}
Put $b_e=\lfloor\gamma w_e\rfloor$. An ordinary tree edge $e$
can carry $(M+1)b_e$ units either way. Sending one unit along
its given direction reduces its count by one. For each segment
$t,i,u$ on the cycle of a nontree edge $f$, join ports $ti,ui$
at $i$ by an undirected edge of capacity $b_f$. We seek
nonnegative balances everywhere.

The true cell counts $d_{iA}=c_{iA}$ admit such a solution.
Start with the comparison vector $f^*$ of Section~\ref{mix-sec:mixdp}.
For each nontree edge $f$ circulate $f^*(f)-w_f$ around its cycle,
traversing $f$ backwards. This sets its count to $w_f$ and preserves
every divergence. An ordinary tree edge $e$ differs from $w_e$ by
at most $b_e$ initially. The cycles change it by at most another
$Mb_e$, since $w_e\ge w_f$ on the tree path. At each source the
circulation adds to $ti$ and subtracts from $ui$, moving that
much balance from $ui$ to $ti$. Let $\widehat f$ denote the corrected counts.
After adding the net inflow through the port links, the balance at $ti$ is
$(c_{it}-w_{ti})+(\widehat f_{ti}-c_{it})=\widehat f_{ti}-w_{ti}$.
Nontree ports thus finish at zero. Each tree port sends its signed balance
to its pivot. The pivots retain their feasible comparison balances.

\paragraph{One number per subtree.}
Each subtree reports the largest balance it can send its parent.
A negative report asks the parent for the shortfall. In postorder,
pivot $t$ adds its children's reports to $\beta_t^{(0)}$, obtaining
$s$. A root needs $s\ge0$. For an ordinary parent edge of capacity
$b$, require $s\ge-b$ and report $\min\{s,b\}$. To a source parent
report the full sum at the corresponding port.

At source $i$ start port $ti$ with $\rho_{ti}$, adding the report
of $t$ only if $t$ is a child. The parent port $p$ therefore starts
with just its trial increment. Lemma~\ref{mix-lem:port-cuts} gives
the two cuts that test the trial and compute its largest report.

Increasing a child report or a trial count cannot decrease
either cut bound. At every retry, the trial at $o_i$ attains
at least the comparison counts in every cell
(Section~\ref{mix-sec:primary}). A hosted source takes the upper
counts, and a trial meeting its own part keeps its report.
Induction up the tree now gives each parent at least the comparison
report. Recover integral transfers for the chosen trials by flow.

\paragraph{From balances to vacancies.}
Each unit sent from port $ui$ to $ti$ on a link for $f$ gives
a demand $(u,t,w_f)$. By~\eqref{mix-eq:rootcriterion} route a
vacancy to $t$ on a simple path from $u$ or $\Omega$ at threshold
$w_f$. Starting at $\Omega$ leaves the unit at $u$ unused.
Reuniting a nontree port with its pivot adds its nonnegative
final balance. Internal pivots keep their loads. Only starts
at marked pivots can exceed the ordinary limits.

There are at most $M^2$ port edges. Each carries at most
$\gamma w_f$ units, and its routes use only ordinary edges and
exits of weight at least $w_f$. Including the initial adjustment
from $w_e$, the total use of any such edge $e$ is at most
$(M^2+M+1)\gamma w_e\le4M^3\gamma w_e$. Exit weights sum to at most
$Q$, so at most $4M^3\gamma Q$ units use exits.
There are at most $M^2\gamma n<Q$ starts.
\end{proof}

\subsection{From Counts to Distinct Clients}\label{mix-sec:transfer}

\begin{proof}[Proof of Lemma~\ref{mix-lem:rootmix}(b)]
Two sites may count on the same clients. To match all slots
simultaneously, we show that every set of slots has at least
as many distinct clients in the union of its allowed sets.

\paragraph{Slots.}
Each use of an exit $i\to u$ frees one place at $u$. Add all
these uses to $d_{iA}$ in a cell designated to $u$ with largest
$l_{iA}$. Since $w_{ui}$ sums at most $2k$ lower endpoints,
the increment is at most
\[
        4M^3\gamma w_{ui}\le 8kM^3\gamma c_{iA}\le u_{iA}/4.
\]
Write $\bar d_{iA}$ for the resulting count, using $u_{iA}$
for removed labels. In particular $\bar d_{iA}\le2c_{iA}$.
Let $E$ consist of the primary clients chosen in
Section~\ref{mix-sec:primary}, including the extra clients
drawn from pools for flexible starts. Each other exit use
creates an \emph{extra slot} at the site receiving a client.
\[
\begin{array}{lll}
 \text{Step or start}&\text{Receiver}&\text{Allowed set}\\ \hline
 t\to i\to u,\ \text{direct}&t&A\cap K_t(2r_i)\\
 t\to i\to u,\ \text{private}&t&A\cap B(y,r_i)\quad\text{(saved trial)}\\
 \text{converted }i&x_i&A\cap K_{t_i}(2r_i).
\end{array}
\]
Each receiver covers its allowed set. In particular, a private
hit reaches the saved trial ball at $2r_i\le2r_t$, and
Lemma~\ref{mix-lem:peeling} gives coverage at a merger.
Thus $\bar d_{iA}$ counts the selected clients and extra slots
of that cell together.

Let $\tau(i,A)$ be the destination from Section~\ref{mix-sec:mixdp}.
On ordinary edges write $\delta=f-m$ for the change from
comparison counts $m$ to routed counts $f$. Pivot $t$ has
allowed set $L_t$ and ordinary slot count
\[
 a_t^{\rm ord}=|O_t|+\sum_{\tau(i,A)=t}(c_{iA}-\bar d_{iA})
                         -\partial\delta(t).
\]
Each cell credits $c_{iA}$ clients to its destination and deducts
$\bar d_{iA}$ there. Summing over pivots cancels the divergence
term. Together the ordinary and extra slots therefore number
$|P^\circ\setminus E|$.

We also need a bound at each pivot. Let $e_t$ count the direct
and private extra slots at $t$, and let $h_t$ count the paths
starting with $\Omega\to t$. We claim
\[
             a_t^{\rm ord}+e_t\le U_t^\circ+h_t,
             \qquad \sum_t h_t<Q.
\]
Combine each pivot with its ports as in Section~\ref{mix-sec:rootmix}.
On an ordinary edge, a vacancy moving from $v$ to $w$ decreases
$f_{vw}$ by one or increases $f_{wv}$ by one, depending on the
orientation. Either way, the load rises by one at $v$ and falls by one at $w$.
Likewise, $t\to i\to u$ adds a slot at $t$ and deducts one at
$u$ via $\bar d_{iA}$. Changes cancel at internal pivots.
Starting a demand $(a,b,\theta)$ at $\Omega$ leaves the vacancy
at $a$ unused. A routing root absorbs the client itself. Only
the $h_t$ starts at a marked pivot $t$ can cause excess load
there, giving the bound by Lemma~\ref{mix-lem:rootmix}(a).

\paragraph{One cut bound.}
Choose any set $S$ of pivots and any set $J$ of extra slots.
Let $V\subseteq P^\circ$ be the union of their allowed sets.
We must show
\begin{equation}\label{eq:hall}
       \sum_{t\in S}a_t^{\rm ord}+|J|\le |V\setminus E|.
\end{equation}
Taking all slots except the ordinary slots of $t$ then gives
$a_t^{\rm ord}\ge0$. These inequalities suffice for Hall's
theorem since all ordinary slots of one pivot have identical
choices.

For every $t\in S$ we have $O_t\subseteq L_t\subseteq V$.
The $b=\sum_{t\notin S}|O_t\cap V|$ ordinary clients from outside
$S$ give us slack for two errors. The first, $D$, arises when we count clients
by cell destination instead of membership in $V$. It also accounts
for extra slots in $J$ deducted outside $S$. The second,
$|\partial\delta(S)|$, measures the net change in ordinary edge
counts across the cut. We bound each error by $b/4$.

We first compare the trial and load groups with $V$. Write
$X_S=\bigcup_{h\in S}X_h$ and similarly for $Y_S$. We claim
\begin{equation}\label{eq:cutgroups}
 |X_S\triangle(V\cap X)|\le4k^2Tb,\qquad
 |Y_S\triangle V|\le4k^2 b .
\end{equation}
In either current overlap graph, an arc entering $S$ has weight at
most $b$ since its clients belong to an outside pivot and lie in $V$.
For $t,h$ on opposite sides, Lemma~\ref{mix-lem:stable} gives
$|O_t\cap Y_h|\le b$ for load groups. If $a=|C_t^\circ\cap X_h|>0$, new witnesses
have not split their strong component at level
$\lambda=T^{\lfloor\log_T a\rfloor}$ (Section~\ref{mix-sec:coarse}).
A path still enters $S$ at this level, so $a/T\le\lambda\le b$.

A pivot client in the first difference either has its pivot
opposite its group or belongs to an outside pivot and lies
in $V$. This counts at most $k^2Tb+b$ pivot clients.
The same argument gives at most $k^2b+b$ ordinary clients
in the second difference. The remaining clients belong
to nonpivots and lie in $X$. On $P^\circ$, $Y_v$ is $L_v$ minus
the union of earlier service sets. By the final scan in
Section~\ref{mix-sec:peel}, the atoms record all $L_t=K_t(a_t)$,
trial groups and saved balls, and hence all slot supports.
Both differences restricted to $X$ are therefore unions of atoms.
By sparsity, nonpivots account for less than half of each nonempty
difference, proving~\eqref{eq:cutgroups}.

\paragraph{Which counts can disagree?}
A client in cell $A$ of label $i$ contributes a disagreement
if membership in $V$ differs from membership of $\tau(i,A)$
in $S$. Count this separately for original active clients
and selected clients in $E$, using the relevant cell in each
role. Add one for every slot of $J$ deducted outside $S$.
We bound the total $D$ by $b/4$.

\begin{itemize}
\item If $A\subseteq X_h$ and $\tau(i,A)$ is opposite $h$,
charge both counts in full. By~\eqref{eq:manyowners} and
$|C_{\tau(i,A)}^\circ\cap X_h|\le Tb$, we have
$c_{iA}\le4kTb/H$. Over at most $2k^2$ cells the charge
$c_{iA}+\bar d_{iA}$ totals at most $24k^3Tb/H$.
\item In the remaining cells disagreeing clients lie in
$X_S\triangle(V\cap X)$. On each atom sparsity bounds the
active fraction by $k\eta$ and the pool caps bound the selected
fraction by $4k\eta$. Their total contribution is at most
$5k\eta\cdot4k^2Tb$.
\item Consider a remaining slot of $J$ deducted outside $S$.
Then $h\notin S$, so $V\cap X_h$ lies in the first difference
in~\eqref{eq:cutgroups}. We show $c_{iA}\le8k^2b$.
For direct or converted service, $C_i^\circ\cap A\subseteq V\cap X_h$
and sparsity gives the bound. For private service the saved
offer puts $p_A\ge c_{iA}/2$ clients in $V\cap X_h$. If
$b\ge p_A/4$ the bound follows immediately. Otherwise fewer
than $p_A/4$ of these clients belong to outside pivots. By
sparsity on the offer some pivot $v\in S$ owns at least
$p_A/(2k)$ of them. Since $B(o_v,r_v)\subseteq L_v\subseteq V$
on unpinned clients, \eqref{eq:wide} gives
$Tp_A\le|V\cap X_h|\le4k^2Tb$. Summing the increment bound
over at most $k^2$ exits gives $64k^5M^3\gamma b$.
\end{itemize}
The three bounds sum to at most $b/4$ for $k\ge4$.

\paragraph{Hall's inequality.}
An ordinary edge crossing the cut counts clients whose load
group and destination are on opposite sides. At least one
of these two classifications disagrees with membership in $V$.
The group disagrees at most $4k^2b$ times by~\eqref{eq:cutgroups}.
The destination disagrees at most $b$ times for ordinary
clients and $D$ times for active ones. Since each crossing
edge satisfies $|\delta_e|\le(1+4M^3)\gamma w_e$, we get
\[
 |\partial\delta(S)|\le(1+4M^3)\gamma(4k^2b+b+D)\le b/4.
\]
The ordinary clients in $V$ number $\sum_{t\in S}|O_t|+b$.
The rest are active. Replacing the active count in $V$ by
the sum of $c_{iA}$ destined for $S$, and $|E\cap V|+|J|$
by the corresponding sum of $\bar d_{iA}$, costs at most $D$
in the unfavorable direction. Thus
\[
 \sum_{t\in S}a_t^{\rm ord}+|J|-|V\setminus E|
 \le D+|\partial\delta(S)|-b\le0 .
\]

\paragraph{Keeping original clients.}
We need enough original clients at overloaded sites to move
to backups. We use the following observation twice. Given an
old assignment, choose a feasible new one moving as few clients
as possible, with old service arcs still allowed. Draw each move
from its old node to its new one, using a dummy origin for
unassigned clients. Undoing a directed cycle would preserve all
loads, so the graph is acyclic. Decompose it into paths from net
senders to net receivers. Each node gains at most one client per
path, hence at most the sum of positive load increases.

For the matching, start with $O_t\setminus E$ at each ordinary
node $t$. Give each extra slot its own initially empty node.
Let $N$ be the number of extra slots and $p$ the number of pins
of active labels. Since $\bar d_{iA}\le 5u_{iA}/4\le 45c_{iA}/32$
and all active labels are small,
\[
 |E|+N+p=\sum_{i,A}\bar d_{iA}+p\le 45Q/32<2Q .
\]
Each ordinary edge change $\delta_e$ can increase the load at just
one endpoint. Since $\sum_{e\ {\rm ordinary}} w_e\le n$, the
positive load increases, including those at the $N$ new nodes,
sum to at most
\[
 |E|+\sum_{i,A}c_{iA}+\sum_{e\ {\rm ordinary}}|\delta_e|+N
 \le |E|+Q+(1+4M^3)\gamma n+N<4Q .
\]
Thus fewer than $4Q$ new clients enter any ordinary node.

Restore the pins. At a large pivot $t$, attachments contribute at most
$Q$ clients, the ordinary node gains fewer than $4Q$, and all
primary groups and extra slots together use fewer than $2Q$,
including primary pins. Hence fewer than $8Q$ clients lie outside
$C_t$. The ordinary node, its pins and the $e_t$ extra slots use
at most $U'_t+h_t$ places. Only marked pivots can have $h_t>0$,
and they have neither attachments nor mergers. Thus every large
site serves at most $U+3Q$ clients. An overloaded marked pivot
retains at least $U-8Q$ original clients. Pass its excess to $x_i$
using these clients. Sites opened only for small parts now have
at most $(k+3)Q$ clients each.

\paragraph{Choosing backups by flow.}
For these tests combine all groups at each site into one flow
node with its full service ball. Allow $U+3Q$ clients at large
sites with attachments or mergers, $U$ at other large sites and
$U-3kQ$ at all remaining sites. The assignment above meets these
limits. Restore the limit $U$ at one enlarged site $t$ at a time.
Try a backup of radius $r_t$ at each point outside the large sites,
keeping the first choice admitting a full flow. Give each backup
a separate node of capacity $3Q$, even at a shared site.

Only $t$ may need to shed load, say $\delta\le3Q$. Inductively,
$t$ has gained at most $3Q$ clients per earlier step. If overloaded,
it retains at least $U-(8+3k)Q\ge3Q$ original clients. The location
rules leave $o_t$ available for a backup, so some choice succeeds.
For any successful choice, take a minimum-change assignment as a
witness. A path from a net sender with room under the new limit
could be undone, reducing the number of moves. Thus only $t$ can be a
net sender, and it sheds exactly $\delta$. Each node gains at most
$\delta$ clients, proving the induction.

All backup nodes together use at most $3kQ$ capacity. Adding them
to sites limited to $U-3kQ$ respects $U$ even after merging
coincident sites at their largest radius. Each backup uses one
opening and radius $r_t$ provided by its attachment or merger.
\end{proof}

\subsection{One Vacancy from a Trial to a Direct Transfer}\label{mix-sec:example}

Figure~\ref{fig:forest-path} uses two cycles for different purposes.
The first tells us where a vacancy is needed. The second lets us
choose sites that make the transfer affordable. The paid sources
$i,j,h$ have radii $7,1,8$, and
$(r_{t_i},r_{t_h},r_u,r_v)=(5,3,20,30)$.
The marks are $i,h$. The fixed site of Section~\ref{mix-sec:rounding}
lies elsewhere. Write $W=1/\gamma$.
\[
\begin{array}{c|ccccccc}
 \text{Edge}&t_i i&vi&ui&uj&t_h j&t_h h&vh\\
 \hline
 \text{Weight in units of } W &7&6&5&4&3&2&1
\end{array}
\]

\paragraph{Two trials with the same report.}
Root the maximum spanning tree at $u$. Its only missing edge
$vh$ closes the cycle $(v,i,u,j,t_h,h,v)$ in panel~(a).
Since $\gamma w_{vh}=1$, the two cycle ports at each of
$i,j,h$ can exchange one unit of balance.
Give $u$ initial balance $-1$ and all other pivots balance zero.
Use the lower endpoints for $i,h$ so that both report zero.

At $j$ the two lower endpoints are $\alpha=4W$ and $\beta=3W$.
Both intervals include the next integer. Suppose the following trials
at distinct sites both attain the maximum total of $\alpha+\beta+1$.
They free the extra slot at different donors.
\[
\begin{array}{lccccc}
\toprule
 &d_{uj}&d_{t_h j}&\text{balance at }uj&
     \text{balance at }t_hj&\text{report to }u\\
\midrule
\text{Comparison}&\alpha+1&\beta&1&0&1\\
\text{Selected}&\alpha&\beta+1&0&1&1\\
\bottomrule
\end{array}
\]
The cut containing only $uj$ bounds the report by its balance
plus one. The cut containing both ports bounds it by their total
balance. Thus both trials attain the maximum report of one.
If we select the second and fix its clients, one unit must pass
from $t_hj$ to $uj$. The tentative loads are $U+1$ at $u$ and
$U-1$ at $t_h$. This gives the demand $(t_h,u,W)$.

\paragraph{One cycle, two directions.}
Section~\ref{mix-sec:blocks} puts $t_i,t_h$ in $\Omega$ and adds
virtual links to $i,h$. At weight $3W$, the edge $t_hj$ closes
the cycle $\Omega,i,u,j,\Omega$ in panel~(b).

As computed in Section~\ref{sec:uniform-routes}, we keep the
direction costing $2$ and leave $i$ unconverted. At weight $W$
we use $i\to v$ and a private request $v\to h$, leaving both
marks unconverted.

\paragraph{One client moves.}
The demand needs only the prefix $t_h\to j\to u$.
Suppose the exit cell $A$ lies in $X_u$ and
$A\cap K_{t_h}(2r_j)$ contains an available client $x$
originally at $u$. Assigning $x$ to the extra slot at $o_{t_h}$
restores both loads to $U$, as in panel~(c). In this component
the saving over twice the rounded radii is $s_h+(6-2)=7$.

\subsection{One Cycle at a Time}\label{mix-sec:blocks}

We now choose sites and routes for the demands of
Lemma~\ref{mix-lem:rootmix}(a). The example illustrates why we
compare two directions. On a larger graph, several cycles can
use the same pivot, so a choice made on one cycle can affect the
price of a later one. We keep both choices until we can pay for
all requests at the pivot with a single site.

We use the budget~\eqref{mix-eq:routingbudget} of
Section~\ref{sec:uniform-routes}. Recall that $I$ is the set of
paid sources, $\mathcal M$ the marks, $J$ the converted marks and
$A$ the entrance charge. The allowance $\lambda_i$ is $s_i$ for
a mark and $r_i$ for any other paid source.

\paragraph{The forest of blocks.}
Put the marked pivots and flexible sources in one starting
block $\Omega$. Each can start a vacancy path. Every other
vertex forms a singleton block. Join $\Omega$ to each marked
source $i$ by a \emph{virtual link}. Using it from
$\Omega$ converts~$i$.

Insert the edges of $G$ in nonincreasing order of weight as
links between the current blocks. Label each source link,
including each virtual link, by its source. Skip loops and any
link whose endpoints already have a link with the same source
label between them. Keep parallel ordinary links. Whenever a
link closes a cycle, contract that cycle into a single block,
so the links again form a forest.

Each mark outside $\Omega$ retains its virtual link to $\Omega$.
Thus a cycle avoiding $\Omega$ contains at most one mark. A
cycle through $\Omega$ uses the virtual link of every mark it
absorbs. Otherwise there would be a second cycle
before contraction. This argument includes cycles of two
parallel links.

\paragraph{Two directions.}
For every block outside $\Omega$ we keep two choices, each of
which strongly connects the block. When a cycle avoids $\Omega$,
traverse it in both directions. Pair each traversal with one
internal choice of each child block, using the other choice for
the reverse traversal. An ordinary step is free. A step from
a source to a pivot is an exit, and the reverse step requests
an entrance. Across the two choices, each pivot requests a given
source at most once. Indeed, new links join distinct children
and the two traversals use each new link in opposite directions.

On a cycle through $\Omega$, start there in either direction
and omit the return link. Both traversals reach all the new
vertices. Drop requests to converted sources as in
Section~\ref{mix-sec:rootmix}. Keep the cheaper traversal and
fix its sites. When all links have been processed, keep the
cheaper choice in each remaining outside block.

\paragraph{The price at a pivot.}
Outside $\Omega$ no pivot is short for a paid neighbor.
Among large pivots there, only $g$ and those kept for direct service
in Section~\ref{mix-sec:attach} must open at their true sites.
Their direct service is funded separately. Every other large pivot $t$
outside $\Omega$ counts as movable, even if revealed.
Combine its old and new requests, serve a largest request $t\to i$
privately at $x_{it}$ (at $z$ after a merger) and charge twice each
remaining radius. Marked pivots $t_i$ start in $\Omega$ at $o_{t_i}$.
A pivot in $\Omega$ keeps its site and pays $2r_i$ per new request to $i$.

In each traversal, at most one cycle link leaves an outside
child $D$. Only that link can create a new request at a pivot
in $D$. We therefore need to pay for at most two new requests
across the two traversals.

\begin{lemma}\label{mix-lem:pairedrank}
For any vertex set $D$, let $L(D)$ be the sum of the radii $r_i$ of
its paid sources, including marks. Let $H(D)$ be the sum of
the two largest such radii, padding with zeros. The average
charge of the two choices for any outside block $D$ is at most
$L(D)-H(D)$.
\end{lemma}

\begin{proof}
The claim holds for singletons. Consider a child $D$ on a cycle.
Let $E_D$ be the external sources newly requested by pivots
in $D$ across the two traversals. Only the two incident links
can generate requests. If both do, they have distinct source
labels by the rule for parallel links. Write $p\ge q$ for the
two largest paid radii in $D$ and $a\ge b$ for those in $E_D$,
again padding with zeros.

If $D$ has no paid source or $E_D$ is empty, use either pairing.
Otherwise consider the pivot requesting $a$. Pair that traversal
with the internal choice in which this pivot avoids a fixed
largest paid source in $D$. Such a choice exists because the pivot
requests that source at most once across the two choices.
Its largest internal request is then at most $q$. On the reverse
traversal the corresponding bound is $p$.

Adding a request of radius $x$ at a pivot whose previous
largest request has radius $y$ increases the charge by
$2\min\{x,y\}$, since we can serve a largest request privately. At a prescribed
site the charge is separately funded, so the same upper bound holds.
The average increase for $D$ is therefore at most
\[
 \min\{a,q\}+\min\{b,p\}
      = H(D)+H(E_D)-H(D\cup E_D).
\]
Here $H$ counts only paid source labels. By induction the
amount left from $L(D)$ on average is at least
$R_D=H(D\cup E_D)-H(E_D)$.

For a cycle outside $\Omega$, it remains to show that
$\sum_D R_D\ge H(\bigcup_D D)$. First count only sources
labeling cycle links. Each child together with $E_D$ then has
at most two such labels, one per incident link. Hence $R_D$
retains the entire sum of the child's own such radii.

Now add the remaining sources one at a time. Adding radius $x$
increases $H$ by $(x-y)_+$, where $y$ is the previous second
largest radius. For the child receiving $x$, the labels in
$D\cup E_D$ form a subset of those counted globally. Its
second largest radius is therefore no larger, and $H(E_D)$
does not change. Thus $R_D$ increases by at least the global
increase in $H$, completing the induction.
\end{proof}

\subsection{Cycles through the Starting Block}\label{mix-sec:paths}

On a cycle through $\Omega$, either direction reaches every new
block. We show why the cheaper direction suffices even for
demands at higher thresholds.

\begin{proof}[Proof of Lemma~\ref{mix-lem:routingbudget}]
\emph{Cost.}
For a cycle through $\Omega$, pair the directions in each
outside child as in Lemma~\ref{mix-lem:pairedrank}. The bound
$R_D$ still reserves the full radii of the child's sources
labeling cycle links. These include every newly absorbed mark
and every source requested directly from $\Omega$.
Virtual links and direct requests leaving $\Omega$ on the cycle
have distinct source labels. A repeated label would give two
links with that label between $\Omega$ and the same outside
block, contrary to the parallel rule. Free exits from a source
in $\Omega$ may share its label.

Each direct request costs $2r_i$ in just one traversal, hence
$r_i$ on average. For a mark, replace the reserved $r_i$ by its
actual allowance $s_i$. Exactly one traversal takes the virtual
link out of $\Omega$, so the average conversion cost is $s_i$.
Thus the cheaper traversal fits the budget. Each outside block
left at the end has at most one mark and $H(D)$ covers its
full radius. Each allowance is spent only once.

\emph{Reachability.}
Fix a threshold $h$ just after all edges of weight at least $h$
have been processed. A skipped edge of $G_h$ either lies inside
a block or has a retained link with the same source label between
its endpoint blocks. If that link is later contracted, both endpoints
of the skipped edge enter the same block. Thus deleting a forest link
gives a cut crossed in $G_h$ by at most one ordinary edge alone,
or solely by edges incident to a single source.

If a simple cycle of $G_h$ crosses the cut, it does so twice
at one source. The two neighbors of that source lie on the same side.
No other cycle edge crosses. Thus the two neighbors of any source
on the cycle lie in the same block, since no forest cut separates them.
Both choices within an outside block give mutual reachability,
and $\Omega$ reaches every vertex of its own block.

Later contractions preserve this property at threshold $h$.
Both internal choices connect each child using links available
when it formed. Absorption into $\Omega$ fixes one such choice.
If a pivot switches private requests, it serves the displaced
request directly unless its source is converted.

If a conversion removes an entrance on an earlier path,
restart at $\Omega$ and follow the suffix from the last converted
source on that path. All ordinary edges and exits on the suffix
still have weight at least $h$. Thus, if a conversion interrupts
the internal paths of a strongly connected child, $\Omega$ can
now reach the entire child. This proves~\eqref{mix-eq:rootcriterion}.
\end{proof}

\paragraph{From counts to routes.}
Algorithms~\ref{alg:postorder} and~\ref{alg:orient} implement
lines~\ref{line:postorder}--\ref{line:orient} of
Algorithm~\ref{alg:uniform-search}. For each candidate,
\textsc{Postorder} uses one minimum cut to test feasibility and
another to maximize the report. A hosted source has one candidate
at the upper counts. Otherwise we guess which case of
Section~\ref{mix-sec:primary} applies. Only the analysis uses
$C_i^\circ$ and $C_j^\circ$ to identify the case.
A retry excludes clients only for the current source.

A failed sparsity test triggers a promotion or revelation
(Section~\ref{mix-sec:coarse}) and a new stage at
line~\ref{line:stage}. An impossible guess or a return of
\textbf{fail} ends the branch.

For each unit sent between ports, \textsc{Postorder} records a demand
$(a,b,\theta)$. To choose one site per pivot, \textsc{Orient} scores
the two traversals independently. It recomputes the charges in
each outside child from the combined requests, adding only new
charges from $\Omega$ and the cost of new conversions.

At line~\ref{line:route-graph}, \textsc{Orient} returns to the
original graph to find a path from $a$ or $\Omega$ to $b$ at
threshold $\theta$. Only routing roots and marked pivots receive
direct arcs from $\Omega$. In Figure~\ref{fig:forest-path},
the demand $(t_h,u,W)$ uses the path $t_h\to j\to u$ at threshold
$W$, even though the cycle in panel~(b) forms at $3W$
(Section~\ref{mix-sec:example}).

Algorithm~\ref{alg:uniform-search} then places parts with only pins,
chooses backups by flow (Section~\ref{mix-sec:transfer}) and merges
coincident sites before calling \textsc{Assign}.

\begin{algorithm}[p]
\caption{\textsc{Postorder}$(G,F)$ --- Primary Choices and Vacancy Demands}
\label{alg:postorder}
\small\linespread{.935}\selectfont
\algcontext{The current branch of Algorithm~\ref{alg:uniform-search}, including its pins, quotas and saved trials.}
\algio{The count graph $G$ and its rooted maximum spanning forest $F$ from Section~\ref{mix-sec:mixdp}.}
{A state $\Pi$ with primary choices, marks and a list of vacancy demands, or \textbf{fail}.}
\begin{algorithmic}[1]
\STATE Set $b_e\gets\lfloor\gamma w_e\rfloor$ for each edge $e$ of $G$
\STATE At each source $i$, create a port $ti$ for every incident edge $ti$
\STATE For each segment $t,i,u$ through a source on the cycle of a nontree edge $f$, add an undirected link $ti$--$ui$ of capacity $b_f$
\FOR{each vertex of $F$ in postorder}
  \IF{the vertex is a pivot $t$}
    \STATE $s\gets U_t^\circ-B_t+\partial w(t)+\sum_{v\text{ child of }t}z_v$
    \STATE Set $b\gets 0$ at a root, $\infty$ for a source parent, or $(M+1)b_e$ for an ordinary parent edge $e$
    \SHORTIF{$s<-b$}{\textbf{return fail}}
    \STATE $z_t\gets\min\{s,b\}$
  \ELSE
    \STATE Let $p$ be the parent port of source $i$. Initialize its exclusion set $E_i\gets\varnothing$ and retry count $h_i\gets0$
    \REPEAT
      \IF{$i$ has a host}
        \STATE Use the single candidate with $d_{iA}=u_{iA}$ for every cell $A$
      \ELSE
        \STATE Refine the atoms and test sparsity on each fine cell as in Section~\ref{mix-sec:peel}
        \STATE At each site respecting pins and reservations, form a trial excluding fixed clients and $E_i$
        \STATE Maximize each $d_{iA}$ up to $u_{iA}$ under the caps of Section~\ref{mix-sec:peel}
        \STATE Discard any trial with $d_{iA}<l_{iA}$ in some cell $A$
      \ENDIF
      \FOR{each candidate}
        \STATE Set the balance of each port $ti$ to $d_{ti}-w_{ti}$, adding $z_t$ only if $t$ is a child of $i$
        \STATE Compute $\Phi_0\gets\min_{X:p\notin X}\Phi(X)$ and $\Phi_1\gets\min_{X:p\in X}\Phi(X)$ by two minimum cuts using~\eqref{mix-eq:rootbound}
        \SHORTIF{$\Phi_0<0$}{discard this candidate and \textbf{continue}}
        \STATE Set the candidate's score to $\Phi_1$
      \ENDFOR
      \SHORTIF{no candidate survives}{\textbf{return fail}}
      \STATE Choose a candidate of maximum score $z$
      \SHORTIF{$i$ has a host}{accept the candidate and \textbf{break}}
      \STATE \textsc{Guess} the first case below that applies to the selected trial $(y_i,D_i)$ (Section~\ref{mix-sec:primary})
      \IF{$D_i\cap C_i^\circ\ne\varnothing$}
        \STATE Test sparsity on each nonempty $D_i\cap A$
        \STATE Find a site in $D_i$ covering the pins and supporting the pools at radius $2r_i$
        \STATE Reserve the pools, make $i$ flexible and accept the selected counts
      \ELSIF{$|D_i\cap C_j^\circ\cap A|>c_{jA}/2$ for some cell $A$ of an unprocessed source $j$ without pools}
        \SHORTIF{$h_i=2k^2$}{\textbf{return fail}}
        \STATE \textsc{Guess} one such pair $(j,A)$ and set $E_i\gets E_i\cup D_i$, $h_i\gets h_i+1$
      \ELSE
        \STATE Fix $D_i$ at $y_i$ with radius $r_i$ and accept the selected counts
        \STATE \textsc{Guess} all unprocessed sources $j$ without pools whose $C_j^\circ$ meets $D_i$
        \STATE For each such $j$, test sparsity, reserve its pools and make it flexible at host $y_i$ (Section~\ref{mix-sec:primary})
      \ENDIF
    \UNTIL{a candidate is accepted}
    \STATE $z_i\gets z$
  \ENDIF
\ENDFOR
\STATE Trim the pools, giving priority to fixed sets and later pools
\STATE Mark each paid source $i$ with a short donor $t_i$ and move its primary to $x_i$ from~\eqref{mix-eq:rootcontact}
\STATE Recover integral port flows realizing the accepted reports. Start with an empty demand list
\STATE For each unit sent from port $ui$ to port $ti$ on a link for $f$, append $(u,t,w_f)$ to the list
\STATE \textbf{return} $\Pi$ containing the primary choices, marks and demand list
\end{algorithmic}
\end{algorithm}

\begin{algorithm}[p]
\caption{\textsc{Orient}$(G,\Pi)$ --- Site Selection and Vacancy Routing}
\label{alg:orient}
\small\linespread{.975}\selectfont
\algcontext{The current branch of Algorithm~\ref{alg:uniform-search}, including its sites, witnesses and saved intersections.}
\algio{The count graph $G$ and the state $\Pi$ returned by \hyperref[alg:postorder]{\textsc{Postorder}}.}
{A plan $\mathcal D$ with one path per demand, sites and radius budgets before backups, or \textbf{fail}.}
\begin{algorithmic}[1]
\STATE Initialize the plan with the current sites and radius budgets of the branch
\STATE For each mark $i$, fix $t_i$ at $o_{t_i}$ and $i$ at $x_i$ with base radii $s_i$ and $2r_i$, respectively
\STATE For each hosted source $j$, budget an extra $2r_j$ at the site of its host (Section~\ref{mix-sec:rootmix})
\STATE Put flexible sources and marked pivots $t_i$ in $\Omega$. Start each other vertex alone with two empty choices
\STATE Add a virtual link from $\Omega$ to each mark $i$. Label every source link, including virtual links, by its source
\FOR{each edge of $G$ in nonincreasing order of weight}
  \SHORTIF{the edge is internal or repeats a source label between the same blocks}{\textbf{continue}}
  \STATE Insert the undirected link, keeping parallel ordinary links
  \SHORTIF{no cycle forms}{\textbf{continue}}
  \STATE Form the two opposite traversals of the new cycle $Z$
  \SHORTIF{$\Omega\in Z$}{start both traversals at $\Omega$ and omit the return link in each}
  \STATE Record every entrance $t\to i$ as a request at $t$ in its traversal. Ordinary steps and exits are free
  \FOR{each block $D$ of $Z$ outside $\Omega$}
    \SHORTIF{$D$ has no paid source or no new request}{use either pairing and \textbf{continue}}
    \STATE Choose a new request $t\to i$ from $D$ of maximum radius $r_i$ across the two traversals
    \STATE Fix a paid source $j$ of largest radius in $D$
    \STATE Pair the traversal using $t\to i$ with an internal choice in which $t$ does not request $j$
    \STATE Pair the reverse traversal with the other choice (Lemma~\ref{mix-lem:pairedrank})
  \ENDFOR
  \FOR{each traversal with its paired choices and its own copy of the current plan}
    \STATE For each virtual step $\Omega\to i$, convert $i$ by adding $2s_i$ to the radius at $x_i$
    \STATE Drop requests to converted sources and combine the remaining old and new requests
    \STATE Keep sites already in $\Omega$ fixed and charge $2r_i$ for each new request from $\Omega$ to $i$
    \STATE At each movable pivot $t$ outside $\Omega$ with requests, serve one of maximum radius $r_i$ privately
    \STATE For this request $t\to i$, use $x_{it}$ or keep the merger site if $t$ has merged (Section~\ref{mix-sec:peel})
    \STATE Outside $\Omega$, charge $2r_i$ per remaining request to $i$ unless direct service is funded separately
    \STATE Compute the total charge for this traversal, including its conversions
  \ENDFOR
  \IF{$\Omega\in Z$}
    \STATE Fix the cheaper traversal and its sites, then contract $Z$ into $\Omega$
  \ELSE
    \STATE Contract $Z$ into a new block, retaining both traversals and their internal choices
  \ENDIF
\ENDFOR
\STATE Fix the cheaper choice in each remaining block outside $\Omega$
\SHORTIF{the budget in~\eqref{mix-eq:routingbudget} is exceeded}{\textbf{return fail}}
\FOR{each distinct threshold $\theta$ in the demand list of $\Pi$}
  \STATE Start with an empty graph $\mathcal D_\theta$ on $V(G)\cup\{\Omega\}$. Consider all edges of $G$, including skipped edges\linemark{route-graph}
  \STATE Add both directions of every ordinary edge of weight at least $\theta$
  \STATE Add each exit $i\to u$ of weight at least $\theta$
  \STATE Add all permitted entrances $t\to i$ with $ti\in E(G)$, regardless of weight (Section~\ref{mix-sec:rootmix})
  \STATE Add arcs from $\Omega$ to every flexible or converted source and every marked pivot $t_i$
\ENDFOR
\FOR{each demand $(a,b,\theta)$ in $\Pi$}
  \STATE Find a simple path from $a$ or $\Omega$ to $b$ in $\mathcal D_\theta$
  \SHORTIF{no such path exists}{\textbf{return fail}}
  \SHORTIF{the path meets a routing root}{replace its prefix through the last such root $i$ by $\Omega\to i$}
  \STATE Record only the resulting path for the exit counts and service slots in Section~\ref{mix-sec:transfer}
\ENDFOR
\STATE \textbf{return} $\mathcal D$ with the paths, chosen sites and radius budgets
\end{algorithmic}
\end{algorithm}

\clearpage
\subsection{Running Time of Algorithm~\ref{alg:uniform-search}}\label{mix-sec:search}

Put $L=\log(2n)$. We count the guesses on a single branch of
Algorithm~\ref{alg:uniform-search}.

The maximum radius and fixed
site range over polynomially many candidates. Once $R$ is known,
each rounded radius has at most $6k+1$ choices.
Each label, count prefix or hit has $k^{O(1)}L$ choices, except
for a hit ending a stage after a failed sparsity test.

\paragraph{Group changes.}
On the comparison branch, each $K_t(a)$ and $P^\circ$ can only
shrink. Each pair $(i,t)$ can therefore lose eligibility at most
once. The trial group graph has a fixed vertex set of large pivots,
even across promotions, and its arc weights never increase.
At each of the $1+\lfloor\log_T n\rfloor\le k+1$ levels, the
number of strong components increases at most $k-1$ times.
Each execution of line~\ref{line:groups} is the first in its
stage or follows an eligibility loss or a component split. Thus
\[
 \text{number of groupings}\le (2k+1)+k^2+(k+1)(k-1)=2k^2+2k .
\]
As in Appendix~\ref{app:common}, we discard any branch exceeding
this bound. The comparison branch survives this test.

\paragraph{Guesses.}
Each grouping uses $O(k^2)$ entries for the order, quotas,
designations and private sites. Each scan either designates a new source or ends the
current grouping. Thus each grouping needs at most $k+1$ scans,
each handling at most $k$ short contacts
with a constant number of guesses per contact. Over all
groupings this gives $O(k^4)$ entries, including restart decisions.

After line~\ref{line:scanend} of Algorithm~\ref{alg:uniform-search},
each stage guesses $O(k^2)$ final counts. Each of at most $k$ sources
can retry at most $2k^2$ times, giving $O(k^3)$ trial selections
in \textsc{Postorder}. A retry specifies one pair
$(j,A)$. We guess which sources a trial touches only upon accepting it.

For each batch of sparsity tests, we first guess whether all pass.
If so, the whole batch takes one guess. Otherwise we guess the
first failure and simulate the batch up to that test.
We specify the step, $O(k^2)$ membership bits and
possibly a trial index in $[H]$. A failure ends the stage with a
hit from $O(\eta^{-1}L)=k^{O(1)}TL$ candidates. Since $H=k^8T$,
the hits and indices contribute an additional factor $T^{O(k)}$
over at most $2k+1$ stages. The membership bits total $O(k^3)$.
The remaining postorder guesses use $O(k^4)$ entries, since each
retry specifies one source and cell and each accepted trial names
at most $k$ sources.

\paragraph{Work per branch.}
Scanning the clients generates only nonempty cells.
Since $H\le 2k^8n$ and the conditional expectations have
polynomial bit length, trial packing, list construction,
cuts and flows take polynomial time per branch, including
bit costs. For $k<4$ the exact
search takes polynomial time. For $n\le 400k^5$, enumerating
$k$ sites and their realized radii costs $n^{O(k)}=2^{O(k\lk)}$.
Using $T^k\le2^kn$ and the logarithm bound in
Appendix~\ref{app:common}, the overall running time is
\[
 (k^{O(1)}L)^{O(k^4)}2^{O(k^3)}T^{O(k)}n^{O(1)}
                 =2^{O(k^4\lk)} n^{O(1)}.
\]

\section{Geometry, Saturation, and Equal Radii}\label{sec:special}

The lower bounds in Section~\ref{sec:barrier} hold for general metrics.
We ask when additional structure permits better approximations for
co-located MSR with hard capacities. We first restrict the metric,
then consider instances near saturation or with equal optimal radii.
Here $P=C=F$ and $n=|P|$. We use the tools of Appendix~\ref{app:common}.

\begin{theorem}\label{thm:doubling-main}
For doubling dimension $d_0$ and $0<\eps\le1$, there is a deterministic
$(1+\eps)$-approximation in $(2k/\eps)^{O((d_0+1)k)}n^{O(1)}$ time.
\end{theorem}
\begin{proof}
We adapt the capacity representatives of Feldmann and Vu~\cite{feldmannvu}
for $k$-center. For uncapacitated MSR in this setting, see Banerjee,
Bartal, Gottlieb, and Hovav~\cite{banerjee}. We use a coarse net to
bound the size of a finer net, whose spacing limits the cost of
moving facilities.

Guess the largest optimal radius $R>0$. Greedily build a maximal
set of points at pairwise distances above $2R$. Reject if its size
exceeds $k$, since each optimal ball contains at most one such point
at the correct scale. Otherwise maximality gives a cover by $k$ or
fewer balls of radius $2R$.

Set $h=\eps R/(3k)$ and greedily build a maximal set $Y$ of points
at pairwise distances greater than $h$. Each ball can be covered by
$2^{d_0}$ balls of half its radius. Iterating $\lceil\log_2(4R/h)\rceil$
times covers each radius-$2R$ ball by at most $(8R/h)^{d_0}$ balls
of radius at most $h/2$, each containing at most one point of $Y$.
Hence $|Y|\le k(24k/\eps)^{d_0}$ at every scale that passes the first test.

Assign each point to a nearest member of $Y$ and retain the $k$
highest-capacity sites per cell, or all if fewer. Matching the
optimal sites in each cell to retained sites in decreasing order
of capacity gives distinct sites of sufficient capacity within $2h$.

Enumerate up to $k$ retained sites with budgets $(j+2)h$ for
integers $0\le j\le\lceil3k/\eps\rceil$. Taking $j=\lceil r_i^*/h\rceil$
allows $2h$ for moving the site and at most $h$ for rounding.
Thus the total cost is at most $\OPT+3kh\le(1+\eps)\OPT$.
With at most $k|Y|(\lceil3k/\eps\rceil+1)$ choices per facility,
flow verification gives the stated time. We need no estimate of $d_0$,
and the grid entries have polynomial bit length for rational inputs.
\end{proof}

A bound on the aspect ratio alone gives a polynomial-time guarantee.
Truncating the distances in the packing construction shows when
this guarantee is tight.

\begin{theorem}\label{cor:aspect}
Let $A\ge1$ be a fixed upper bound on the ratio of the largest to
the smallest positive distance. There is a polynomial-time
$A$-approximation. For $1<A\le2$ with uniform capacities and
$1<A\le3$ with capacities in $\{U-1,U\}$, attaining $A-\eps$ for any
fixed $0<\eps<A-1$ is NP-hard and $\mathrm{W[1]}$-hard in $k$.
Corollary~\ref{cor:time} also holds for these factors.
\end{theorem}
\begin{proof}
Let $d_*,D_*$ be the smallest and largest positive distances. Open the $k$ sites
of greatest positive capacity, or all if fewer, with capacities
$u_1\ge\cdots\ge u_q$. Let $p$ be least with $\sum_{j\le p}u_j+q-p\ge n$.
Each zero-radius site serves at most one client, so every solution
needs at least $p$ positive radii. Assign the last $q-p$ sites their
own clients and distribute the rest among the first $p$ sites.
The cost is at most $pD_*\le A p d_*\le A\OPT$.

For hardness, use the construction of Section~\ref{sec:barrier} with
target packing size $q'$ and $K=q'+1$. Take $b=2$ for uniform capacities
and $b=3$ for capacities in $\{U-1,U\}$. Choose a rational $a$ with
$A-\eps<a\le A$ and set $d_a(x,y)=\min\{d(x,y),a\}$. Truncation
preserves the triangle inequality, and $1<a\le b$ gives aspect ratio~$a$.

Let $\nu$ be the maximum packing size. By Lemma~\ref{lem:packing},
at most $\nu$ openings have original radius below $b$, and each
costs at least one. All others cost $a$ after truncation. A maximum
packing achieves $\nu$ unit radii, giving
\[
                 \OPT_a=aK-(a-1)\nu .
\]
In the YES case $\OPT_a=q'+a$. Choose $c$ with $a(1-1/c)>A-\eps$.
In the NO case $\nu<q'/c$, so $\OPT_a>a(q'+1-q'/c)>(A-\eps)(q'+a)$
for sufficiently large $q'$.

For the SPCH bound, the $t$ openings of original radius below $b$
identify a clique as in Appendix~\ref{app:spch}. On a YES instance,
a successful approximation satisfies
$a(q'+1-t)\le(A-\eps)(q'+a)$. Since $a>A-\eps$, this forces
$t=\Omega(q')$, giving the same dense-subgraph contradiction.
\end{proof}

We now return to general metrics. In each of the next two theorems,
keeping a largest-radius cluster at its optimal site saves a fraction
of the total cost.

\begin{theorem}\label{thm:uniform-reference}
Let $U=\max_w U_w$, $s=kU-n$ and $D=|\{w:U_w<U\}|$.
A deterministic $(2-1/k)$-approximation runs in $2^{O(k\lk)}n^{O(1)}$
time if $s+D\le U$, or if capacities are uniform and some optimum
has all its positive radii equal.
\end{theorem}
\begin{proof}
Handle zero cost and $k=1$ exactly. If $n\le8k^3$ enumerate sites and
realized radii in $n^{O(k)}$ time. Otherwise $U\ge n/k>k$.
Put $V=\{w:U_w=U\}$. Call a part \emph{heavy} if $|C_i\cap V|>U/k$
and \emph{light} otherwise. For any guessed radius $r_i\ge r_i^*$
of a heavy part, $B(o_i,r_i)$ contains more than $U/k\ge n/k^2>4k$
points of $V$. The hitting list of Appendix~\ref{app:common} on $V$
with $b=2k$ and $\gamma=1/k^2$ therefore supplies $2k$ distinct
hits in the ball. Each has capacity $U$ and can serve $C_i$ at radius $2r_i$.

\paragraph{Near saturation.}
The total shortfall in full-capacity points is
\[
  (k-m)U+\sum_{i=1}^m(U-|C_i\cap V|)=s+D .
\]
Each light part contributes at least $U-U/k\ge U/2$. Since
$s+D\le U$, at most two parts are light. Guess their true sites
and the true site of a largest-radius part.

Guess the minimum and maximum radii $a,R$. Round up on the grid
$\{a+j(R-a)/(2k^2):0\le j\le2k^2\}$, a singleton if $a=R$.
Keep the guessed sites and choose distinct hits avoiding them for
the remaining heavy parts. This preserves all loads. Keeping the
largest radius at $R$ saves $R$ over doubling it. Rounding adds
at most $(R-a)/k$ even after doubling. Since $kR-\OPT\ge R-a$,
the cost is at most
\[
            2\OPT-R+(R-a)/k\le(2-1/k)\OPT .
\]
The same proof guesses at most $2b+1$ sites if $s+D\le bU$
for a fixed positive integer $b$.

\paragraph{Equal positive radii.}
Capacities are now uniform, so $V=P$. Guess the common positive
radius $R$ and the number $z$ of zero-radius parts. Greedily
cover $P$ by radius-$R$ balls. The optimal balls cover $P$, so
each greedy step covers at least a $1/k$ fraction of what remains.
Discard guesses requiring more than $k(1+\lceil\ln(2n)\rceil)$
centers. Let $H$ be the set of centers.

If all optimal sites of positive radius lie in $H$, enumerate
them there at cost $R$ each. Otherwise guess one such site outside
$H$ and keep it at radius $R$. For each remaining light part of
positive radius, choose a center in $H$ within $R$ of its true
site. This center serves the part at $2R$. Merge coincident choices.
Choose distinct hits for the remaining heavy parts, avoiding the
fixed site, the chosen light sites and all optimal zero-radius sites.
Such a choice occurs in the enumeration since fewer than $2k$
points are forbidden at each step.

Each zero-radius part consists of one client and is light since
$U/k>1$. All light parts together contain at most $k(U/k)=U$
clients, including these singletons. Thus a client whose zero-radius
site now serves light parts can stay there without exceeding capacity.

In both cases we can place the remaining singletons without
guessing their identities. For each choice of at most $k-z$ sites
with positive radii, add a node of capacity $z$ to the assignment
flow. Only clients at unopened sites can use it. Each unit sent
to this node opens a distinct site at its client's location at
radius zero. The total cost is at most $2\OPT-R\le(2-1/k)\OPT$.

Both algorithms have $(k^{O(1)}\log(2n))^{O(k)}$ choices apart
from polynomially many scale and fixed-site guesses. The final
flow and Appendix~\ref{app:common} give the stated time.
\end{proof}

With uniform capacities, Theorem~\ref{thm:uniform-reference} allows
zero radii alongside equal positive radii. For arbitrary capacities,
we require all radii to be equal and use a cover that respects capacities.

\begin{theorem}\label{thm:equal-general}
If an optimum has all radii equal, co-located MSR with arbitrary
capacities admits a $(3-2/k)$-approximation in $2^{O(k\lk)}n^{O(1)}$ time.
\end{theorem}
\begin{proof}
Handle zero cost separately and guess the common radius $R>0$.
Following Dai, Li, and Peng~\cite{dlp}, we use reference facilities.
We greedily choose a set $H$ of at most
$\lceil k\ln(n+1)\rceil$ sites covering $P$ within $R$ under capacities.
Let $f(H)$ be the maximum number of clients assignable to $H$ within
radius $R$, computed by flow. At each step add a site maximizing the
increase in $f$. The function $f$ is monotone and submodular.
Indeed, replacing each site by a disjoint block of identical seats
expresses $f(H)$ as the rank of a transversal matroid on the selected
seats. Since the optimal sites cover $P$, one addition cuts
the deficiency by at least a $1/k$ fraction. Hence the greedy bound
suffices on the correct branch. Write $h=|H|$ and $J_y$ for the clients
assigned to $y\in H$.

Let $O$ be the set of optimal sites. If $O\subseteq H$, enumerate them
in $H$ at cost $R$ each. Otherwise guess one $o_g\in O\setminus H$
and keep it at radius $R$. Retain the sites in $O\cap H$.
For each other $o_i\in O\setminus H$, send $C_i$ to a reference
site $y$ if $J_y$ meets $C_i$ and $U_y\ge k m_i$. A shared
client gives $d(y,o_i)\le2R$, so $y$ reaches all of $C_i$ at $3R$.

If no such $y$ exists, choose $y$ maximizing $|C_i\cap J_y|$.
Then $|C_i\cap J_y|\ge m_i/h$ and $|J_y|\le U_y<km_i$.
A hitting list on $J_y$ at density $1/(kh)$ thus supplies
$p_i\in B(o_i,R)$. Open a site of capacity at least $m_i$ in
$B(p_i,R)\setminus H$ at radius $3R$ to serve $C_i$.

Consider a reference site $y$ receiving parts by the first rule.
Each contributes at most $U_y/k$ clients, so their total load
$M_y$ is at most $U_y$. If $y\notin O$, one opening at $y$
suffices for all these parts, with no backup. If $y=o_t\in O$,
keep as many clients of $C_t$ at $y$ as fit. At most $M_y$ are
displaced, since $m_t\le U_y$. In this case, for each incoming
part $i$ open a backup of capacity at least $m_i$ in
$B(y,2R)\setminus H$. Their total capacity is at least $M_y$,
and each backup covers $C_t$ within~$3R$.

Each region outside $H$ used for a replacement or backup contains
the corresponding $o_i$. Apply the capacity lists of
Appendix~\ref{app:common} successively, excluding sites already
chosen. Each list contains $o_i$ or a site outside $O$ of capacity
at least $U_{o_i}$. Choosing such a site leaves all later optimal
sites available. After guessing $o_g$, we enumerate the roles,
references, hits and sites in $(k\log(2n))^{O(k)}$ branches.
For each branch, we test feasibility by flow, assigning radius $R$
to $o_g$ and $3R$ to every other selected site.

Each incoming part pays for at most one opening, either a shared
reference site or its own backup. Besides $o_g$, at most $m-1$
sites open at radius at most $3R$. Since $\OPT=mR$ and $m\le k$,
the cost is at most $R+3(m-1)R=3\OPT-2R\le(3-2/k)\OPT$.
\end{proof}

\section{A Faster Algorithm for Uniform Co-located MSR}\label{sec:fast-uniform}

We speed up the search in Section~\ref{sec:uniform-overview} by fixing
each pivot's location as soon as we choose it. The approximation
ratio increases from \(2\) to \(2.294\).

\begin{theorem}\label{thm:uniform-main}
For uniform co-located MSR with either hard or soft capacities,
there is a deterministic $2.294$-approximation algorithm running
in $2^{O(k^2)}n^{O(1)}$ time.
\end{theorem}

In the \(2\)-approximation, two exchanges at one pivot may favor
different sites. With fixed sites, one bit per pivot and part records
eligibility across all passes, for at most \(k^2\) bits in total.

A pivot that takes a whole part may need a second facility, or
\emph{backup}, for the excess load. An exchange preserves loads
but may increase several radii. Which pivots should receive backups?

Algorithm~\ref{alg:fast-uniform} enumerates the sets of pivots
allowed to open a backup. Sections~\ref{subsec:unif-cover}--\ref{subsec:unif-backup}
construct a feasible solution for every such set. In
Sections~\ref{subsec:unif-avoidance} and~\ref{subsec:unif-cost},
we use probability to prove that one set has low cost. Coordinating
the choices in groups of at most four pivots makes expensive
exchanges less likely while preserving each pivot's selection
probability.

\subsection{Fixed Pivots and Residual Load}\label{subsec:unif-cover}

Consider hard capacities on \(P=C=F\). We cover all clients by
pivot balls while keeping the total load of the nonpivot parts
small enough for one backup at each overloaded pivot.

Use the preprocessing, rounded profiles and flow test of
Appendix~\ref{app:common} with \(M=10k\).
Write \(N=|P|\), truncate \(U\) at \(N\), and set
\[
 Q=\left\lfloor\frac{U}{8k\,2^k}\right\rfloor .
\]
The factor \(2^k\) accounts for the classes we use to find backups.
Even after partitioning a nearly full pivot's clients into \(2^k\)
classes, one class will contain at least \(kQ\) of them.

Feasibility gives \(U\ge N/k\). For \(N\le100k^5 2^k\), enumerate
up to \(k\) sites and their realized radii and test by flow.
This takes \(2^{O(k^2)}n^{O(1)}\) time. Otherwise \(Q/k>4k\)
and \(Q/k\ge N/(16k^3 2^k)\). Call a label \emph{large} if
\(m_i>Q/k\) and \emph{small} otherwise. The small labels have
total load at most \(Q\), since \(m\le k\).

A pivot \(t\) has a fixed site \(w_t\) and a base ball
\(B(w_t,h_t)\). Guess a label \(g\) with \(r_g^*=R\) and its
true site in \(kN\) branches. Set \(w_g=o_g\) and \(h_g=R\).
All other pivots use \(h_t=2r_t\). The saving at \(g\) will pay
for rounding.

Guess the large labels. For each large \(t\ne g\), branch over
a greedy list hitting every ball \(B(x,r_i)\), \(x\in P\),
\(i\in[m]\), of size greater than \(Q/k\) at least \(2k\) times.
The list has size \(2^{O(k)}k^{O(1)}\log(2Nk)\)
(Appendix~\ref{app:common}). On the branch corresponding to the
optimum we can choose a distinct \(w_t\in B(o_t,r_t)\setminus O\),
since at most \(2k-1\) points are forbidden. Here \(O\) is the
set of optimal sites.

While a client is uncovered, take the first such client \(z\)
and guess a new pivot label with site \(z\). On the comparison
branch use the site label if \(z\in O\) and its client label
otherwise. The label is new since each pivot covers its own true
site and part. Thus the set \(I\) of pivot labels satisfies
\[
 d(w_t,o_t)\le r_t,\qquad w_t\notin O\setminus\{o_t\},
 \qquad P=\bigcup_{t\in I}B(w_t,h_t).
\]
These pivots stay in place. Every nonpivot label is small,
so the total nonpivot load is at most \(Q\).
For each nonpivot \(i\), choose a \emph{parent} \(b(i)\) whose
base ball contains \(o_i\). Increasing the parent's radius by
\(r_i\) suffices to cover \(C_i\).

\subsection{Trial Sites and Interchangeable Donors}\label{subsec:unif-donors}

A part that cannot attach to a pivot needs its own site.
A \emph{direct site} \(v_i\) serves \(C_i\) itself. A \emph{trial site}
\(y_i\) serves other clients so that pivots can take \(C_i\) in
exchange. We build a pool \(D_i\) of clients within \(r_i\) of
each trial site and keep these pools disjoint.

Let \(T\) contain the labels with reserved direct sites, initially
none. Each \(v_i\) has budget \(3r_i\). All reservations are
distinct and avoid foreign true sites. Adding a pivot or a direct
label starts a fresh pass. A direct label can later become a pivot,
releasing its reservation. Thus at most \(2m\) changes occur.
A fresh pass discards temporary trials but keeps the current pivots,
direct sites and information about true sites.

\paragraph{A local radius grid.}
For each pivot \(t\) and nonpivot \(i\), guess the eligibility bit
\[
                  [d(w_t,o_i)\le h_t+r_i].
\]
Because \(w_t\) is fixed, we retain this bit across passes. An
eligible pivot can cover \(C_i\) with an increase of \(2r_i\).
If \(4r_t<r_i\) for some eligible \(t\), force \(i\) to attach
to one such pivot, breaking ties deterministically. Then \(t\ne g\)
and \(2r_i+r_t\le2.25r_i\), so this charge covers both the increase
and a backup. In each pass recompute the forced labels \(L\) and
their recipients \(H\). A label in \(T\cap L\) keeps its
reservation across restarts unless it becomes a pivot.

For each pivot \(t\), budget the forced increase
\[
 a_t=\max\bigl(\{2r_i:i\in L\text{ is attached to }t\}\cup\{0\}\bigr).
\]
This uses only the guessed eligibility bits and the rounded radii.
Every other increase at \(t\) is at most \(8r_t\), since an
eligible part outside \(L\) has \(r_i\le4r_t\). Round the largest
such increase up once to a multiple of \(\delta r_t\), where
\(\delta=10^{-4}\), using zero when \(r_t=0\). Take the maximum
of this rounded value and \(a_t\).
Group clients into \emph{atoms} by membership in the balls
\[
 B(w_t,h_t+a_t),\qquad B(w_t,h_t+j\delta r_t)
 \ \ (t\in I,\ 0\le j\le 8/\delta,\ j\in\mathbb Z),\qquad
 B(v_i,3r_i)\ \ (i\in T).
\]
The balls at each site are nested and their number per site is
constant. Thus there are only \(2^{O(k)}\) atoms. Clients in an
atom are interchangeable at every one of these budgets.

Call labels outside \(I\cup T\cup L\) pending. We branch on a
single change of either kind below or on proceeding without a
change. As in Appendix~\ref{app:common}, conditions involving the
optimum describe the choices on the comparison branch. A change
triggers a fresh pass. The first rule finds a new pivot when a
single part occupies a substantial fraction of a large atom.
The second handles small atoms, where there may be too few
clients to build a donor pool.

\begin{itemize}
\item If an atom \(A\) with \(|A|\ge 400k^3\) has
\(|A\cap C_u|\ge |A|/(100k^2)\) for a nonpivot \(u\), add \(u\)
to \(I\), releasing its direct site if present. Indeed, the sets
\(A\cap B(f,r_\ell)\) meeting this size threshold admit a greedy
\(2k\)-hit list of size \(k^{O(1)}\log(2Nk)\), since the threshold
is at least \(4k\). A listed point in \(B(o_u,r_u)\) can avoid all
reservations and \(O\). Branch over the list.
\item If an atom of size less than \(400k^3\) meets a pending \(C_u\),
guess \(x\in A\cap C_u\). Choose a fresh \(v_u\in B(x,r_u)\) and
add \(u\) to \(T\). The first \(k\) unreserved candidates, or all if
fewer, include \(o_u\) or a point avoiding all foreign true sites.
The triangle inequality gives the claimed budget \(3r_u\).
\end{itemize}

On a comparison branch proceeding without change, every pending part
meets only large atoms, meaning atoms of size at least \(400k^3\).
For each such atom, at least \(0.99|A|\) of its clients belong to
pivot parts, as at most \(k\) nonpivot parts each contribute less
than \(|A|/(100k^2)\). This statement includes the direct parts in
the nonpivot count.

\paragraph{Finding disjoint donor pools.}
Process pending labels in nondecreasing order of \(r_i\), breaking
ties consistently. Let \(W\) contain all clients except those in
previously stored donor pools of the current pass. For label \(i\), among sites \(y\)
with the same eligibility bits as \(o_i\), excluding permanent and
temporary reservations and all known foreign sites, maximize
\[
 \sum_{A\ {\rm large}}\min\left\{
 |B(y,r_i)\cap W\cap A|,\ \left\lfloor |A|/(4k)\right\rfloor
 \right\}.
\]
The algorithm guesses whether to retry, restart or keep this trial.
If the maximizer is a newly discovered foreign site \(o_j\),
guess \(j\), record its location and retry the search for \(i\).
The site remains available for its own label. There are at most
\(k\) such discoveries over all passes.
If \(y=o_i\), reserve it for \(i\) as a direct site and restart.
Otherwise \(y\notin O\) on this branch. From each large atom \(A\)
take the indicated number of clients of \(B(y,r_i)\cap W\cap A\)
in a fixed order, and let \(D_i\) be their union. If \(D_i\)
meets a current or later pending part \(C_u\), reserve \(y\)
for \(u\) as a direct site and restart. Indeed, some member of
\(C_u\) lies within \(r_i\) of \(y\), and the entire part is
within \(r_i+2r_u\le 3r_u\). If there is no such intersection,
reserve \(y_i=y\) temporarily, store \(D_i\), and remove \(D_i\)
from \(W\).

At the start of each search \(C_i\subseteq W\), as every
previous stored pool avoided all then-current and later parts.
The true \(o_i\) is available and attains score at least \(m_i\).
Each large atom cap is at least \(|A\cap C_i|\), and smaller atoms
contain no pending clients. A completed pass gives a source set
\(J=[m]\setminus(I\cup T\cup L)\) with distinct
sites \(y_i\notin O\) and disjoint pools \(D_i\subseteq B(y_i,r_i)\)
of sizes at least \(m_i\). Earlier pending parts may meet later
pools. The following substitution accounts for these intersections.

For the analysis, choose \(E_i\subseteq D_i\) of size \(m_i\).
The clients in \(E_i\) can reach \(y_i\), but some may belong to
other sources. To count donations from pivots, we temporarily
replace each \(E_i\) by a set \(\widehat E_i\) of pivot clients
with the same counts in every atom. We can choose these sets
disjointly. In each large atom \(A\), the sets \(E_i\) together
use at most \(k\lfloor |A|/(4k)\rfloor\le |A|/4\) clients, while
at least \(0.99|A|\) belong to pivots. We will restore \(E_i\)
at each trial site used in an exchange.

Write \(e_{it}=|\widehat E_i\cap C_t|\).
If \(e_{it}>0\), choose an
atom containing a member of \(\widehat E_i\cap C_t\). The whole
atom lies in \(B(w_t,h_t)\) and contains a point of \(E_i\).
Hence \(d(w_t,y_i)\le h_t+r_i\). The guessed bits give
\[
 d(w_t,o_i)\le h_t+r_i,\qquad
 C_i\subseteq B(w_t,h_t+2r_i).
\]

\subsection{Attachments, Exchanges, and Backups}\label{subsec:unif-backup}

We now fix a set \(\mathcal R\subseteq I\) of pivots with permission
to open a backup. Call these pivots \emph{selected}. The pivots in
\(H\) have separate funding for their forced attachments. For any
choice of \(\mathcal R\), we will serve all clients with at most
\(m\) openings. The choice affects the cost in two ways. Selecting
more pivots gives us more opportunities to attach a whole part, but
we must budget for their backups.

\paragraph{A free pivot for each exchange.}
For a source \(i\in J\), pivot \(t\) would donate \(e_{it}\)
clients in an exchange. How many clients of \(C_i\) could it
take back without enlarging its radius? Count each client of
\(C_i\) at one base ball \(B(w_t,h_t)\) that covers it, breaking
ties arbitrarily, and write \(c_{it}\) for the resulting counts.
Since
\[
             \sum_{t\in I}c_{it}=\sum_{t\in I}e_{it}=m_i>0,
\]
some pivot \(f(i)\) has \(c_{i f(i)}>0\) and
\(c_{i f(i)}\ge e_{i f(i)}\). Otherwise the sum of \(e_{it}\) over just the positive \(c_{it}\)
coordinates would exceed \(m_i\). We call \(f(i)\) the \emph{free pivot}.
It can take back \(e_{i f(i)}\) clients within its base ball.

Define the neighborhood of \(i\) by
\[
 N_i=\{t\in I:e_{it}>0\}\cup\{b(i),f(i)\},\qquad q_i=|N_i|.
\]
The parent \(b(i)\) can take the whole part for an increase of
\(r_i\). The free pivot \(f(i)\) can take its share of an exchange
at no extra cost. They may coincide, and \(f(i)\) need not donate
any clients. Every pivot whose base ball meets \(C_i\) is eligible
by the triangle inequality. Together with the donor bound in
Section~\ref{subsec:unif-donors}, this gives eligibility for all
of \(N_i\).

\paragraph{When to attach and when to exchange.}
An attached part needs no opening of its own. For a source \(i\in J\)
with \(N_i\cap\mathcal R\ne\varnothing\), attach \(C_i\) to a
selected neighbor. The radius increase is at most \(2r_i\), or
\(r_i\) at the parent. We specify the choice among selected
neighbors in Section~\ref{subsec:unif-cost}.

If no neighbor is selected, open \(y_i\) with budget \(r_i\)
and temporarily assign it the clients of \(\widehat E_i\), without
checking their distances. Return exactly \(e_{it}\) clients of
\(C_i\) to each donating pivot \(t\). First give \(f(i)\) the
\(e_{i f(i)}\) clients it needs from those already in its base
ball. Distribute the rest to meet the other counts. The parent,
if distinct from \(f(i)\), needs at most \(r_i\) extra. Since at
most \(q_i-1\) pivots need any increase, a bound on the total
cost of this exchange before rounding is
\[
                 r_i+2(q_i-1)r_i=(2q_i-1)r_i.
\]

For a direct part \(i\in T\setminus L\), if the parent's base ball
misses a client of \(C_i\), fix a second pivot covering that client.
A selected parent takes \(C_i\) for free if its base ball covers
\(C_i\), and for at most \(r_i\) extra otherwise. If the parent is
unselected, use the second pivot for at most \(2r_i\) extra if it
exists and is selected. In all remaining cases keep \(v_i\) at \(3r_i\).

Combine and round the increases as in Section~\ref{subsec:unif-donors}.
Each exchange preserves pivot loads, but the temporary clients
\(\widehat E_i\) may be far from \(y_i\). Apply Lemma~\ref{lem:cell}
to all exchanges simultaneously. Within each atom the sets
\(\widehat E_i\) are disjoint, as are the \(E_i\), and corresponding
counts agree. Permuting clients within atoms thus gives each \(y_i\)
its set \(E_i\). The budget balls of the pivots and retained direct
sites define the atoms, so all clients now meet their budgets
and all loads are unchanged.

\paragraph{One backup per overloaded pivot.}
Let \(L_0\) be the set of overloaded pivots. Only attachments can
cause overload, so \(L_0\subseteq H\cup\mathcal R\). All attachments
together add at most \(Q\) clients. Each overloaded pivot can use
the opening saved by one of its attached parts for a backup,
since each part attaches to just one pivot.

The atoms do not account for the trial sites \(y_i\). To preserve
coverage there as well, partition clients by membership in all
current budget balls, including those of the \(y_i\). This gives at most \(2^k\)
classes. Swaps within a class preserve coverage.

Fix \(t\in L_0\). Since attachments add at most \(Q\) clients,
\(m_t>U-Q\). Exchanges take at most \(Q\) clients from \(C_t\).
The atom permutation moves only clients in the old and new donor
sets, at most \(2Q\) in all. Hence at least \((U-Q)-Q-2Q=U-4Q\)
original clients of \(C_t\) remain at \(w_t\). Some class \(A_t\)
contains at least \((U-4Q)/2^k\ge kQ\) of them.

Guess \(L_0\) and the classes \(A_t\), allowing repetitions. Match
each \(t\in L_0\) to a distinct unused \(z_t\) with
\(|A_t\cap B(z_t,\rho_t)|\ge kQ\), where \(\rho_g=2R\) and
\(\rho_t=r_t\) for \(t\ne g\).

Each overloaded pivot is large since \(m_t>U-Q>Q/k\).
For \(t\ne g\), we chose \(w_t\notin O\) in Section~\ref{subsec:unif-cover}
and no other reservation used \(o_t\). Thus the distinct unused
sites \(o_t\) witness these matches since \(C_t\subseteq B(o_t,r_t)\).
If \(g\) is overloaded, \(m_g>U-Q>2k\), so a point of \(C_g\)
remains after excluding all open sites and these matches.
Its \(2R\)-ball covers \(C_g\). A matching covering \(L_0\)
therefore exists and can be found in polynomial time.

For each excess \(\ell_t\le Q\), choose \(\ell_t\) clients in
\(A_t\cap B(z_t,\rho_t)\) disjointly across backups. A greedy choice
works since earlier backups used at most \((k-1)Q\) clients.
The chosen clients need not currently be assigned to \(w_t\).
By construction, \(w_t\) serves at least \(kQ\) clients of \(A_t\).
Within each class, permute assignments so that the clients chosen
for each \(t\) occupy \(\ell_t\) of these slots at \(w_t\). Even
when pivots share a class, the chosen clients and the destination
slots are disjoint across pivots. Now move these clients to \(z_t\).

This uses at most \(m\) openings. Forced attachments pay for
their backups, leaving at most \(\sum_{t\in\mathcal R}\rho_t\)
in backup costs. The final flow recovers a feasible assignment.

\paragraph{What the algorithm enumerates.}
Algorithm~\ref{alg:fast-uniform} needs neither the optimal parts
nor the donor counts. It guesses the exchanging sources \(X\), the
direct labels \(Y\) that keep their sites and one grid index per pivot.
These determine the sites \(A_0\) and budgets \(b^0\) before backups
and hence the classes used for matching. Once we add the backups,
the flow test can assign clients using only the final sites and
budgets. We need not guess which pivot takes each attached part.

On the comparison branch, one guess of \(L_0\) and the classes \(A_t\)
guarantees a matching. The permutation argument works for any matching
covering \(L_0\), so the final flow succeeds. A failed matching or flow
discards only the current branch.

\begin{algorithm}[!htbp]
\caption{A Faster Approximation for Uniform Co-located MSR}\label{alg:fast-uniform}
\small
\algio{A feasible co-located instance \((P,d,k)\) with uniform hard capacity \(U\).}
{A feasible solution \((A,\sigma)\) of cost at most \(2.294\OPT\).}
\begin{algorithmic}[1]
\STATE Preprocess as in Appendix~\ref{app:common} and set \(N\gets |P|\)
\SHORTIF{\(N\le100k^5 2^k\)}{\textbf{return} an exact solution as in Section~\ref{subsec:unif-cover}}
\FOR{each rounded radius profile \((m,R,(r_i)_{i=1}^m)\) with \(M=10k\)}
  \STATE \textsc{Guess} the large labels, a label \(g\) with \(r_g=R\) and its site \(o_g\)
  \STATE Build the pivot cover \(I\) of Section~\ref{subsec:unif-cover} and set \(T\gets\varnothing\)
  \REPEAT
    \STATE Clear temporary reservations and pools. \textsc{Guess} only the new eligibility bits
    \STATE Compute the forced attachments \(L\), their recipients \(H\), the budgets \(a_t\) and the atoms
    \STATE \textsc{Guess} a change from Section~\ref{subsec:unif-donors} or proceed to the trial scan
    \IF{a change was chosen}
      \STATE Update \(I\) or \(T\) and the reservations, then restart the pass
    \ELSE
      \STATE Scan \(J=[m]\setminus(I\cup T\cup L)\) in nondecreasing order of \(r_i\) as in Section~\ref{subsec:unif-donors}
      \SHORTIF{the trial site is guessed to be \(o_j\) for \(j\ne i\)}{record \(o_j\) and retry \(i\)}
      \SHORTIF{the scan reserves a direct site}{update \(T\) and restart the pass}
    \ENDIF
  \UNTIL{the scan produces a trial \(y_i\) for every \(i\in J\) without a restart}
  \STATE \textsc{Guess} the permitted pivots \(\mathcal R\subseteq I\), exchanging sources \(X\subseteq J\) and retained labels \(Y\subseteq T\setminus L\)
  \STATE \textsc{Guess} \(j_t\in\{0,\ldots,8/\delta\}\) for each pivot and give \(w_t\) budget \(h_t+\max\{a_t,j_t\delta r_t\}\)
  \STATE Add \(y_i\) at \(r_i\) for \(i\in X\) and \(v_i\) at \(3r_i\) for \(i\in Y\) to obtain \((A_0,b^0)\)
  \STATE Partition clients by membership in the budget balls of \((A_0,b^0)\)
  \STATE \textsc{Guess} \(L_0\subseteq H\cup\mathcal R\) with \(|A_0|+|L_0|\le m\) and one class \(A_t\) per \(t\in L_0\)
  \STATE Match each \(t\in L_0\) to a distinct \(z_t\in P\setminus A_0\) with \(|A_t\cap B(z_t,\rho_t)|\ge kQ\)
  \SHORTIF{no such matching exists}{discard this branch}
  \STATE Add the backups \(z_t\) at radii \(\rho_t\) to \((A_0,b^0)\) to obtain \((A,b)\)
  \STATE Compute \(\sigma\gets\textsc{Assign}(A,b)\) by maximum flow
  \SHORTIF{\(\sigma=\bot\)}{discard this branch}
\ENDFOR
\STATE \textbf{return} a minimum-cost feasible pair \((A,\sigma)\) over all branches
\end{algorithmic}
\end{algorithm}

\subsection{Coordinating Backup Choices}\label{subsec:unif-avoidance}

Fix the comparison branch through the trial scan, then fix the
neighborhoods \(N_i\). For the analysis, we draw \(\mathcal R\)
from a distribution that selects each pivot with probability
\(p=0.2939\). A set is \emph{hit} if it contains a selected pivot
and \emph{missed} otherwise. Source \(i\) exchanges exactly when
\(N_i\) is missed.

\begin{samepage}
Consider a source whose three neighbors are still ungrouped.
A single selected neighbor suffices to avoid an exchange. We can keep the same marginals and
make the choices mutually exclusive. Select each neighbor alone
with probability \(p\) and none with the remaining probability.
\[
\begin{array}{lcc}
\text{Selection rule} & \Pr(\text{a given neighbor is selected})
                     & \Pr(\text{all three are missed})\\
\hline
\text{Independent} & p & (1-p)^3\approx 0.3520\\
\text{At most one} & p & 1-3p=0.1183
\end{array}
\]
\end{samepage}
The expected number of permissions stays at \(3p\), but the
probability of paying for an exchange drops by almost two thirds.
When two sources share neighbors, we must coordinate the choices
without selecting the same pivot twice.

\paragraph{Forming the blocks.}
Process the sources with \(q=q_i\ge3\) in nonincreasing order
of \(r_i\), breaking ties consistently. An increase paid for
by an earlier source can then serve a later source of no larger
radius. Call a pivot \emph{old} if it already belongs to a block
and \emph{new} otherwise. Let \(d\) be the number of new pivots
in \(N_i\). For \(d\ge2\), source \(i\) owns a block of new
neighbors chosen in a fixed order. If \(d=q\), take \(\min\{q,4\}\)
neighbors including \(b(i)\). If \(d<q\), take \(\min\{d,3\}\).
For \(d\le1\) make no block. Fix all blocks before sampling.

\paragraph{Choosing within a block.}
We sample in block order, using
\[
 h=1-p,\qquad u=.3417,\qquad t_0=.3485,\qquad
 \xi=.179,\qquad v=1-\xi .
\]
In a block of four choose a uniform singleton with probability
\(2-4p\) and a uniform pair otherwise. For \(d=q=3\) use the
exclusive choices above. Both rules are independent of the past.
For every other block, its owner has at least one old neighbor.
Let \(A\) be the event of missing all its old neighbors and put
\(a=\Pr(A)\). The choice in this block depends on the past only
through \(A\). Choose at most one member, giving each member
probability \(b\) on \(A\) and \(w\) on \(\overline A\), where
\[
 b=\begin{cases}
  1/3 & \text{triple},\\
  u & \text{pair with one old neighbor},\\
  t_0 & \text{pair with at least two old neighbors},
 \end{cases}
 \qquad w=\frac{p-ab}{1-a}.
\]
The empty choice receives the remaining probability. Inductively
\(a\le h\), so \(0<w\le p\) and \(ab+(1-a)w=p\).
Select any remaining unblocked pivots independently with probability \(p\).

The miss probability \(1-3p\) applies to a block of three pivots.
A different source may have neighbors in several blocks. We need
a bound that holds for any such set.

\begin{lemma}\label{lem:unif-avoid}
For every fixed set \(D\subseteq I\) of \(j\) pivots,
\(\Pr(D\cap\mathcal R=\varnothing)\le P_j\), where
\[
 \begin{array}{c|rrrrrr}
 j&0&1&2&3&4&5\\\hline
 P_j&1&.7061&.5147&.3821&.292&.2315
 \end{array}
 \qquad P_j=.2315\,v^{j-5}\quad (j\ge6).
\]
\end{lemma}
\begin{proof}
We expose the blocks in order. The last block meeting \(D\)
leaves a smaller set in earlier blocks, to which we can apply
induction. For a block whose choices depend on the past, we need to track
only whether all old neighbors of its owner were missed.

The cases \(j=0,1\) follow from the marginals. For \(j\ge2\)
consider the last block meeting \(D\), treating independent
singletons as blocks. Suppose it contains \(\ell\) members of \(D\).
Let \(C\) be the event of missing the \(r=j-\ell\) earlier members
and write \(x=\Pr(C)\). In a conditional block the probability of
missing all \(\ell\) members is \(1-\ell b\) on \(A\) and
\(1-\ell w\) on \(\overline A\). Splitting \(C\) on these events
and substituting for \(w\) gives
\begin{equation}\label{eq:unif-avoid}
 \Pr(D\cap\mathcal R=\varnothing)
 =(1-\ell b)x+\ell(b-p)\Pr(C\mid\overline A).
\end{equation}
First take \(j=2\). Two members of one block are missed with
probability at most \(.45\). Across blocks,~\eqref{eq:unif-avoid}
gives at most \((1-t_0)h+t_0-p=.51462415\), and an independent
last block gives \(h^2\). Thus \(P_2=.5147\) suffices.

We next bound each member's conditional selection probability
from below. With one old neighbor we have \(a=h\), and with at
least two we have \(a\le P_2\). In the two cases, respectively,
\[
 w\ge\frac{p-uh}{1-h}>.179059,\qquad
 w\ge\frac{p-t_0P_2}{1-P_2}>.235992 .
\]
Thus every member has conditional selection probability at least
\(\xi=.179\), including in the independent blocks.

To handle sets crossing several blocks, we first show that any
two pairs of pivots are both hit
with probability at least \(\gamma=\xi(1-P_2)\). For intersecting
pairs the common pivot suffices. For disjoint pairs consider the
last block meeting their union. If it meets only one pair, the other
was hit with probability at least \(1-P_2\), and the last block
hits the first with conditional probability at least \(\xi\).
If it contains one member of each pair, let \(y\) be the probability
that both earlier members were selected. The lower bound is then
\(y+2\xi(p-y)\ge2p\xi\). With three members in the last block,
the earlier member is selected with probability \(p\) and the
opposite pair is then hit with probability at least \(2\xi\).
With four, the probability of a crossing pair is \(4(4p-1)/6\).
All these bounds are at least \(\gamma\).

For \(j=3,4,5\) first suppose that \(\ell=1\) in a conditional block.
By induction \(x\le P_r\). When the upper bound on
\(\Pr(C\mid\overline A)\) exceeds that on \(x\), the resulting
bound in~\eqref{eq:unif-avoid} increases with \(b\), so we may use
the larger pair value.
\begin{itemize}
\item With one old neighbor \(s\), \(\overline A\) means \(s\)
was selected. If an earlier prescribed pivot is in a different
block from \(s\), it is selected jointly with \(s\) with probability
at least \(p\xi\), by conditioning on the earlier pick.
Thus \(\Pr(C\mid\overline A)\le v\), giving at most
\((1-u)P_r+(u-p)v\). If all \(r\) are in the block of \(s\),
the conditional probability is zero when \(s\) is prescribed.
Otherwise \(r=2,3\) and \(x\le .45,.207\), respectively.
Use these bounds in~\eqref{eq:unif-avoid} with conditional term at most one.
\item With at least two old neighbors and \(r=2\), the two-pair bound
gives \(\Pr(\overline C\cap\overline A)\ge\gamma\).
Consequently \(\Pr(C\mid\overline A)\le P_2/(P_2+\gamma)\), and
\[
 (1-t_0)P_2+(t_0-p)\frac{P_2}{P_2+\gamma}<.3821 .
\]
For \(r=3,4\), use \(w\ge(p-t_0P_2)/(1-P_2)\) to bound the
miss probability by \((1-w)P_r\).
\end{itemize}
For \(\ell=2\) in a pair or triple, use
\(\min\{1-2p,(1-2t_0)P_r+2(t_0-p)\}\), and for \(\ell=3\)
in a triple use \(1-3p\).
An independent singleton or one prescribed member of an independent
triple gives a factor \(h\). A block of four misses \(\ell\)
prescribed members with probabilities at most \(h,.45,.207,0\),
respectively. Substituting the unrounded bounds above and rounding
the maxima up to six decimal places gives \(.382043,.291928,.231468\)
for \(j=3,4,5\), respectively. Each is below the corresponding \(P_j\).

For \(6\le j\le8\), use \((1-\ell\xi)P_r\) for pairs and triples
and the same bounds for singletons and blocks of four. For
\(j\ge9\), each conditional miss factor is at most \(v^\ell\)
and \(r\ge5\), so \(v^\ell P_r=P_j\).
\end{proof}

\subsection{Approximation Guarantee and Running Time}\label{subsec:unif-cost}

We express the charge to source \(i\) as a multiple of \(r_i\)
before rounding on the local grid. An exchange costs at most \(2q_i-1\)
units, one for \(y_i\) and at most two for each neighbor other
than the free pivot \(f(i)\). An attachment costs at most two
units, or just one at the parent \(b(i)\).

Return to the three new neighbors of Section~\ref{subsec:unif-avoidance},
so \(d=q_i=3\). Charging two units for every hit and five for a
miss gives \(6p+5(1-3p)=2.3549\), above our target. We can do
better when the parent is selected. Its increase costs at most one
unit, but another source may need a larger increase at the same
pivot later. We therefore credit only \(\zeta=0.208\) of the unit
saved. The charge \(2-\zeta=1.792\) leaves \(1-\zeta\) units
available for later uses.

The parent alone is selected with probability \(p\), and one of
the other two alone with probability \(2p\). The expected charge
is at most
\[
 (2-\zeta)p+2(2p)+5(1-3p)
 =(6-\zeta)p+5(1-3p)=2.2937688<2.294 .
\]

\paragraph{Sharing increases across sources.}
For \(q=q_i\ge3\), if the block owned by \(i\) is hit, attach
\(i\) to one selected member. Charge two units per selected
member, even for an unused second choice, reducing the charge
to \(2-\zeta\) for the parent. If the block is missed or \(i\)
owns no block, first try a selected old neighbor, giving priority
to the parent. The earlier owner \(j\) of that neighbor's block
already paid at least \((2-\zeta)r_j\), with \(r_j\ge r_i\).
This covers the full increase \(r_i\) at an old parent. For any
other old neighbor, an additional \(\zeta r_i\) suffices since
\[
             (2-\zeta)r_j+\zeta r_i\ge 2r_i .
\]
We can reuse the earlier charge because the pivot needs only the
largest increase across all its uses. If no old neighbor is
selected, use a selected new neighbor for two units, or one for
the parent. If \(N_i\) is missed, exchange.

For \(d=q\ge4\), the block of four always has a selection and
includes the parent, giving an expected charge of at most
\((8-\zeta)p=2.2900688\). For \(3\le d<q\), the triple is hit
whenever all old neighbors are missed. Its expected charge,
including any extra charge for an old neighbor, is at most
\(6p+\zeta\).

For \(d\le2\), we use Lemma~\ref{lem:unif-avoid} to obtain the following
bounds on the expected charge. For \(d=1\) the subscripts describe
the parent. In the last row use \(b=u\) for \(q=3\) and \(b=t_0\)
for \(q\ge4\).
\begin{align*}
 B_0(q)&=(2q-1)P_q+\zeta(h-P_q),\\
 B_{1,\mathrm{old}}(q)&=2P_{q-1}+(2q-3)P_q+\zeta(h-P_{q-1}),\\
 B_{1,\mathrm{new}}(q)&=P_{q-1}+(2q-2)P_q+\zeta(1-P_{q-1}),\\
 B_2(q)&=4p+(2q-1)(1-2b)P_{q-2}+\zeta(1-2\xi)(h-P_{q-2}).
\end{align*}
To see these bounds, let \(a\) be the probability of missing all
old neighbors. For \(d=0\), an exchange has probability \(a\) and
the extra charge \(\zeta\) occurs with probability at most \(h-a\).
For \(d=1\), missing all old neighbors costs two units, or one
with a new parent. Missing all \(q\) raises this to \(2q-1\).
The extra charge occurs with probability at most \(h-a\) for an
old parent and \(1-a\) for a new one.

For \(d=2\), the pair costs at most \(4p\) in expectation and
exchange occurs with probability \((1-2b)a\).
The extra charge requires a hit on an old neighbor, a miss at the
parent and an empty block. With an old parent this has probability
at most \((1-2\xi)(h-a)\). With a new parent the bound becomes
\((1-2\xi)(1-a)\), but selecting the parent saves \(\zeta p\) in
expectation, and
\((1-2\xi)(1-a)-p\le(1-2\xi)(h-a)\).
The resulting bounds increase with \(a\), so we may substitute
\(a\le P_{q-d}\).

Rounding each bound upward to three decimal places gives
\[
 \begin{array}{c|rrrr}
 q&B_0&B_{1,\mathrm{old}}&B_{1,\mathrm{new}}&B_2\\\hline
 3&1.978&2.216&2.145&2.294\\
 4&2.131&2.292&2.263&2.293\\
 5&2.183&2.291&2.292&2.261\\
 6&2.199&2.273&2.292&2.205\\
 7&2.143&2.204&2.232&2.151
 \end{array}
\]
The largest entry before rounding is \(B_2(3)=2.2933563\).
For \(q\ge7\), collect terms with the same \(P_{q-j}\) in each
bound. Every nonconstant term then has the form \(cP_{q-j}\)
or \(c(q-\alpha)P_{q-j}\), with \(c>0\), \(0\le j\le2\) and
\(0\le\alpha\le3/2\). Since \(q-j\ge5\), the ratio of successive
values of each term is at most \(v(1+1/(7-3/2))=13v/11<1\).
Thus the bounds decrease beyond the table.

\paragraph{Small sets and total cost.}
For \(q_i=1\) the parent is free and the source costs at most
\(r_i\). For \(q_i=2\) try the parent for one unit, then the
other pivot for two, and otherwise exchange for three.
This costs at most \(1+h+P_2<2.294\) in expectation.
The same bound holds for a direct label outside \(L\) with
a second pivot, using the direct site if both pivots are missed.
For a direct part in its parent's base ball the bound is \(3h\).

A forced attachment pays at most \(2.25r_i\), including a backup.
We round just one increase per pivot, so we charge the local
rounding error to that pivot once. Each ordinary pivot pays at most
\((2+p+\delta)r_t=2.294r_t\) in expectation for its base radius,
backup permission and rounding. Pivot \(g\) pays at most
\((1+2p+\delta)R\), saving \((1-p)R\) relative to \(2.294R\).
Since~\eqref{eq:grid} with
\(M=10k\) gives \(S\le\OPT+R/10\), the expected total is at most
\[
 2.294S-(1-p)R\le 2.294\OPT+(.2294-h)R\le 2.294\OPT .
\]
Some choice of \(\mathcal R\) therefore admits a feasible solution
within this bound. Algorithm~\ref{alg:fast-uniform} enumerates that
choice and its budgets and returns the best solution verified by
flow. It needs neither the blocks nor their sampling probabilities.

\paragraph{Running time.}
Since the pivots never move, the same \(k^2\) eligibility bits
suffice across all passes.
Each permanent change has \(2^{O(k)}\log(2Nk)\) choices for
its label, atom and point. Over \(O(k)\) passes we make \(O(k^2)\)
trial searches, each with one bit to decide whether to keep the
trial. Only \(O(k)\) discoveries or restarts require a further
choice of label. Together with the initial lists, this gives
\(2^{O(k^2)}(\log(2Nk))^{O(k)}\) choices. At a leaf enumerate
\(\mathcal R\), the exchanging sources \(X\subseteq J\), the
retained direct labels \(Y\subseteq T\setminus L\), and each
pivot's grid budget combined with its forced increase.
These determine the sites and budgets \((A_0,b^0)\).
Enumerating \(L_0\subseteq H\cup\mathcal R\) and one class
\(A_t\) per overloaded pivot takes at most \(k\) bits for the
set and at most \(k\) bits per class. Thus all leaf choices
use \(O(k^2)\) bits. Matching and flow take polynomial time.
Absorbing the logarithms as in Appendix~\ref{sec:setup} and
including the \((10k+1)^m\) profiles gives a deterministic
\(2.294\)-approximation for uniform hard capacities in
\(2^{O(k^2)}n^{O(1)}\) time. The algorithm uses only affine
operations and comparisons on distances, so Lemma~\ref{lem:cloning}
gives the same guarantee and running time for uniform soft
capacities. This proves Theorem~\ref{thm:uniform-main}.

\section{Site Selection Near Saturation}\label{sec:screen}

We consider co-located and supplier MSR with hard capacities.
Near saturation, a lower bound on facility loads lets us discard
candidate sites. The challenge is to retain enough sites for all
displaced clusters to move to distinct locations.

\paragraph{The screening rule.}
Let $N=|C|$, $U=\max_f U_f$ and $s=kU-N$. Assume feasibility and
$0\le s<U$. Since $N>(k-1)U$, every solution opens exactly $k$ sites,
each serving at least $L=U-s$ clients. Only sites in $E=\{f\in F:U_f\ge L\}$
are eligible. For $f\in E$, let $a_f$ be its distance to the $L$th nearest
client and $b_f=U-U_f$ its capacity deficit. Each open site $f$ needs
radius at least $a_f$, and the deficits of the open sites sum to at most $s$.

Fix $\lambda>0$. Scan $E$ by decreasing capacity, breaking ties by
increasing $a_f$ and then by site index. Start with $S=\varnothing$.
At $f$, form the set of nearby substitutes
\[
 Q_f=\{g\in S:d(f,g)\le\lambda a_f\}.
 \qquad\text{Add $f$ to $S$ if and only if}\qquad
 |Q_f|<k \quad\text{and}\quad b_f+\sum_{g\in Q_f}b_g\le s .
\]
Every $g\in Q_f$ has $U_g\ge U_f$. If either test fails, no feasible
solution opens $f$ and all of $Q_f$. For $s=1$ and $U_f=U-1$, we discard
$f$ if $Q_f$ contains even one retained site of capacity $U-1$.

\begin{proposition}\label{prop:screen}
In both models, the optimum over $S$ satisfies
\mbox{$\OPT(S)\le(1+\lambda)\OPT$}. For $\lambda=2$, let
$\mathcal D=\{b_f:f\in E\}$. Then
\[
 |S|\le \frac{N}{L}\sum_{b\in\mathcal D}h_b,
 \qquad h_0=k,\qquad h_b=\min\{k,\lfloor s/b\rfloor\}\quad(b>0).
\]
\end{proposition}
\begin{proof}
Keep every optimal site already in $S$ and move the remaining clusters
one at a time. Consider a cluster still at an omitted site $f$. If all
of $Q_f$ were occupied, the current feasible solution would open
$f$ and all of $Q_f$, contradicting the screening rule. Move the
cluster to an unused $g\in Q_f$. This preserves feasibility since
$U_g\ge U_f$ and increases its radius $r$ by at most $\lambda a_f\le\lambda r$.

For $\lambda=2$, fix $x\in C$ and $b\in\mathcal D$. Consider the
retained sites $f$ of deficit $b$ with $x\in B(f,a_f)$. If this set
is nonempty, let $f$ be its last site scanned. Each earlier member
$g$ has the same capacity, so $a_g\le a_f$ and $d(f,g)\le a_f+a_g\le2a_f$.
Thus $g\in Q_f$, and the two tests bound the set size by $h_b$.
Counting incidences gives
\[
 L|S|\le\sum_{f\in S}|B(f,a_f)\cap C|\le N\sum_{b\in\mathcal D}h_b .
 \qedhere
\]
\end{proof}

\paragraph{Connection to fixed-parameter algorithms.}
For $\lambda=2$, Proposition~\ref{prop:screen} gives $|S|=k^{O(1)}$
if $|\mathcal D|N/L=k^{O(1)}$. At saturation, $s=0$, $L=U$ and $\mathcal D=\{0\}$,
so $|S|\le k^2$ even for supplier MSR.

Guess the minimum and maximum optimal radii $a,R$ and the site
$f^\star\in F$ of a maximum-radius cluster. Keep $f^\star$ at radius
$R$ even if $f^\star\notin S$. The same replacement argument places
the other $k-1$ clusters at distinct sites in $S\setminus\{f^\star\}$.
Enumerate these sites and give each a budget of three times a grid
value. Use the endpoints of $3k^2$ equal intervals of $[a,R]$,
or $\{R\}$ if $a=R$, and test each choice by flow. Rounding up the
original radii before tripling adds at most $(R-a)/k$ in total.
Since $kR-\OPT\ge R-a$, the cost is at most
\[
 3\OPT-2R+(R-a)/k\le(3-2/k)\OPT.
\]
If $|S|=k^{O(1)}$, the search takes $k^{O(k)}n^{O(1)}$ time.
For uniform co-located MSR, Theorem~\ref{thm:uniform-reference} gives the stronger
ratio $2-1/k$ throughout $0\le s<U$ in the same asymptotic time.

\pdfbookmark[1]{AI Disclosure}{disclosure}
\section*{AI Disclosure}
The main ideas and the overall algorithmic framework were developed by
the authors. We used \mbox{GPT-5.6}, \mbox{GPT-6 Astra}, and
\mbox{GPT-6.3 Astra} to help improve the algorithms, check the proofs,
and polish the writing. We subsequently simplified the algorithms
and revised the proofs.

\clearpage
\begingroup
\setlength{\spaceskip}{.333em plus .22em minus .111em}
\pdfbookmark[1]{References}{references}

\endgroup

\end{document}